\documentclass[pre,twocolumn,superscriptaddress,nofootinbib,floatfix]{revtex4-2}
\usepackage{lmodern}
\usepackage{graphicx}
\usepackage{amsmath,amssymb}
\usepackage{booktabs}
\usepackage{xcolor}
\usepackage[colorlinks=true,linkcolor=blue!50!black,citecolor=blue!50!black,urlcolor=blue!50!black]{hyperref}
\graphicspath{{figures/}}

\begin{document}

\title{Slow passage through instabilities and resonances in laser-driven lightsails}

\author{Alexander Itin}
\email{alexander.itin@ru.nl}
\homepage{https://ai4science.de}
\affiliation{Radboud University, Nijmegen, The Netherlands}
\affiliation{Independent researcher, Hamburg, Germany}

\date{\today}

\begin{abstract}
A laser-driven nanophotonic lightsail must ride its propulsion beam: its lateral and angular motion must stay bounded during an acceleration of minutes to days, while the optical forces on it change. In particular, the Doppler shift slowly sweeps the wavelength the sail sees, so even a rigid sail becomes a complicated driven nonlinear dynamical system. Over finite intervals of the sweep it can become unstable, by flutter, when the frequencies of its two transverse modes merge, or by divergence, when one stiffness turns negative, and it can pass through resonances between these modes. We develop the theory of these slow passages and test it with simulated flights in electromagnetically computed forces. Reduced linear models predict the amplification and the transfer between modes, and reduced Hamiltonian models give the leading nonlinear response at divergence and flutter passages: bounded oscillation, capture by a moving centre, or an escape threshold. In particular, nonlinear hardening can bound the motion despite a large linear amplification. Our examples come from a companion search for fabricable silicon-nitride and silicon gratings for interstellar and Solar-System missions; a regime map built from the stiffness matrix shows which candidates the search rejects and why the designs it keeps cluster in one region of the map. These results connect the selection and optimization of lightsails to measurable dynamical outcomes, and identify ways to control the response through the path and rate of the beam's parameters. We identify laboratory tests of selected passages using calibrated changes of wavelength, power and beam width.
\end{abstract}

\maketitle

\section{Introduction}

Nearly 50 years ago, two Voyagers set sail from Earth; today, they are humanity's only two emissaries in interstellar space, and on 18 November 2026 Voyager~1 reached a distance of one light-day into the cosmos~\cite{nasa2026voyager}. That is only a tiny fraction of ${\sim}4.2$ light-years to the nearest star. Laser propulsion could send gram-scale probes to other stars~\cite{lubin2016,atwater2018}. The sail must stay on the beam for the whole acceleration, which requires restoring forces: a lateral offset or a tilt must change the radiation pressure so that the sail returns. Patterned membranes can provide them by diffraction~\cite{ilic2019,srivastava2019,gao2022}, and curved metasurfaces of silicon nanospheres a restoring torque~\cite{gieseler2021}; metasurfaces of homogeneous and core--shell spheres have also been analyzed as broadband reflectors that shorten the acceleration~\cite{whittam2025}. A bigrating, two grating panels with equal and opposite grating vectors~\cite{srivastava2019}, has been shown on a torsion oscillator to provide a restoring force and to oscillate stably about the beam's centre~\cite{chu2019}. The sails treated here are bigratings of this kind, free to move laterally and to tilt. During the acceleration the Doppler shift sweeps the wavelength in the sail's frame across a band, while the sail oscillates some $10^4$ times, so the restoring stiffness changes slowly, and a sail can pass through a short interval of unstable motion and return to an oscillation. The stability of such sails has been judged at fixed wavelengths, or by averages over the band~\cite{lin2024,lin2026,lin2026arxiv}. The questions here are different: how much motion a passage produces, whether the nonlinear forces bound it, and what amplitude it leaves for the rest of the flight.

The companion design study~\cite{ls1} selects fabricable gratings using a finite-time growth screen and an angular-acceptance requirement under fabrication errors, while recording their oscillatory character separately. Here we examine the motion produced by the passages encountered by both retained and rejected candidates. The rejected candidates show where the loss of a restoring stiffness and the merging of two modes limit the search. A rejection by a linear criterion does not mean, however, that the sail would be lost: some unstable passages leave a bounded motion, whereas a design that passes the screen may still be lost by crossing a finite-amplitude threshold. For representative passages, we determine what motion remains and which features of the force law decide it.

Radiation pressure is not a conservative force. The stiffness matrix that couples the sail's offset and tilt is therefore not symmetric, as for a structure under a follower load~\cite{bolotin1963,kirillov2013}. As the wavelength changes, two modes can merge into an oscillation of growing amplitude (\emph{flutter}), or one mode can lose its stiffness and grow without oscillating (\emph{divergence}); the names come from aeroelasticity, where a wing flutters when two of its modes merge and diverges when it twists off statically~\cite{bolotin1963}. We treat these events as finite passages, the subject of the theory of adiabatic invariants and slow passage through resonances and separatrices~\cite{arnold2006,neishtadt1987,neishtadt1986,cary1986,timofeev1978,vasiliev1998}. The sail brings two ingredients to that theory. Its linear dynamics at a fixed wavelength (frozen, in what follows) admits an auxiliary Hamiltonian structure with a possibly indefinite metric~\cite{zhang2020pt}, in which two modes can carry opposite Krein signature~\cite{mackay1986,hagstrom2010,moreno2024}, and it has exceptional points, at which two modes and their frequencies coincide~\cite{kirillov2013}. The leading force law is also reversible; the local reductions developed below admit Hamiltonian descriptions although the full radiation force is not conservative. Their phase portraits identify bounded oscillations, capture into resonance and thresholds for escape, which we test with nonlinear flights on force tables, the optical force and torque tabulated over wavelength and incidence angle~\cite{lin2026}.

Resonant passage can also be used to shape the motion. Capture into resonance produces large changes of action in the dynamics of charged particles~\cite{itin2000captures}, and a swept driving frequency can exploit it to excite nonlinear phonons efficiently~\cite{itin2018chirp}. In the sail the beam is the control. Its width decides which resonances a band crosses and whether the two modes meet in flutter, and a chirp of the laser changes the rate of the sweep, although a faster passage can leave more motion once the nonlinear forces act. The path and the rate of the beam's parameters are therefore part of the dynamical design.

These predictions can be tested in the laboratory without a relativistic flight. Radiation-pressure forces on a tethered silicon-nitride membrane, a model lightsail that acts as a mechanical resonator, have been measured through its motion at picometre resolution, also at oblique incidence~\cite{michaeli2025}, and the transfer of energy between two coupled modes of a nanomechanical resonator swept through their avoided crossing has been observed~\cite{faust2012}. A test of the present theory would calibrate the two coupled modes, including the support's stiffness and damping, program a change of the wavelength, the power or the beam width, and measure the outgoing amplitudes and phases (Sec.~\ref{sec:discussion}).

The examples are the gratings of Ref.~\cite{ls1}; design BB of Ref.~\cite{lin2026}, the broadband reflection--transmission grating of that work for a mission to $0.2c$, under fabrication errors; a two-dimensional patterned sail evaluated in the planar offset--tilt model, a membrane perforated by elliptical holes~\cite{paper3}; and three designs for a Solar-System mission (Fig.~\ref{fig:designs}). Section~\ref{sec:model} sets out the model, its adiabatic invariants and a regime map of the stiffness matrix; Secs.~\ref{sec:linear} and~\ref{sec:nonlinear} treat linear and nonlinear passages; Sec.~\ref{sec:control} the resonances between the modes and the passages that the beam can control; Sec.~\ref{sec:noise} damping and a drifting laser; and Sec.~\ref{sec:discussion} what a designer and an experimenter can compute and measure. Table~S3 of the Supplemental Material (SM)~\cite{sm} summarizes the passages; the SM also holds the tests on force tables, the complete tables of events and examples, and the positions on the regime map of all 11\,685 designs returned by the searches of Ref.~\cite{ls1}, with the reason each was kept or rejected.

\section{The sail as a slowly swept oscillator}\label{sec:model}

\subsection{Equations of motion}

\begin{figure*}
\includegraphics[width=\textwidth]{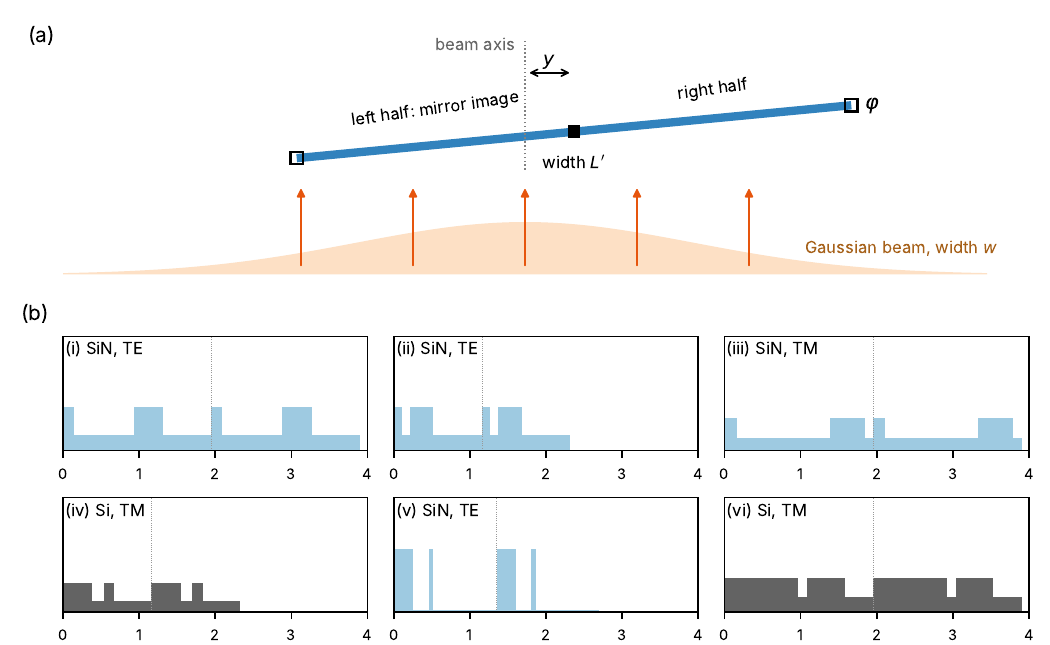}
\caption{The sail and representative gratings. (a) A strip of width $L'$ in a Gaussian beam of width $w$, with lateral offset $y$ and tilt $\varphi$. The halves carry mirror-image gratings; a payload sits at the centre (filled square) or is split between the edges (open squares). (b) Two periods of each unit cell, on a common scale in $\mu$m: ridges of height $h$ on a membrane of thickness $t$, in silicon nitride (light) or silicon (dark), with the beam polarization indicated. Designs (i)--(iv) target $0.05c$: (i) supplies controlled changes of beam width, (ii) represents the screened set, and (iii),(iv) have divergences at launch and inside the band. Design (v) targets $0.2c$; (vi) is a Solar-System design.}
\label{fig:designs}
\end{figure*}

We use the rigid-strip model of Refs.~\cite{lin2026,ls1}. A sail of width $L'$ and mass $m$ has two mirror-image grating panels that deflect light in opposite directions (Fig.~\ref{fig:designs}). It moves along a Gaussian beam of power $P_0$ and radius $w$ at speed $v=\beta c$, with transverse offset $y$ and tilt $\varphi$. The Doppler factor $D=\gamma(1-\beta)$ sets the sail-frame wavelength $s\equiv\lambda'=\lambda_0/D$. Integrating the optical efficiencies over the beam and the two halves gives the thrust, force and torque. In particular,
\begin{equation}
\frac{dt}{d\beta}=\frac{mc^2\gamma^3}{P_{\rm int}D^2Q'_1(0,\lambda')},
\label{eq:flight}
\end{equation}
where $P_{\rm int}$ is the intercepted power and $Q'_1$ the longitudinal efficiency. This fixes the time spent in each wavelength interval.

Write $x=(y/\ell,\varphi)$, with $\ell=L'\sqrt{\Gamma_I}$ the radius of gyration and $\Gamma_I$ the moment of inertia divided by $mL'^2$; $\Gamma_I=1/12$ for a uniform strip. Offset and tilt then carry the same inertia, and
\begin{equation}
\ddot x=K(s)x+C(s)\dot x+N(x,\dot x;s).
\label{eq:eom}
\end{equation}
The blocks $K,C$ are those of Ref.~\cite{lin2026arxiv}; $N$ contains the nonlinear angular response, beam profile and diffraction cut-offs. The stiffness $A=-K$ is generally nonsymmetric. With velocity-dependent forces omitted, its eigenvalues distinguish two oscillations (two positive eigenvalues), divergence (a negative eigenvalue $k$) and flutter (a complex pair), which occurs where the discriminant
\begin{equation}
\Delta=(\operatorname{tr}A)^2-4\det A
\end{equation}
is negative. Divergence grows at $\sqrt{-k}$ along the soft mode. Near a finite-frequency collision, flutter grows at $\sqrt{-\Delta}/(4\bar\omega)$, where $\bar\omega^2=\operatorname{tr}A/2$ and $\sqrt{-\Delta}\ll\bar\omega^2$.

We call an unstable interval an \emph{event}. Its linear growth integral is
\begin{equation}
G=\int\max\Bigl(0,\max_k\operatorname{Re}\xi_k(\lambda'(t))\Bigr)\,dt,
\label{eq:G}
\end{equation}
where $\xi_k$ are the eigenvalues of the linearized motion. As in Ref.~\cite{ls1}, each design has fifteen fabrication variants: the nominal geometry, edge biases of $\pm5$~nm per ridge edge, ridge-height and membrane-thickness errors of $\pm10$~nm, applied separately and in their eight extreme combinations. These errors are applied equally to both halves.

\subsection{A regime map and the selection of designs}\label{sec:plane}

\begin{figure*}
\includegraphics[width=\textwidth]{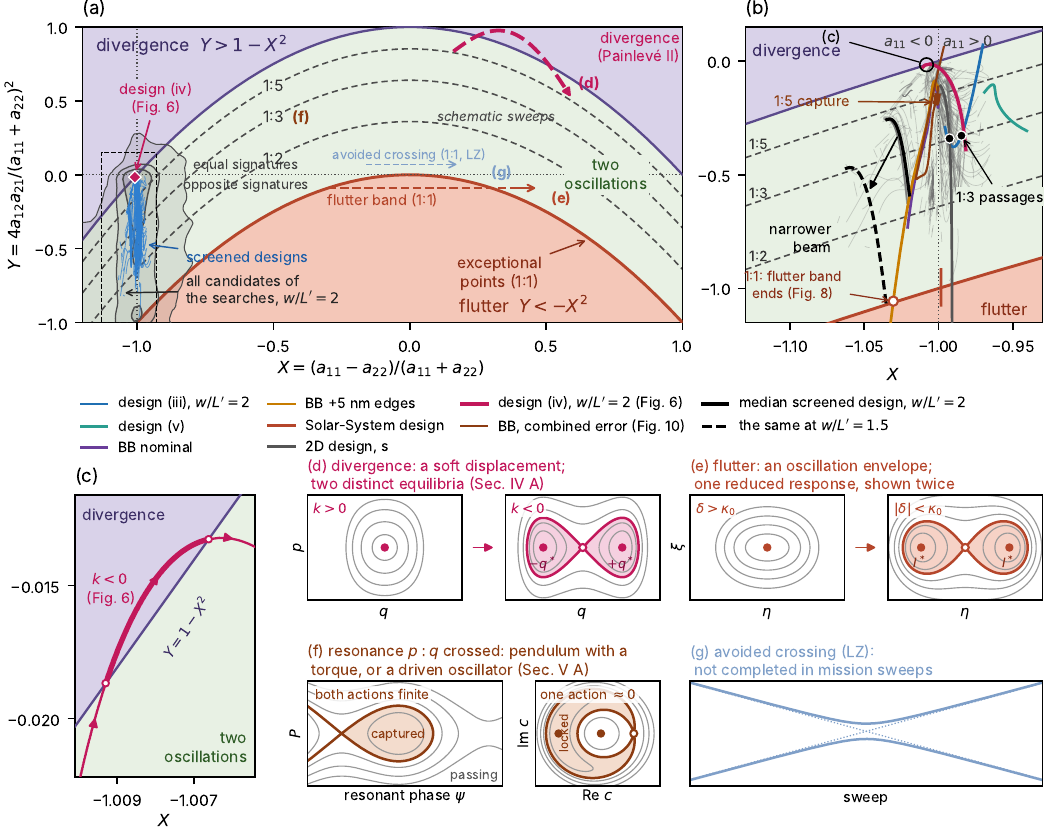}
\caption{Frozen regimes and local nonlinear responses, for $\operatorname{tr}A>0$. (a) Divergence lies above $Y=1-X^2$ and flutter below $Y=-X^2$; their boundaries mark a zero frequency and a mode collision, respectively. Dashed curves mark frequency ratios 2, 3 and 5; dotted lines mark $Y=0$ and $a_{11}=0$. Gray contours enclose 50, 90 and 99\% of the band samples of all search candidates; blue lines are the screened designs. Colored arrows illustrate passages; light blue marks the avoided crossing of (g). (b) Representative trajectories in the populated strip near $X=-1$, identified in the legend. Dots mark 1:3 passages, the bottom open circle an exceptional point, and the thick brown segment a 1:5 lock. Black curves show the median screened design before and after narrowing the beam. (c) The short interior divergence of design (iv), with $k<0$ on the thick segment. (d,e) Shared local geometry with different physical meanings: $\pm q^*$ in (d) are distinct displaced equilibria; the half-angle coordinates in (e) show one reduced oscillatory response twice. (f) Schematic local limits of internal resonance: an interior island and an almost-empty-mode response; shading indicates locked motion. Their assumptions are given in the SM; quantitative capture in the finite-amplitude BB example remains open. (g) Equal-sign avoided crossing, not completed by the computed Doppler-driven mission sweeps; controlled beam-width passages are tested in the SM. Open circles in the phase portraits indicate saddles.}
\label{fig:regime}
\end{figure*}

For $\operatorname{tr}A>0$, two dimensionless coordinates organize the frozen linear dynamics:
\[
X=\frac{a_{11}-a_{22}}{\operatorname{tr}A},\qquad
Y=\frac{4a_{12}a_{21}}{(\operatorname{tr}A)^2}.
\]
The stiffness eigenvalues are $\omega_\pm^2=\tfrac12\operatorname{tr}A(1\pm g)$, with $g=\sqrt{X^2+Y}$. Thus divergence lies above $Y=1-X^2$, flutter below $Y=-X^2$, and two oscillations between them (Fig.~\ref{fig:regime}). Fixed frequency ratios follow the intervening parabolas; for example, 1:3 has $g=0.8$. A flight is a path through this plane. Its intersections with the boundaries and resonance curves identify the local passage problems.

The map explains why the design search samples only part of this landscape. The diagonal stiffnesses satisfy
\begin{equation}
r=\frac{a_{22}}{a_{11}}=\frac{\bar w^2}{4\Gamma_I}
\left(1-\frac{\partial Q_1/\partial\delta}{Q_2}\right),
\label{eq:rdiag}
\end{equation}
where $\bar w=w/L'$ and $\delta$ is here the incidence angle. For the uniform strip at $\bar w=2$, the geometric factor is 12: tilt is much stiffer than offset, and $X=(1-r)/(1+r)$ lies close to $-1$. The 11\,685 search candidates concentrate there before the screen is applied. The screen then selects a narrower part of the strip: all 641 retained designs have $Y<0$ throughout their nominal bands, whereas every candidate with $Y>0$ somewhere in its nominal band is rejected by divergence (SM, Sec.~S4). At fixed $X$, increasing $Y$ lowers the normalized soft eigenvalue $\omega_-^2/\operatorname{tr}A$. Near $X=-1$, the stable region at $Y>0$ is consequently much narrower than that at $Y<0$.

Negative offset stiffness need not make the coupled sail unstable. With
$\chi=a_{12}a_{21}/(a_{11}a_{22})$, one has $Y=\chi(1-X^2)$ and $\det A=a_{11}a_{22}(1-\chi)$. For positive diagonal stiffnesses, divergence occurs at $\chi>1$. When $a_{11}<0<a_{22}$, stability instead requires
\[
1<\chi<\frac{(1+|r|)^2}{4|r|}.
\]
The cross-stiffnesses must then have opposite signs and restore the offset through its coupling to tilt. A symmetric coupling cannot do this: it would give $\det A=a_{11}a_{22}-a_{12}^2<0$. This mechanism operates over part or all of the band in 451 screened designs. Design (iv)'s interior divergence occurs when that coupling becomes insufficient; design (iii)'s launch divergence occurs with both diagonal stiffnesses positive.

Beam width and payload provide controls at fixed grating geometry. Redistributing the payload changes $r$ but leaves $\chi$ and the sign of $\det A$ unchanged, so it cannot cross the zero-stiffness boundary within the $\operatorname{tr}A>0$ regime of the map. Narrowing the beam lowers $r\propto\bar w^2$ and changes $\chi$ only through the beam factors, by at most 18\% in the examples. It can move a design toward flutter. Neglecting that change of beam factors, a design with $c_0<0$ first reaches flutter at
\begin{equation}
\bar w_{\rm fl}=\bar w_0\max_{\lambda'}
\left[e_0-2c_0+2\sqrt{c_0(c_0-e_0)}\right]^{1/2},
\label{eq:wfl}
\end{equation}
where $e_0=a_{11}/a_{22}$ and $c_0=a_{12}a_{21}/a_{22}^2$ are evaluated at $\bar w_0$. The predicted widths are 1.214 for grating (i) and 1.494 for the median screened design, compared with 1.222 and 1.499 on their force tables. A modest beam-width change can therefore expose regimes absent from the nominal search. These controlled examples have not been checked as thermal mission designs.

Equal-sign avoided crossings require a different path: $X$ must traverse zero while $Y>0$ varies sufficiently slowly (Sec.~\ref{sec:zoom}). At the vertex $X=Y=0$, the map alone does not distinguish an exceptional point from a scalar stiffness matrix: the latter occurs only if both cross-stiffnesses vanish.

The map classifies the linear onset, not the final fate. The companion study records a design as oscillatory when every mode has a nonzero frequency, possibly with growth; this operational flag is not a stability test. A divergence fails it, whereas flutter, a growing pair $\pm\sigma\pm i\omega$, passes it and can fail the finite-time growth screen. Neither rejection alone establishes loss: nonlinear restoring forces can keep the resulting motion bounded. Sections~\ref{sec:nonlinear} and~\ref{sec:internal} determine what these passages leave behind.

\subsection{Time scales and symmetry}\label{sec:scales}

The interstellar examples oscillate at a characteristic $\bar\omega\simeq20$~rad/s during flights lasting thousands of seconds, giving $\varepsilon=1/(\bar\omega T)\sim10^{-5}$. Radiation damping has the much smaller natural rate $P/(mc^2)$. Thus
\begin{equation}
\bar\omega\gg1/T,\qquad
\bar\omega\gg|\operatorname{Re}\xi|_{\rm damping}.
\label{eq:scales}
\end{equation}
The accumulated damping can nevertheless matter over a whole flight: it is weak for the least-damped modes of the screened designs, but substantial for BB's faster mode (SM, Table~S1). In the Solar-System examples the Doppler change is small, $\Delta v/c=1.7\times10^{-4}$; laser drift can then dominate the wavelength variation (Sec.~\ref{sec:random}).

Mirror symmetry of the two halves and of the beam gives
\begin{equation}
N(-x,-\dot x;s)=-N(x,\dot x;s).
\label{eq:z2}
\end{equation}
The equilibrium at $x=0$ therefore persists throughout a sweep, and the nonlinear force starts at cubic order. A simple stiffness eigenvalue crossing zero, with nonzero cubic coefficient, gives a pitchfork: a hardening force creates two displaced equilibria, whereas a softening force removes the central well. The same odd symmetry selects the internal resonances that act at low order. Unequal fabrication errors on the two halves break this symmetry and bias the soft mode; Ref.~\cite{ls1} evaluates this bias.

\subsection{Reversibility and local reductions}\label{sec:reversible}

The transverse velocities enter the radiation force through aberration and the Doppler shift. Neglecting these weak terms leaves $\ddot x=K(s)x+N(x;s)$. At frozen $s$, this position-force system is reversible under $t\to-t$, $\dot x\to-\dot x$, and preserves phase volume~\cite{lamb1998}, although its force need not be conservative. Its linear eigenvalues occur in sets $\pm\xi,\pm\bar\xi$, allowing a zero-frequency loss of stability or a finite-frequency collision. The linear part also admits an auxiliary Hamiltonian representation, developed in Sec.~\ref{sec:linear}; the nonlinear force need not preserve that structure.

The specific reductions used below nevertheless have one-degree-of-freedom Hamiltonian descriptions: the isolated soft mode, the reduced reversible 1:1 normal form, and the retained internal-resonance dynamics on an invariant curve. In their averaged amplitude equations, reversibility makes the nonresonant coefficients imaginary: away from resonances the retained nonlinear terms shift frequencies rather than actions. These are local statements about the frozen reductions. A sweep introduces slow transport, and the velocity-dependent forces supply damping or antidamping (Sec.~\ref{sec:noise}).

\subsection{Adiabatic actions and changing mode shapes}\label{sec:adiabatic}

Away from events and resonances, write a mode as $x=q_kv_k(s)$, where $Av_k=\omega_k^2v_k$. Its eigenvector specifies the proportion of offset to tilt, which we call the mode's \emph{shape}. For symmetric stiffness the unit shapes are orthogonal and the action $J_k=E_k/\omega_k$ is adiabatically conserved~\cite{arnold2006}. The familiar amplitude law is then $q_k\propto\omega_k^{-1/2}$.

Nonsymmetric stiffness adds transport of the changing shapes. Choose unit right eigenvectors $v_k$ and dual left eigenvectors $l_k$, with $l_k\cdot v_j=\delta_{kj}$. Projection of an isolated mode gives
\begin{equation}
\ddot q+2(l\cdot\dot v)\dot q+(\omega^2+l\cdot\ddot v)q=0.
\end{equation}
The connection term changes the amplitude even without a velocity-dependent force. The raw modal action $J=(\dot q^2+\omega^2q^2)/(2\omega)$ becomes the invariant action
\begin{equation}
\mathcal J=J\exp\left(2\int l\cdot dv\right).
\label{eq:Jgeom}
\end{equation}
Equivalently, parallel-transported shapes absorb the exponential factor. The physical displacement is independent of the normalization convention. In the adiabatic regime, its amplitude per square root of invariant action is
$R_k=\sqrt{2/\omega_k}\exp(-\int l_k\cdot dv_k)$.

This is the geometric amplification of non-Hermitian adiabatic theory~\cite{garrison1988,singhal2023,ozawa2025}. It depends on the path of the shapes, and is rate independent only while adiabatic transport remains valid. The connection and its relation to the auxiliary metric are developed in Appendix~\ref{app:geometry}. On grating (i), the raw actions change by factors of order $10^2$ while the invariant actions stay within a few percent (SM, Table~S4); the weak damping adds a separate slow contribution (SM, Table~S1).

The two shapes also obey a useful product rule. If $\theta$ is their angle,
\begin{equation}
R_1R_2\sqrt{\omega_1\omega_2}\sin\theta=\mathrm{const}.
\label{eq:product}
\end{equation}
It follows from $\sum_k l_k\cdot dv_k=d\ln\det(v_1,v_2)=d\ln\sin\theta$. Thus amplitudes can grow at fixed actions when the shapes become nearly parallel. Section~\ref{sec:ep} shows this effect near an exceptional point.

\subsection{Where the passage models are needed}\label{sec:map}

Adiabatic transport fails locally when a mode loses its oscillatory character, two modes approach too closely for the imposed sweep rate, or an internal resonance couples their phases. A monotonic Doppler sweep encounters each location once; the outcome is a transfer, an action jump or capture. A wandering wavelength can produce repeated encounters (Sec.~\ref{sec:random}). The roadmap in SM Table~S3 collects the relevant conditions and observables.

We first determine the linear amplification. Once the motion reaches the nonlinear scale, the reduced phase portrait decides whether it remains bounded, crosses a barrier or locks to a moving centre. The distinction between the linear onset and this nonlinear outcome is the basis of the following sections.

\section{Linear passages and geometric amplification}\label{sec:linear}

\subsection{Two-mode passages}

Near a collision of two oscillatory modes, averaging over their fast common phase gives
\begin{equation}
i\dot a=H(t)a,\qquad
H=\begin{pmatrix}\alpha t&\kappa_{12}\\\kappa_{21}&-\alpha t\end{pmatrix}.
\label{eq:lz}
\end{equation}
For $A=\bar\omega^2I+\bigl(\begin{smallmatrix}d&b\\c'&-d\end{smallmatrix}\bigr)$, the detuning is $\delta\equiv\alpha t=d/(2\bar\omega)$ and $\kappa_{12}\kappa_{21}=bc'/(4\bar\omega^2)$. We first take the real couplings constant and choose $\alpha>0$. Their product $\kappa=\kappa_{12}\kappa_{21}$ decides the passage: equal signs give an avoided crossing; opposite signs give a finite interval of flutter between two exceptional points.

The same distinction follows from the frozen auxiliary Hamiltonian structure. For nonzero cross-stiffnesses,
$M=\operatorname{diag}(a_{21},a_{12})$ satisfies $MA=A^{\mathsf T}M$, and the undamped system conserves
\begin{equation}
E_M=\tfrac12\dot x^{\mathsf T}M\dot x+\tfrac12x^{\mathsf T}MAx.
\label{eq:EM}
\end{equation}
With $p=M\dot x$, this is generated by $H_M=\tfrac12p^{\mathsf T}M^{-1}p+\tfrac12x^{\mathsf T}MAx$. It is an auxiliary energy, not generally the sail's mechanical energy. A stable mode has Krein signature $\sigma_j=\operatorname{sgn}(v_j^{\mathsf T}Mv_j)$~\cite{mackay1986,hagstrom2010,moreno2024}. The two stable modes have equal signatures when $a_{12}a_{21}>0$ and opposite signatures when $a_{12}a_{21}<0$; a flutter collision occurs in the latter sector. These signatures refer to the chosen frozen structure. They are not conserved energies of the swept nonlinear sail (Appendix~\ref{app:krein}).

The amplitudes in Eq.~\eqref{eq:lz} conserve $a^\dagger\eta a$, with $\eta=\operatorname{diag}(1,\kappa_{12}/\kappa_{21})$. For an incoming state of unit amplitude in the first component, the exact connection is
\begin{align}
|a_1(+\infty)|&=e^{-\pi\kappa/(2\alpha)},\nonumber\\
|a_2(+\infty)|^2&=\left|\frac{\kappa_{21}}{\kappa_{12}}\right|
\left|1-e^{-\pi\kappa/\alpha}\right|.
\label{eq:connection}
\end{align}
Appendix~\ref{app:weber} gives the Weber-equation connection. For $\kappa>0$ this is the Landau--Zener exchange law, which also applies to classical oscillators~\cite{landau1932,zener1932,landau1977,novotny2010,faust2012}. For $\kappa<0$, a real rescaling first equalizes the coupling magnitudes; a phase change then gives the $\mathcal{PT}$-symmetric two-level passage through two exceptional points solved in Ref.~\cite{longstaff2019}. This second case supplies the flutter amplification used below.

\subsection{Flutter bands}\label{sec:flutterlin}

Write $\kappa=-\kappa_0^2$. The instantaneous growth rate inside the band is $\sqrt{\kappa_0^2-\alpha^2t^2}$, whose integral is $G=\pi\kappa_0^2/(2\alpha)$. Equation~\eqref{eq:connection} gives $|a_1(+\infty)|=e^G$: within this normal form, the growth integral is the exact exponent at any sweep rate. In terms of the peak rate $R_{\max}$, wavelength width $W$ and sweep rate $\dot s>0$,
\begin{equation}
G=\frac{\pi}{4}\frac{R_{\max}W}{\dot s}.
\label{eq:Gformula}
\end{equation}

Normalize the amplitudes so that the conserved form is $|a_1|^2-|a_2|^2$. The transfer matrix then satisfies
\begin{gather}
|U_{11}|=|U_{22}|=e^G,\qquad |U_{12}U_{21}|=e^{2G}-1,\nonumber\\
\sigma_{\max}=e^G+\sqrt{e^{2G}-1}.
\label{eq:svd}
\end{gather}
Thus $G$ fixes both the growth of an incoming mode and transfer to the other one. Even $G=0.1$ permits a worst-case amplitude gain of 1.58. These singular values refer to the action-normalized amplitudes. If the coupling magnitudes differ, the required rescaling is nonunitary; the gain in physical offset, tilt and their rates follows after mapping back to the selected physical norm~\cite{ls1}.

\subsection{Divergence and one-sided events}\label{sec:divlin}

A soft mode obeys $\ddot q+k(t)q=0$. Approximating a local stiffness minimum by a parabola gives the real Weber problem~\cite{landau1977}. The signed exponent
\[
G_s=-\frac{\pi k_{\min}}{\sqrt{2\ddot k}}
\]
equals $G=\int\sqrt{-k}\,dt$ for a divergence and remains informative for a restoring near miss, $k_{\min}>0$. The Bogoliubov coefficients obey $|\beta|^2=e^{2G_s}$, $|\alpha|^2=1+e^{2G_s}$, giving the worst-case gain
\[
\sqrt{1+e^{2G_s}}+e^{G_s}
\]
in the normalized scattering variables. It is $1+\sqrt2$ when the stiffness just touches zero. Clipping $G_s$ at zero would assign every restoring near miss the same $G=0$ and lose this information. In the screened interstellar designs, the largest $G_s$ at an interior minimum is $-36.7$; their close approaches to zero stiffness occur at the band ends instead.

If launch or the end of the flight cuts the event, only one turning point is crossed. For a slow one-sided divergence the connection gives $\sigma_{\max}\simeq\sqrt2e^G$, compared with $2e^G$ for a strong whole event. Equation~\eqref{eq:Gformula}, based on a complete band, also overestimates the one-sided quadrature by about 18\%. Such connection factors must be included when relating $G$ to an actual amplification. Decay before entry can delay growth in slow bifurcations~\cite{neishtadt1987,neishtadt1988}, but it is too weak in these flights to produce an appreciable delay.

\subsection{Comparison with the force-table dynamics}\label{sec:events}

\begin{figure*}
\includegraphics[width=\textwidth]{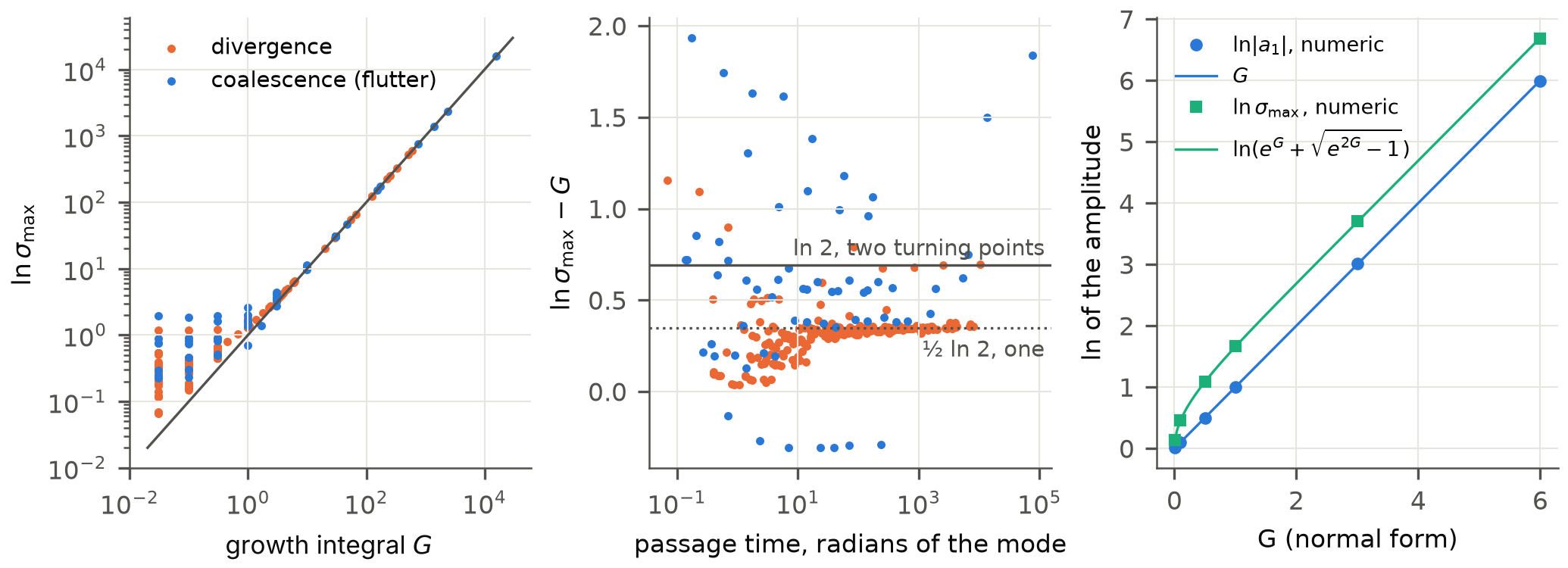}
\caption{Linear passage tests. Left: the logarithmic propagator gain $\ln\sigma_{\max}$ against the numerical growth integral $G$, with power varied to change the traversal time. Middle: $\ln\sigma_{\max}-G$, compared with the slow-divergence connection factors $\ln2$ (two turning points) and $\tfrac12\ln2$ (one). Right: direct integration of the two-mode normal form compared with Eqs.~\eqref{eq:connection} and~\eqref{eq:svd}. The norms and event inventory are given in SM Sec.~S2.}
\label{fig:passage}
\end{figure*}

We compare three distinct quantities: the local estimate~\eqref{eq:Gformula}, the growth integral~\eqref{eq:G} on a fine wavelength scan, and the gain of the full linear propagator (Fig.~\ref{fig:passage}). The first two estimate $G$; the third tests its conversion into amplitude. The calculations include the unstable fabrication variants of our designs and BB, together with Solar-System examples at reduced beam width (SM, Table~S2). For the one-sided divergences, the median $\ln\sigma_{\max}-G$ is 0.344, close to $\tfrac12\ln2=0.347$. Whole slow divergences give the corresponding $\ln2$ correction. Launch-truncated flutter bands scatter more because their connection depends on the launch position within the band (SM, Sec.~S2).

The full nonlinear integrator agrees with the linear system at small amplitude once its step is converged. The complete power-scaling and convergence tests are in SM Sec.~S2. Variations of the coupling asymmetry can add geometric transport to the local connection; on the flutter bands of grating (i) that graze the parabola of exceptional points it accounts for most of the excess over Eq.~\eqref{eq:svd} (SM, Sec.~S2).

\begin{figure}
\includegraphics[width=\columnwidth]{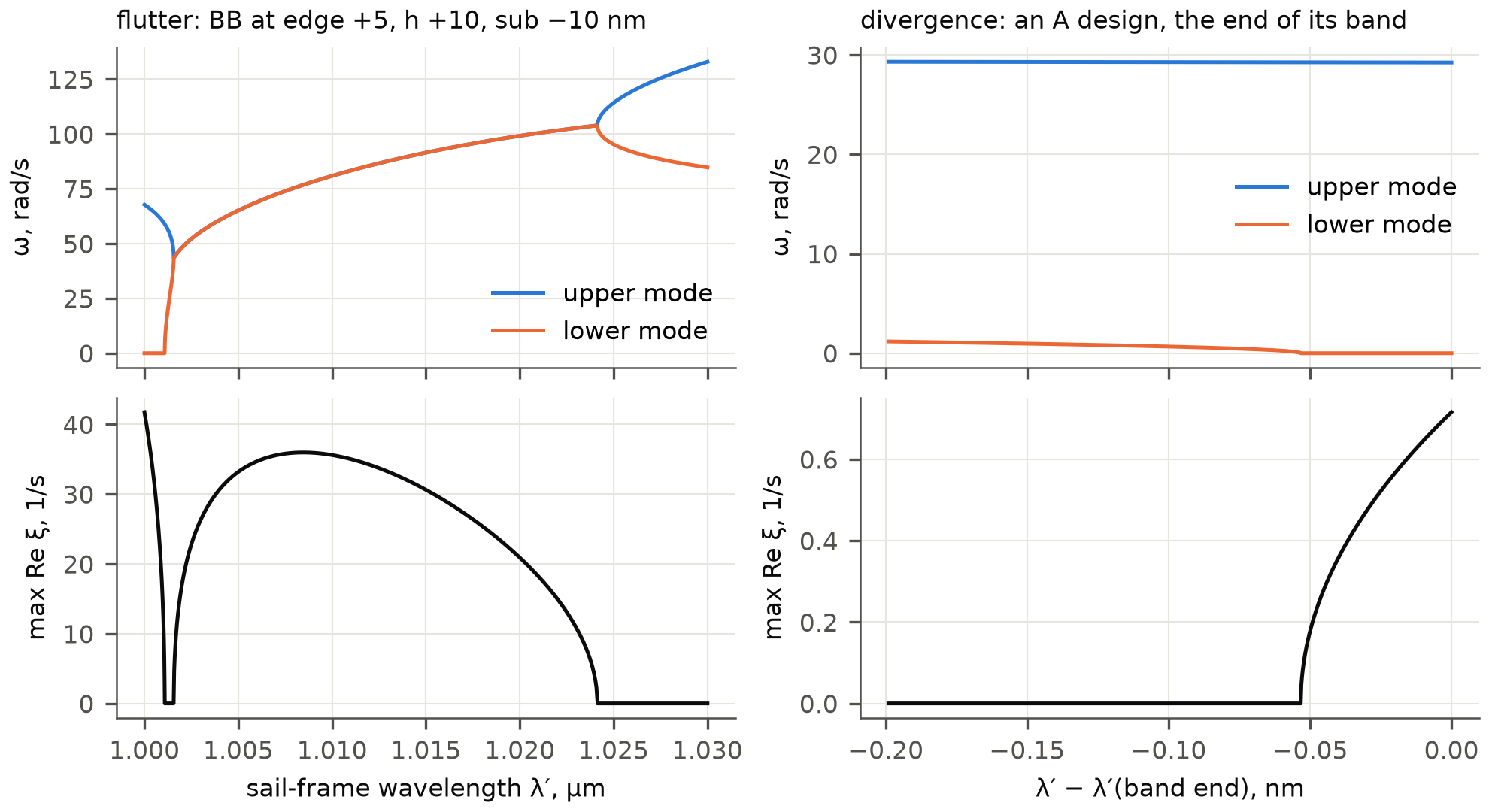}
\caption{Two different linear onsets. Frequencies (top) and largest growth rate (bottom) along the sweep. Left: BB with combined fabrication errors has a short nonoscillatory interval at launch, followed by a flutter band where two finite frequencies merge. Right: an interstellar design loses its soft-mode stiffness near the end of the band.}
\label{fig:event}
\end{figure}

The examples also illustrate why the force tables must resolve the dynamical event rather than only the optical efficiencies (Fig.~\ref{fig:event}). The soft-mode divergences of our designs are much narrower than the optical features that produce them; small errors in those efficiencies can change the sign of a nearly vanishing stiffness~\cite{ls1}. BB's unstable variants predominantly flutter. Near the end of its band, a nearby diffraction cut-off introduces an additional finite-amplitude limit (Sec.~\ref{sec:bb}).

\subsection{Approach to an exceptional point}\label{sec:ep}

\begin{figure*}
\includegraphics[width=0.78\textwidth]{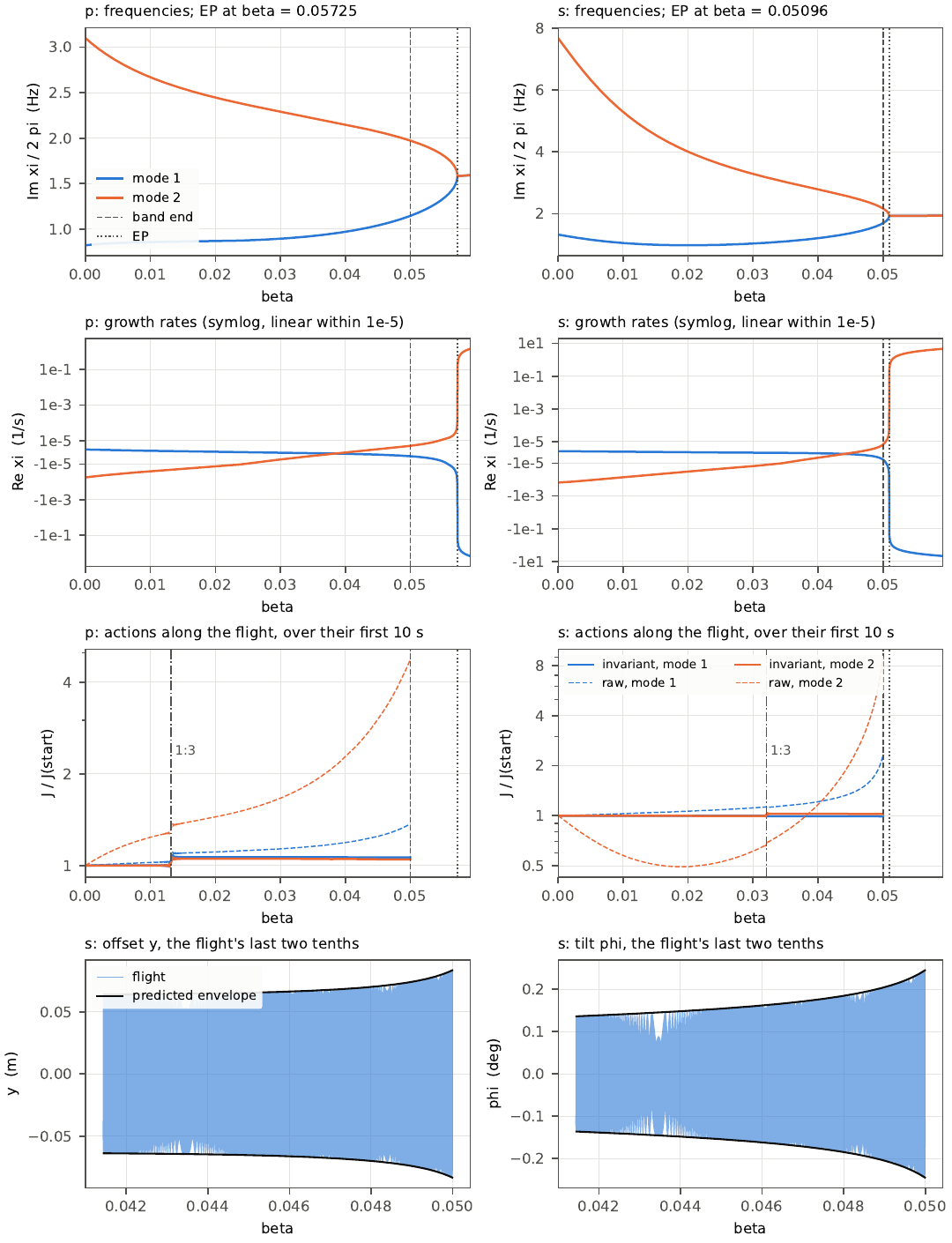}
\caption{A two-dimensional sail approaching an exceptional point, in $p$ (left) and $s$ (right) polarization. Row 1: frequencies through the flight's end (dashed) and the exceptional point (dotted), located on an extended force table. Row 2: growth rates, showing the weak damping split before flutter. Row 3: invariant actions with damping removed (solid), and raw actions (dashed), normalized by their early-flight values; the dash-dotted line marks 1:3. Row 4: late offset and tilt in $s$, with the envelope predicted from constant invariant actions.}
\label{fig:ep}
\end{figure*}

Amplitude can also increase without entering an unstable band. Figure~\ref{fig:ep} shows a silicon-nitride membrane with four elliptical holes per Cairo-type cell~\cite{paper3}, screened for a mission to $0.05c$. Its nominal flights reach the target speed, yet offset and tilt rise near the end. The mode frequencies remain distinct, and the invariant actions, after removing damping, stay almost constant outside the 1:3 passage. An envelope reconstructed from those actions and the changing mode shapes reproduces the late rise. The amplification is therefore geometric.

The coupling product is negative throughout the band. Extending the force table locates an exceptional point just beyond the flight: about 1.1~nm away in $s$ polarization and 8.2~nm in $p$. As the point is approached, the gap closes with the square-root law and the mode shapes become parallel. Their amplitudes then grow at fixed actions according to Eq.~\eqref{eq:product}. The division of that amplification between the branches depends on the asymmetry $\rho=|a_{12}/a_{21}|$ and its variation along the path; Appendix~\ref{app:geometry} gives the general expressions. On grating (i), a varying $\rho$ makes one branch take almost all the amplification, despite the shared product rule (SM, Sec.~S2).

In the symmetrized basis of Eq.~\eqref{eq:lz}, the two branches obey the same closed-form law. Writing $\mu=\sqrt{\delta^2-\kappa_0^2}$, their gap is $2\mu$ and a mode of unit action has squared Euclidean norm $|\delta|/\mu$. Hence
\begin{equation}
\frac{R(\mathrm{gap})}{R(\infty)}=
\left[1+\left(\frac{2\kappa_0}{\mathrm{gap}}\right)^2\right]^{1/4}.
\label{eq:Rgap}
\end{equation}
Near the point, $R\propto\mathrm{gap}^{-1/2}$ while the carrier frequencies remain finite. This differs from the ordinary $\omega^{-1/2}$ amplification of a softening isolated oscillator. The factor $|\delta|/\mu$ is the square root of the pair's Petermann factor~\cite{berry2003petermann}; the force-table scaling tests are in SM Sec.~S10.

Equation~\eqref{eq:Rgap} assumes adiabatic following. At any finite sweep rate that assumption eventually fails as the gap closes, so the law cannot be continued through coalescence. The eigenvector condition number provides a practical margin in the specified normalized basis,
\[
\kappa_{\rm opt}=\left(\frac{|\delta|+\kappa_0}{|\delta|-\kappa_0}\right)^{1/2}.
\]
It is not a physical norm invariant under arbitrary rescaling of offset and tilt. For the two-dimensional example, the largest physical propagator gains occur near the flight's end, before the exceptional point. Distance to that point is therefore useful design information that the clipped growth integral $G$ does not contain.

Weak velocity-dependent forces further split the rates and move the onset ahead of the undamped collision. This illustrates the sensitivity of nonconservative stability to damping~\cite{kirillov2013}; the quantitative rates and extended spectra are reported with the force-table tests. The relevant conclusion is that a nearby collision can matter even when a mission ends on its oscillatory side.

\section{Nonlinear passages: bounded motion, capture and escape}\label{sec:nonlinear}

Linear growth describes the departure from equilibrium, but not necessarily the motion left after a passage. Nonlinearity becomes important when the cubic and linear forces are comparable, at an amplitude $q_{\rm nl}\sim\sqrt{|k|/|c|}$ for the soft-mode equation below. Whether a passage reaches this scale depends on both its growth and its seed: roughly, $G\gtrsim\ln(q_{\rm nl}/|q_{\rm seed}|)$, with $q_{\rm seed}$ the growing component of the initial perturbation. Once it does, the nonlinear force and the sweep determine the outcome.

Divergence and flutter have different linear onsets, but can share a local nonlinear separatrix geometry [Fig.~\ref{fig:regime}(d,e)]. In divergence the reduced variable is a signed displacement, and hardening creates two distinct displaced equilibria. In flutter it is the envelope of a continuing oscillation. We first derive the action left by a hardening soft mode, then use this shared structure to organize bounded flutter, capture and escape thresholds.

\subsection{Divergence: capture into a well and escape}\label{sec:divergence}

\begin{figure*}
\includegraphics[width=0.85\textwidth]{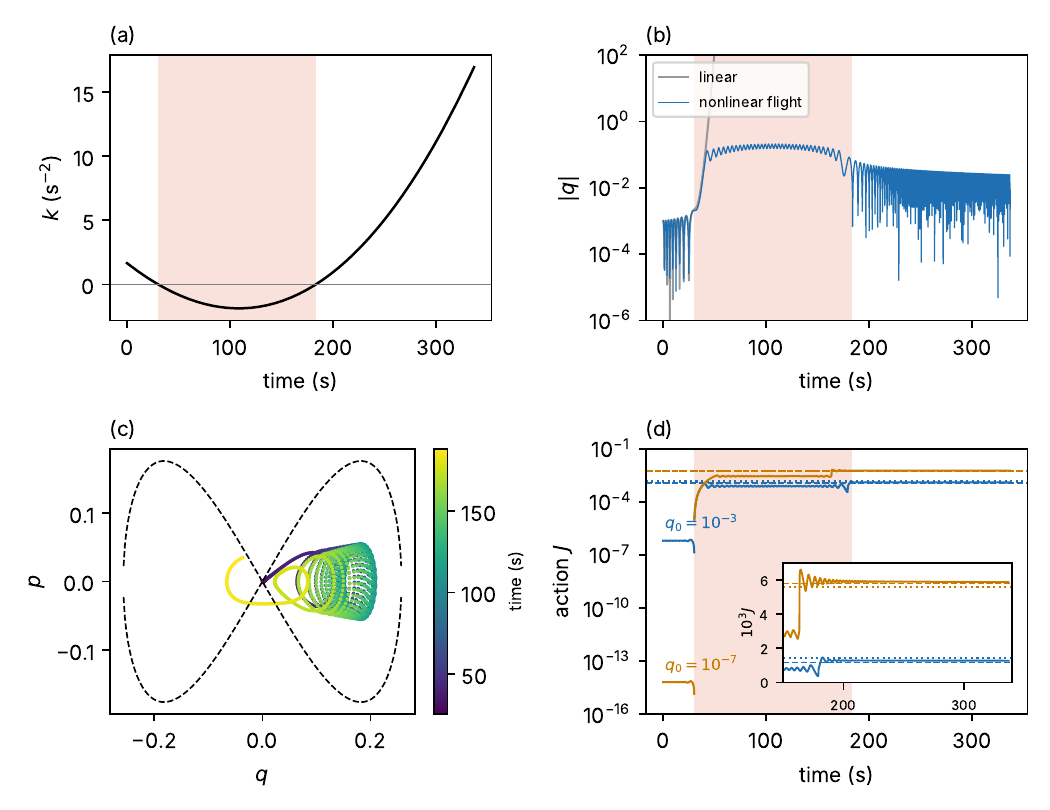}
\caption{A complete hardening-divergence passage on design (iv) of Fig.~\ref{fig:designs}. (a) Soft stiffness along the flight; shading marks $k<0$. (b) Soft coordinate from $q_0=10^{-3}$: the linear solution (grey) grows by $e^{164.9}$, whereas the nonlinear flight (blue) enters a displaced well and returns with a small oscillation. (c) Phase-plane trajectory, coloured by time; dashed, the separatrix at the minimum stiffness. (d) Action for $q_0=10^{-3}$ and $10^{-7}$, harmonic before the event and evaluated in the reduced potential afterward. Dotted: twice the predicted action in a well, from Eqs.~(S3) and~(S4) of the SM with the flight's $k(t)$. Dashed: the final action including the measured exit phase in Eq.~\eqref{eq:Jexit}. Inset: the final actions on a linear scale. The smaller seed leaves more action, as the logarithm in Eq.~\eqref{eq:Jstar} predicts.}
\label{fig:anatomy}
\end{figure*}

Figure~\ref{fig:anatomy} follows a sail through an interior divergence. As the Doppler shift sweeps design (iv) across 6.6~nm, its soft stiffness becomes negative for 153~s and then recovers. This is the shallow excursion across $Y=1-X^2$ in Fig.~\ref{fig:regime}(c). The linear exponent is $G=164$: a few millimetres of initial offset would grow by about $e^{165}$ in the linear equations. Instead, the nonlinear flight enters a well at an offset of about 0.5~m and a tilt of $0.6^\circ$, oscillates there, and returns to the beam axis as the well closes. An initial oscillation $10^4$ times smaller leaves 4.6 times more action. The following reduction explains why the residual motion depends logarithmically on the seed rather than exponentially on $G$.

\emph{The soft mode.} Let $v$ and $l$ be the right and left eigenvectors of $A$ for its smaller eigenvalue $k(s)$, with $l\cdot v=1$. Writing $x=qv+\dots$ and projecting Eq.~\eqref{eq:eom} gives
\begin{equation}
\ddot q=-k(s)\,q-c(s)\,q^3+O(q^5,\varepsilon^2q),\qquad c=-\,l\cdot N_3(v),
\label{eq:soft}
\end{equation}
where $N_3$ is the cubic part of $N$. Symmetry excludes a quadratic term. We neglect the velocity-dependent forces and use the parallel-transport normalization, $l\cdot\partial_sv=0$ (Sec.~\ref{sec:adiabatic}); in another normalization the projection adds $-2(l\cdot\dot v)\dot q$, at the same slow order as separatrix-crossing effects. Equation~\eqref{eq:soft} is then Hamiltonian,
\[
H=\tfrac12p^2+\tfrac12k(s)q^2+\tfrac14c(s)q^4,
\]
and its action is the invariant action of Eq.~\eqref{eq:Jgeom}. The reduction requires an isolated soft mode, small higher-order forces and negligible damping over the event. For $c>0$, loss of stability at $k=0$ creates two wells at $q^*=\pm\sqrt{-k/c}$: a supercritical pitchfork. For $c<0$ the bifurcation is subcritical (Sec.~\ref{sec:softening}).

Of the 31 divergences of the designs of Ref.~\cite{ls1}, 29 have a positive cubic coefficient and two soften. In the event of Fig.~\ref{fig:anatomy}, $c$ varies only from 54 to 58~s$^{-2}$, and the unit-length and parallel-transport normalizations differ by less than 0.1\%. The detailed coefficient checks are given in the SM, Sec.~S14.

\emph{Separatrix crossings.} For $c>0$, $k<0$, the quartic potential confines the frozen motion. Its separatrix divides orbits within one well from orbits surrounding both and encloses the action
\begin{equation}
J_{\rm sep}=\frac{1}{2\pi}\oint_{\rm sep}\dot q\,dq=\frac{4\kappa^3}{3\pi c},\qquad \kappa\equiv\sqrt{-k},
\label{eq:Jsep}
\end{equation}
half in each lobe. Away from it, $J=(2\pi)^{-1}\oint\dot q\,dq$ is an adiabatic invariant. At a crossing the leading action follows the enclosed area: entering one well halves the action and leaving it doubles the action, with phase-dependent jumps of order $\varepsilon$~\cite{timofeev1978,cary1986,neishtadt1986}. An orbit with $J_0\gg|\dot k|/c$ therefore recovers $J_0$ after a complete event, up to these jumps.

The small seeds in Fig.~\ref{fig:anatomy} lie below this scale. They linger near the newly unstable origin while the separatrix grows, then enter a well. Their capture time is logarithmic in the growing seed amplitude. The passage has three stages: entry into the well, adiabatic motion inside it, and exit through the shrinking separatrix.

\emph{Entry: the second Painlev\'e equation.} Near the crossing, write $k=-a(t-t_c)$, where $a=\dot k_{\rm in}>0$ is the magnitude of the entry rate, and approximate $c$ as constant. With
\[
\tau=a^{1/3}(t-t_c),\qquad q=(2/c)^{1/2}a^{1/3}U,
\]
Eq.~\eqref{eq:soft} becomes the second Painlev\'e equation,
\begin{equation}
U''=\tau U-2U^3.
\label{eq:PII}
\end{equation}
This is the local equation for slow passage through a pitchfork~\cite{maree1996}. It also underlies the semiclassical passages studied by Itin and T\"orm\"a in many-body Landau--Zener, Dicke and Lipkin--Meshkov--Glick models~\cite{itin2009lz,itin2009dicke}; related developments are discussed in Refs.~\cite{sinitsyn2016,sun2016}. The connection transfers directly to the sail because the reduced equation, rather than the microscopic origin of the force, determines the local passage.

The Painlev\'e action $I$ and the sail action are related by $J=(2a/c)I$. The connection formula~\cite{itin2009dicke}
\begin{equation}
I_+=\frac{1}{2\pi}\ln\frac{1+|p|^2}{2|\operatorname{Im}p|},\qquad |p|^2=e^{2\pi I_-}-1,
\label{eq:PIIconn}
\end{equation}
maps the incoming action $I_-$ and phase, which fixes $\arg p$, to the outgoing action $I_+$ in a well. Here $p$ is the connection parameter, not the mechanical momentum used above. For small $I_-$,
\[
I_+\simeq\frac{1}{4\pi}\ln\frac{1}{8\pi I_-\sin^2\chi},
\]
with $\chi$ the incoming phase at the crossing. Returning to the sail variables gives
\begin{equation}
I_{\rm w}=\frac{\dot k_{\rm in}}{2\pi c}\,\ln\frac{\dot k_{\rm in}}{4\pi c\,J_0\sin^2\chi}.
\label{eq:Iwell}
\end{equation}
Thus the action in a well is set at capture by the entry rate and the hardening, with only a logarithmic memory of $J_0$. When $k(t)$ curves between the crossing and capture, the separatrix-crossing asymptotics~\cite{cary1986,neishtadt1986} give the time of capture and the action in the well (SM, Sec.~S6).

\emph{Exit.} As $k$ rises, the separatrix shrinks. When one lobe encloses the area $2\pi I_{\rm w}$, the orbit leaves it. Its action doubles and acquires the separatrix jump~\cite{timofeev1978,cary1986,neishtadt1986}
\begin{equation}
J_{\rm end}=2I_{\rm w}+\frac{2\dot k_{\rm out}}{\pi c}\,\ln\bigl(2\sin\pi\xi\bigr),
\label{eq:Jexit}
\end{equation}
where $\dot k_{\rm out}>0$ is the exit rate and $\xi$ is the crossing pseudo-phase, uniform on $(0,1)$ for the phase ensemble. Combining entry and exit,
\begin{align}
J_{\rm end}&=\frac{\dot k_{\rm in}}{\pi c}\,\ln\frac{\dot k_{\rm in}}{4\pi c\,J_0\sin^2\chi}
+\frac{2\dot k_{\rm out}}{\pi c}\,\ln\bigl(2\sin\pi\xi\bigr),\nonumber\\
\langle J_{\rm end}\rangle&=\frac{\dot k_{\rm in}}{\pi c}\,\ln\frac{\dot k_{\rm in}}{\pi c\,J_0}.
\label{eq:Jstar}
\end{align}
The average is over both phases. The entry rate sets the leading logarithm; the exit jump has zero mean and standard deviation $\dot k_{\rm out}/(\sqrt3c)$. The event's depth does not enter this local asymptotic law, provided the orbit has time to reach the nonlinear scale and be captured. For an initial amplitude $q_0$ at frequency $\omega_0$, the mean can equivalently be written
\[
\langle J_{\rm end}\rangle=\frac{2\dot k_{\rm in}}{\pi c}\ln\frac{q_*}{q_0},\qquad
q_*^2=\frac{2\dot k_{\rm in}}{\pi c\omega_0}.
\]
An incoming phase with a small growing component delays capture and increases the retained action; an exit close to the saddle produces a downward jump. The linear exponent determines whether the nonlinear stage is reached, roughly $G\gtrsim\tfrac12\ln(J_{\rm sep}/J_0)$, but does not multiply its final action.

\begin{figure*}
\includegraphics[width=\textwidth]{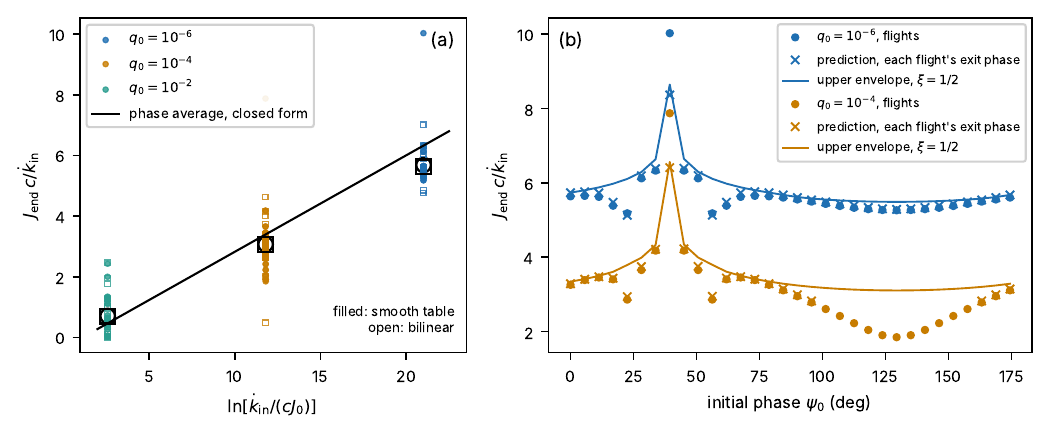}
\caption{Final action after the divergence of Fig.~\ref{fig:anatomy}: 96 flights at three initial amplitudes and 32 phases each. Filled symbols use smooth angular interpolation of the force table; open symbols use bilinear interpolation. Actions are in units of $\dot k_{\rm in}/c$, with $c$ at capture. (a) Final action against the logarithm of the inverse initial action; line, the mean law~\eqref{eq:Jstar}; large symbols, phase averages. (b) Phase dependence for the smooth table: flights (dots), predictions using each resolved exit phase (crosses), and the upper envelope $\xi=1/2$ (lines). The peak near $40^\circ$ is a delayed entry with $\sin\chi\approx0$; the dips are exits near the saddle.}
\label{fig:gamma}
\end{figure*}

\emph{Comparison with flights.} The 96 flights in Fig.~\ref{fig:gamma} span three seed amplitudes and 32 initial phases each. All leave the event bounded. With no fitted parameter, Eqs.~(S3) and~(S4) of the SM predict the action in the well to a median error of 2\% for the two smaller seeds. Including the resolved exit phase reproduces the phase-dependent final actions with correlations of 0.98--0.99. The phase-averaged local law~\eqref{eq:Jstar} overestimates the measured means by 11\%; allowing for the curvature of $k(t)$ brings the mean within 3\%. The largest seed has only a small logarithm and lies outside the asymptotic range. The full comparisons and phase-resolution details are recorded in the SM, Sec.~S6.

The force model matters near a shallow instability: the 30-harmonic flight table gives $G=164$, whereas the 40-harmonic event scan gives $G=123$ (SM, Table~S2). This difference comes from a small change in the angular derivative of the optical force. The passage law is therefore tested against the coefficients of the same force table used for the flight. Both values of $G$ are sufficient for the seeds considered here to reach the nonlinear stage. The residual action is then governed by the rate of the stiffness crossing and by hardening, as in the slow symmetry-breaking transitions described by Eq.~\eqref{eq:PII}.

\subsection{Divergences at launch and at the end of the band}\label{sec:hardening}

Most divergences in the selected designs are cut short by launch or by the end of the wavelength band. Their leading outcomes follow from the same separatrix geometry, with tests in the SM, Sec.~S6.

\emph{Launch inside a divergence.} Suppose $k(s_0)<0$, the sail starts near the unstable origin, and $k$ rises so that the separatrix shrinks. An orbit leaving the saddle lies outside the shrinking separatrix and keeps approximately its area at launch:
\begin{equation}
J_{\rm end}=J_{\rm sep}(s_0)=\frac{4\,|k(s_0)|^{3/2}}{3\pi c}.
\label{eq:launch}
\end{equation}
This is the small-seed, slow-sweep result when the orbit leaves the saddle before the stiffness changes appreciably. Applying the separatrix-crossing asymptotics~\cite{cary1986,neishtadt1986} to the delay near the saddle gives the correction
\begin{equation}
J_{\rm end}=J_{\rm sep}(s_0)-\frac{\dot k}{\pi c}\,\ln\frac{2\dot k}{\pi c\,\sigma_0\,g_0^2},\qquad g_0=q_0+\dot q_0/\sigma_0,
\label{eq:launchcorr}
\end{equation}
where $\sigma_0=|k(s_0)|^{1/2}$, $\dot k$ is the rate at launch, and $g_0$ is twice the growing component. The correction must remain small for this expansion to apply. A larger orbit already outside the separatrix keeps its own action; to leading order, $J_{\rm end}=\max[J_0,J_{\rm sep}(s_0)]$. The model sweeps and the TM-design flights support this distinction between a separatrix-set action and an action inherited from launch.

\emph{Flight ending inside a divergence.} In the slow limit, a small seed enters one of the wells and ends oscillating about $q^*=\pm\sqrt{-k_{\rm end}/c}$, with the action~\eqref{eq:Iwell} fixed at capture. The endpoint sets the displaced equilibrium; the entry sets the oscillation around it. The selected designs' band-end events are faster on the soft-mode scale: $\dot k/|k_{\rm end}|^{3/2}=0.11$--1.5. Their flights remain close to the linear prediction while the amplitude is below about a tenth of the well's position. Thus the slow-passage endpoint formula should not be applied solely because the optical sweep is slow compared with the stiff mode.

\subsection{Softening: a barrier}\label{sec:softening}

For $k>0$, $c<0$, the frozen potential has barriers at $q_b=\pm\sqrt{k/|c|}$, of height $E_b=k^2/(4|c|)$ above the central minimum. Energy above this barrier allows escape from the central well in the one-mode model. For $k\le0$ that well is absent. The danger is therefore a finite-amplitude threshold, which a linear growth exponent alone cannot describe.

This criterion is local and frozen. Along a sweep,
\[
\frac{dE}{dt}=\tfrac12\dot kq^2+\tfrac14\dot cq^4,
\]
so a changing stiffness can either raise the energy above the barrier or restore confinement before escape. Coupling to the other mode can also alter the outcome. The softening events and launch-barrier margins of the selected designs are examined in Ref.~\cite{ls1}. A subcritical flutter edge has an analogous threshold in its envelope dynamics (Sec.~\ref{sec:flutter}).

\subsection{Flutter at finite amplitude}\label{sec:flutter}

In flutter, two modes continue to oscillate while their envelope grows. Nonlinear changes of their frequencies and coupling can create an elliptic envelope centre and a surrounding separatrix. A small seed can overshoot the centre's amplitude and pulsate; it need not settle there. Near a subcritical edge, the reduced dynamics instead gives an escape threshold. We first isolate detuning as a mechanism that bounds flutter, then state the more general reversible reduction.

\begin{figure}
\includegraphics[width=0.8\columnwidth]{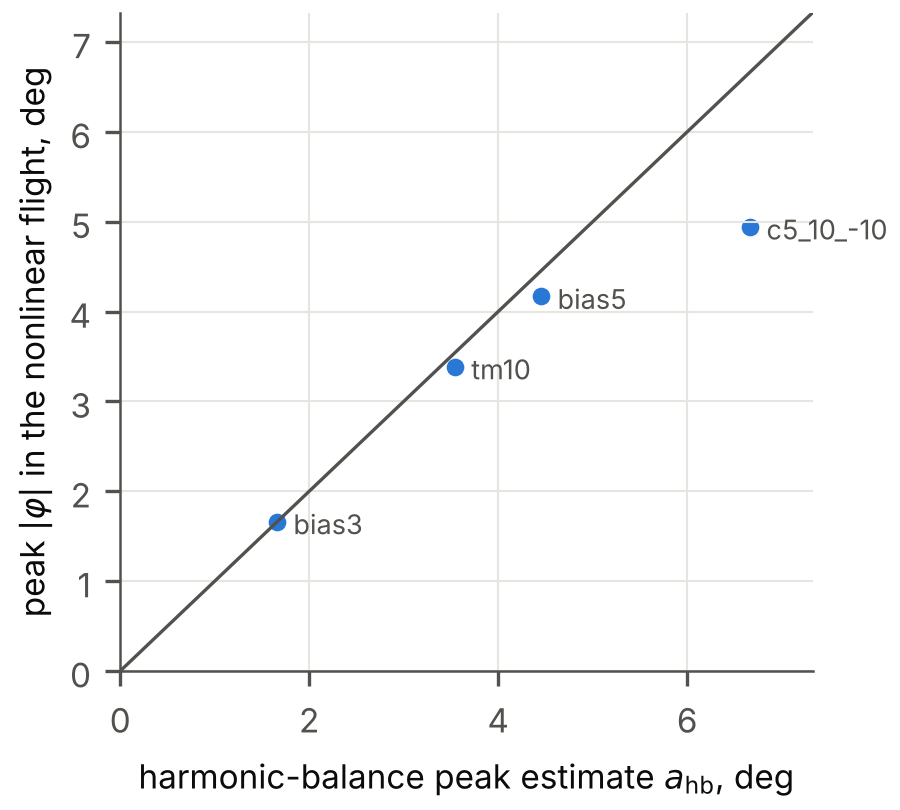}
\caption{Nonlinear flutter of design BB under fabrication errors: peak tilt in flights against the harmonic-balance peak estimate $a_{\rm hb}$ obtained along the linear mode shape. Near an edge, $a_{\rm hb}\approx\sqrt2\,a^*$ estimates the first pulsation peak, rather than the centre amplitude $a^*$. Labels identify edge bias $+3$ or $+5$~nm, membrane error $-10$~nm, and the combined edge/ridge/membrane error $(+5,+10,-10)$~nm.}
\label{fig:saturation}
\end{figure}

At flutter onset, two imaginary eigenvalue pairs collide; inside the band they form $\pm\sigma\pm i\bar\omega$. The local model is the reversible nonsemisimple 1:1 resonance, whose finite-order frozen normal forms admit an integrable reduced dynamics~\cite{iooss1993}. To expose the detuning mechanism, retain only the cubic frequency shifts in Eq.~\eqref{eq:lz}. Cubic corrections to the coupling occur at the same order and can change the edge type; they are included in the general reduction below. In the basis $\kappa_{12}=-\kappa_{21}=\kappa_0$,
\begin{align}
i\dot a_1&=(\delta+\mu_{11}|a_1|^2+\mu_{12}|a_2|^2)\,a_1+\kappa_0\,a_2,\nonumber\\
i\dot a_2&=-\kappa_0\,a_1-(\delta-\mu_{21}|a_1|^2-\mu_{22}|a_2|^2)\,a_2.
\label{eq:flutternf}
\end{align}
Here $\delta=\alpha t$ is the swept detuning. The restricted model conserves $|a_1|^2-|a_2|^2$. For a small seed this invariant is small and remains fixed as the amplitudes grow. On its zero level, with $I=|a_1|^2=|a_2|^2$ and $\psi=\arg(a_1\bar a_2)$,
\begin{equation}
\dot I=-\frac{\partial h}{\partial\psi},\quad \dot\psi=\frac{\partial h}{\partial I},\quad
h=-I\Bigl(2\delta+\tfrac12\nu I+2\kappa_0\cos\psi\Bigr),
\label{eq:hflutter}
\end{equation}
where $\nu=\mu_{11}+\mu_{12}-\mu_{21}-\mu_{22}$. We take $\nu>0$; changing its sign exchanges the two band edges.

Inside the band, $|\delta|<\kappa_0$, the zero-amplitude state is unstable with rate $\sigma=(\kappa_0^2-\delta^2)^{1/2}$. Its level $h=0$ forms the separatrix loop $I(\psi)=-(4/\nu)(\delta+\kappa_0\cos\psi)$, around a centre at $\psi=\pi$,
\begin{equation}
I^*=\frac{2(\kappa_0-\delta)}{\nu}.
\label{eq:Istar}
\end{equation}
At this amplitude, the effective detuning reaches the band edge: $\delta+\nu I^*/2=\kappa_0$. The envelope centre is elliptic, so nonlinear detuning bounds the response without making it attracting (Appendix~\ref{sec:flutterH}).

The coordinates $\xi=\sqrt{2I}\cos(\psi/2)$, $\eta=\sqrt{2I}\sin(\psi/2)$ make the common geometry with divergence explicit:
\begin{equation}
h=-\frac{\nu}{8}\,(\xi^2+\eta^2)^2-(\delta+\kappa_0)\,\xi^2-(\delta-\kappa_0)\,\eta^2.
\label{eq:hXY}
\end{equation}
Crossing $\delta=\kappa_0$ changes the origin from a centre to a saddle and creates two images of the centre at $\eta^2=4(\kappa_0-\delta)/\nu$ [Fig.~\ref{fig:regime}(e)]. Their figure-eight portrait resembles the soft-mode pitchfork, but the two lobes represent the same reduced envelope state: the half-angle coordinates show each state twice. In divergence, by contrast, the two wells are distinct static displacements. Actions here are evaluated in $(I,\psi)$.

The loop reaches $I_{\max}=2I^*$; its area is given in SM, Sec.~S7. At a fixed wavelength a small seed near the separatrix grows, peaks at approximately $\sqrt2\,a^*$ with $a^*=\sqrt{I^*}$, and returns to a small amplitude. The pulsation period grows as $(2/\sigma)\ln(a^*/a_0)$. A two-mode circulatory-force model verifies this peak and recurrence (SM, Sec.~S14).

\emph{The general radial reduction.} Near the collision, each finite-order frozen reversible normal form reduces to a radial Hamiltonian on a level of a conserved quantity $L$ (Appendix~\ref{sec:flutterH}). Its envelope radius obeys $\ddot r=rQ(r^2,L)+L^2/r^3$. On $L=0$,
\begin{equation}
\ddot r=Q(0,0)\,r+\partial_uQ(0,0)\,r^3+\dots,
\label{eq:rsoft}
\end{equation}
with $Q(0,0)=\sigma^2$ inside the band. This is the local soft-mode force law with $k=-Q(0,0)$ and $c=-\partial_uQ$, now acting on a nonnegative oscillation envelope. A sufficiently small seed approaches it after growth, but finite $L$ can matter near the origin. An edge with $\partial_uQ<0$ has the hardening structure; with $\partial_uQ>0$, the stable side has the softening threshold $u_c=-Q(0,0)/\partial_uQ$ at leading order. The equivalence is local and frozen: a full swept passage also involves the changing normal-form coefficients, slow transport and the neglected remainder.

\subsection{The two edges of a band}\label{sec:edges}

A supercritical edge creates a small-amplitude envelope centre; a subcritical edge instead carries a finite-amplitude threshold on the stable side. Coupling corrections can change the edge type, so it must be determined from the force law. The local classification follows from the sign of $\partial_uQ$ in Eq.~\eqref{eq:rsoft}; the two directional sweeps of the restricted model are described in SM, Sec.~S7.

\begin{figure}
\centering
\includegraphics[width=\columnwidth]{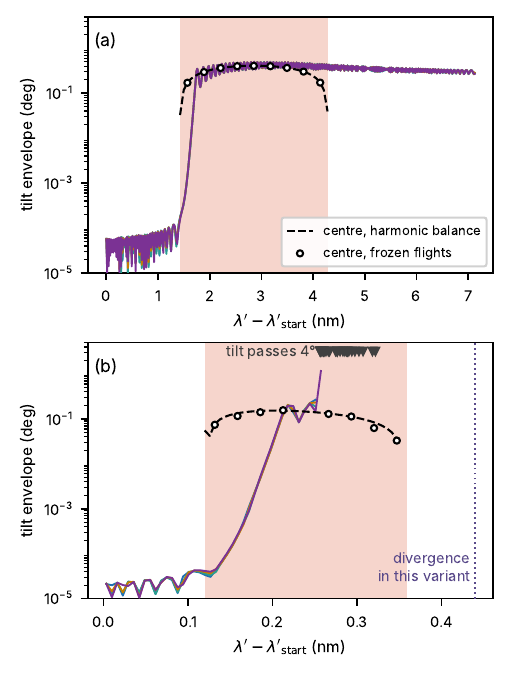}
\caption{Capture through a supercritical flutter entry on two rejected interstellar candidates. Coloured curves: tilt envelopes of four of 32 flights with different initial phases, including velocity-dependent forces. Shading marks the flutter band; dashed curves give the centre estimated as $a_{\rm hb}/\sqrt2$ from harmonic balance; circles give it from frozen-wavelength flights. (a) A TE candidate, $G=144$: capture is followed by a substantial residual tilt after the supercritical exit. (b) A TM candidate, $G=26$, whose band ends 0.09~nm before a divergence: trajectories leave the force table at a tilt of $4^\circ$ (triangles) soon after reaching the centre.}
\label{fig:capturereal}
\end{figure}

The rejected search candidates provide tests of capture through a supercritical entry (Fig.~\ref{fig:capturereal}). In eight of eleven tested bands, all 32 sampled phases are captured and follow the centre, with or without the velocity-dependent forces. Two of these bands end within the flight: their centres shrink at supercritical exits, yet substantial oscillations remain. The edge signs alone do not predict this residual motion. Two other bands lie next to divergences, and their trajectories leave the force table, which ends at a tilt of $4^\circ$, soon after reaching the centre, exposing the limit of one-mode harmonic balance. The remaining band provides insufficient growth for the initial perturbation to reach the nonlinear scale. The phase ensembles and coefficient checks are given in SM, Sec.~S4.

\subsection{Design BB under fabrication errors}\label{sec:bb}

The published broadband design BB~\cite{lin2026} illustrates why linear growth need not imply loss. Seven of its fifteen fabrication variants have unstable passages, mostly flutter, with linear exponents reaching $16\,000$ (SM, Table~S2). Their nonlinear amplitudes remain far below the linear extrapolation (Fig.~\ref{fig:saturation}).

At frozen wavelengths inside launch bands, small perturbations pulsate and their peaks agree with $\sqrt2$ times the envelope-centre amplitude to within a few percent. The flights launched inside these bands undergo the first peak of such a pulsation rather than capture by a slowly emerging centre. Of the seven unstable variants, five reach $0.2c$ at a converged integration step; two exceed the flight limits at subcritical edges of their last bands. A coarser 1-ms step incorrectly lets a sixth variant survive, so resolving the dynamics matters to this conclusion (SM, Sec.~S7).

For these cases, nonlinear detuning sets the oscillation scale, while later thresholds and diffraction cut-offs decide whether that motion remains admissible. A finite growth exponent is therefore only the first part of the assessment: the amplitude inherited from one passage becomes the initial condition for the next.

\section{Resonances and controlled passages}\label{sec:control}

\subsection{Passage through and capture into internal resonance}\label{sec:internal}

An internal resonance can redistribute motion without destroying the sail. Passage through and capture into resonance are described by resonance theory when its Hamiltonian and slow-variation assumptions hold~\cite{arnold2006,itin2000captures,itin2001billiards,itin2002plasma,itin2003elliptic,itin2005waveguides}; they also provide mechanisms for controlling nonlinear motion~\cite{itin2018chirp}. In five sampled 1:3 passages, none of 160 flights sustains a phase lock, although the transfer can be substantial: at the crossing of design (iii), the lower mode loses a median 35\% of its corrected action and the upper mode gains a factor of 3.1. The transfer depends on the incoming motion as well as on the resonant coupling. The odd force symmetry permits 1:3 coupling at cubic order; 1:2 first appears at fifth order. The general selection rule and the flight comparisons are given in SM, Secs.~S9 and~S15.

Retaining the leading reversible 1:3 terms gives
\begin{equation}
\dot a_1=i\Omega_1a_1+ig_1\bar a_1^2a_2,\qquad
\dot a_2=i\Omega_2a_2+ig_2a_1^3,
\label{eq:res13}
\end{equation}
where $I_k=|a_k|^2$, the amplitude-dependent frequencies $\Omega_k(I_1,I_2)$ are real, and $g_1,g_2$ are real couplings. For fixed nonzero couplings,
\begin{equation}
\mathcal N=\frac{I_1}{g_1}+\frac{I_2}{g_2}
\label{eq:Ninv}
\end{equation}
is conserved. On its fixed level, write $I=I_1$, $J(I)=g_2(\mathcal N-I/g_1)=I_2$, $\psi=\theta_2-3\theta_1$ with $a_k=\sqrt{I_k}e^{i\theta_k}$, and $\Delta=\Omega_2-3\Omega_1$. The dynamics on $I,J>0$ has the Hamiltonian
\begin{equation}
\mathcal H=\int^I\Delta(u)\,du
-2g_1I^{3/2}J(I)^{1/2}\cos\psi,
\label{eq:H13}
\end{equation}
with $\dot I=-\partial_\psi\mathcal H$ and $\dot\psi=\partial_I\mathcal H$ in the original time. This reduction is exact for the retained frozen pair even when the full amplitude system lacks a Hamiltonian in the auxiliary structure of the linear modes (Appendix~\ref{app:resonances}).

For $g_1g_2>0$, the actions exchange along a bounded invariant curve; for $g_1g_2<0$, both can increase. This nonlinear sign is not fixed by the linear Krein signatures. The observed 1:3 crossings involve opposite-signature linear modes, yet the coupling product is positive at the TM and two-dimensional $s$ crossings and negative at the two-dimensional $p$ crossing. The latter increases both actions. The two-mode integrations reproduce the absence of sustained locking in the sampled 1:3 states; their finite phase residence and the limits of simpler capture criteria are documented in the SM. Along a flight, wavelength and amplitude dependence of the coefficients limit the frozen reduction.

\begin{figure}
\includegraphics[width=\columnwidth]{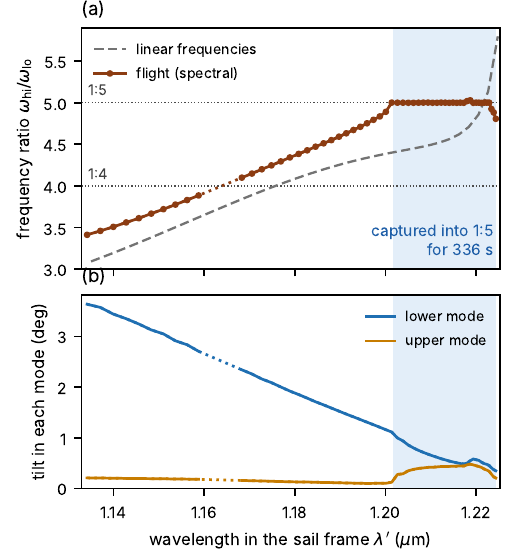}
\caption{Capture into 1:5 in a flight of design BB under a combined fabrication error (edges $+5$~nm, ridges and membrane $+10$~nm). Shading marks the 336~s phase-lock interval identified from the resonant phase. (a) Ratio of the selected lower and upper spectral peaks (dots) and of the linear eigenfrequencies (dashed). During the lock the upper response follows five times the lower frequency; near escape, a libration sideband can become the strongest selected upper peak. (b) Tilt amplitudes associated with the selected peaks. Dotted segments connect windows in which the upper peak is unresolved.}
\label{fig:resonance}
\end{figure}

BB provides a different, finite-amplitude response (Fig.~\ref{fig:resonance}). Before its 1:5 capture, an independently resolved upper-mode spectral peak approaches five times the lower frequency. During the subsequent lock, the resonant phase librates and the locked carrier is accompanied by libration sidebands, while the lower mode loses motion. Capture occurs in all 32 sampled phases. The tested first-order averaged models do not reproduce its onset and duration: their incoming frequency shifts and detuning sweep disagree with the measured approach. The captured response is therefore established numerically, while its quantitative finite-amplitude theory remains open.

\subsection{Beam width as a control}\label{sec:zoom}

The beam width changes the path through the regime map. Since $r\propto\bar w^2$ while $\chi$ varies weakly with width, it changes the frequency ratio and can place different internal resonances on a flight: for grating (i), the tested widths select 1:2, 1:3 or 1:5 passages, whose very different action steps reflect the symmetry-imposed orders of coupling (SM, Sec.~S15\,E). For the screened designs, the opposite signatures allow a narrowing beam to introduce flutter at the width~\eqref{eq:wfl}. An ordinary avoided crossing requires equal signatures, $Y>0$, and a passage through $r=1$ with $0<\chi<1$; no computed wavelength sweep of the candidates completes one. Selected rejected candidates can reach one under a programmed change of beam width; the equal-sign case of Eq.~\eqref{eq:connection} then transfers action between modes without removing it, as in the exchange of transverse motion used in circular accelerators~\cite{bazzani2021}. On three gratings chosen for a constant $\chi$ the crossing lies at $\bar w_c=0.14$ to 0.29, where the peak intensity is 50 to 200 times that of $\bar w=2$. On a fourth, a rejected silicon-nitride candidate with $\chi_c=0.018$ and the payload at the edges, $r=1$ lies at $\bar w_c=1.36$, and a smooth narrowing of the beam from 2.1 to 0.88 sail widths passes through it: in linear flights the action that stays on the start branch is $1-P$ within 0.008, with $P$ of Eq.~(S1) of the SM. The realization and the tests are in SM, Sec.~S5.

\subsection{Changing the sweep with a laser chirp}\label{sec:chirp}

The sail sees $\lambda'=\lambda_L/D$, where $\lambda_L$ is the laboratory wavelength of the arriving light. Thus
\[
\frac{\dot\lambda'}{\lambda'}=
\frac{\dot\lambda_L}{\lambda_L}+\gamma^2\dot\beta:
\]
a laser chirp changes the traversal rate independently of the Doppler shift. Increasing the power also changes the rate, but simultaneously changes the force law's scale: the stiffness and Doppler sweep rate scale with intensity per mass, while frequencies scale with its square root, giving $G\propto(P_0/m)^{-1/2}$. Along a prescribed stiffness path, a uniform rescaling of the traversal rate changes $G=\int\sigma\,ds/|\dot s|$ inversely.

Nonlinearity limits this benefit. In the slow-passage regime of a hardening divergence, the residual action grows in proportion to the sweep rate, up to the logarithm in Eq.~\eqref{eq:Jstar}. Speeding up can therefore initially leave more motion, before a sufficiently rapid passage suppresses the nonlinear response. For the scalar model of the interior event in Fig.~\ref{fig:anatomy}, a twentyfold speedup raises the mean outgoing action by more than an order of magnitude, whereas a hundredfold speedup lowers it below the original value (SM, Sec.~S15\,E). The useful criterion is whether the perturbation reaches the nonlinear scale: to avoid it, the integrated growth must remain below $\ln(q_{\rm nl}/q_0)$ with a margin.

A chirp must span the event and changes the subsequent trajectory through the force law. The present calculations prescribe the sweep; a controlled mission must also recompute the chirped thrust. Array implementation is discussed in SM, Sec.~S12.

\section{Damping and a drifting laser}\label{sec:noise}

\subsection{Weak damping at finite amplitude}\label{sec:weakdamping}

The velocity-dependent forces omitted from the reductions above are weak over an oscillation but can accumulate over a flight. They comprise the block $C$ and the velocity dependence of $N$, at order $P/(mc^2)$, and are the only physical damping in the model. For a scalar oscillation their leading effect is a multiplicative decay of action. For flutter, their distribution between the coupled modes also matters.

\emph{A soft-mode oscillation.} Add $2\gamma(s)\dot q$ to Eq.~\eqref{eq:soft}, with $\gamma<0$ for damping. The frozen-orbit energy satisfies $\dot E=2\gamma\dot q^2$. Since $\langle\dot q^2\rangle=\omega J$ and $\partial J/\partial E=1/\omega$, averaging over a periodic orbit gives
\begin{equation}
\dot J=2\gamma J.
\label{eq:Jdamp}
\end{equation}
This holds at finite amplitude, inside a well or outside the separatrix, while orbit averaging remains valid. It multiplies the adiabatic action by $\exp(2\int\gamma\,dt)$; close to the separatrix the energy change per swing provides the appropriate comparison.

\emph{A separatrix crossing.} Damping removes $2|\gamma|S_\ell$ of energy per swing around a lobe of area $S_\ell=\pi J_{\rm sep}$, whereas the sweep changes it by $|\Theta|=|dS_\ell/dt|=2\kappa|\dot k|/c$~\cite{cary1986,neishtadt1986}, neglecting the variation of $c$ over the crossing. Their ratio is
\begin{equation}
\frac{2|\gamma|S_\ell}{|\Theta|}
=\frac{4|\gamma|\kappa^2}{3|\dot k|}.
\label{eq:dampratio}
\end{equation}
It measures the leading damping correction to capture and exit. In the tested divergences it is small, of order $10^{-4}$ to $10^{-3}$, and damping changes the action by less than 1\% during the representative interior event. The full flights consequently follow the undamped passage law closely (SM, Sec.~S16). This local smallness does not imply negligible damping over the rest of the flight.

\emph{A fluttering pair.} For a fluttering pair, the full projected damping matrix governs the slow evolution of its envelope. In a diagonal approximation, equal rates contract the reduced phase-plane area, while unequal rates change the indefinite invariant~\cite{krechetnikov2007,kirillov2010}. These restricted-model laws and their numerical tests are given in SM, Sec.~S8. In BB's launch band, off-diagonal terms are comparable with the diagonal rates, so the diagonal approximation alone does not explain the changing pulsation minima. The full velocity-dependent force is retained in the flight calculations.

Resolving this weak physical damping also constrains the time step. For BB's faster mode the default fourth-order Runge--Kutta step produces numerical damping comparable to the physical rate. The converged smaller-step flights, nonlinear damping estimates and integrator error are documented together in the SM. A bounded numerical trajectory must therefore be checked for artificial damping before its decay is interpreted physically.

\subsection{Random sweeps: a drifting laser}\label{sec:random}

For the Solar-System mission, the Doppler wavelength change is small, $\Delta v/c=1.7\times10^{-4}$, compared with the laser-drift window considered here. Drift repeatedly takes a design through the same local regimes. Three effects then matter: growth accumulated during visits to unstable bands, pumping between such visits, and the nonlinear amplitude or threshold that limits the response.

We model the laser wavelength by a clipped Ornstein--Uhlenbeck process with standard deviation 1~nm before clipping at $\pm2$~nm, and correlation times $\tau_c=10^2$--$10^4$~s; the sail sees the Doppler-shifted light. Three designs illustrate a weak flutter band, a strong flutter band, and a control whose band lies just outside the drift window. Linear trajectories cover approximately two days; nonlinear trajectories cover the first 10~h from a reduced initial state. A trajectory is called lost when its tilt leaves the force table at $15^\circ$. These counts measure departure from the modeled range during that interval, rather than whole-mission survival probabilities (SM, Sec.~S11).

\begin{figure*}
\includegraphics[width=\textwidth]{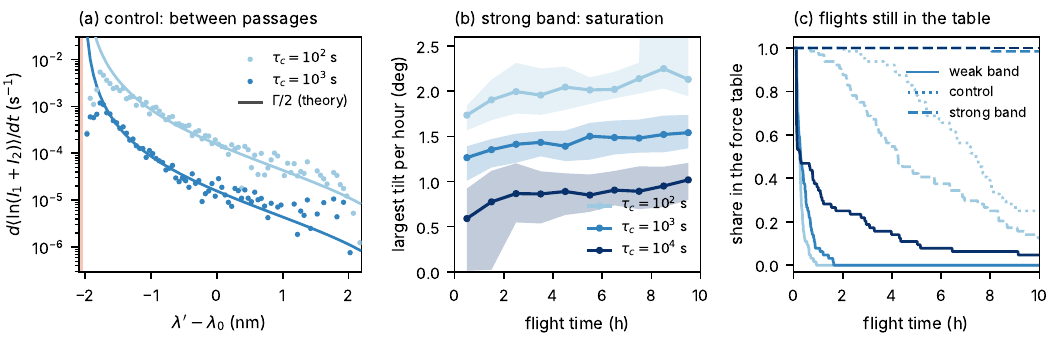}
\caption{Response to a drifting laser in the Solar-System mission, with 64 drift paths per design and correlation time $\tau_c$. (a) Growth between passages for the control, whose flutter band lies beyond the drift window: measured rate of $\langle\ln(I_1+I_2)\rangle$ in wavelength bins (dots) and $\Gamma/2$ (lines). Negative measured rates are omitted. (b) Strong-band design: median largest tilt per hour among trajectories still in the force table, with interquartile range. Nonlinearity bounds the motion despite large linear amplification. (c) Fraction remaining in the force table: weak-band design (solid), control (dotted) and strong-band design (dashed). The fastest drift can reach a diffraction cut-off even in the bounded strong-band response. Complete trajectories and statistics are in Fig.~S5 of the SM.}
\label{fig:driftmain}
\end{figure*}

\emph{Growth during passages.} In the normalized flutter passage model, the singular values are $\sigma_{\max}$ and $1/\sigma_{\max}$. Averaging the logarithmic amplitude gain over a uniform entry phase gives $\ln[(\sigma_{\max}+\sigma_{\max}^{-1})/2]=G$, by Eq.~\eqref{eq:svd}; the largest gain is $\ln\sigma_{\max}$. This phase average assumes uniform angular orientation in the normalized scattering plane; for the two complex modal amplitudes it applies on the equal-intensity level, and approximately when their conserved intensity difference is small compared with the total intensity (SM, Sec.~S11). The force-table passages approximately follow these predictions, with the finite-window qualifications given in the SM.

Over a random sweep, the dominant contribution to $\ln(I_1+I_2)$ is the occupation integral $2\int R\,dt$: time in each unstable band weighted by its local growth rate. Its mean changes little with $\tau_c$, while its variance grows as the drift remains longer in individual regions. The passage count and passage sizes are correlated: long excursions are fewer. Treating them as independent kicks overestimates the measured variance, whereas the occupation integral reproduces it closely. This differs from the independent-kick approximation to transport by repeated separatrix crossings~\cite{itin2002convective} or passages through resonances~\cite{itin2012chaos}. The largest-rate screen of Ref.~\cite{ls1} bounds the occupation integral from above, but does not include the additional mechanism below.

\emph{Pumping between passages.} The control never reaches its unstable band, yet its actions grow, most rapidly near the small gap between the modes. There the drift is not adiabatic on the inverse-gap timescale. Write $\lambda'=\bar\lambda+\xi(t)$ and linearize the stiffness as $A(\bar\lambda)+\xi B$, with $B=\partial A/\partial\lambda'$. In the frozen modal basis, $B_{kj}=l_k\cdot Bv_j$. Second-order stochastic averaging gives a difference-frequency channel through the spectral density $S$ of the drift (SM, Sec.~S11).
For $B_{12}B_{21}>0$ this channel redistributes modal intensities without exponential growth. For negative product it pumps both modes, with ensemble growth rate
\begin{equation}
\Gamma=\frac{|B_{12}B_{21}|S(\omega_2-\omega_1)}
{2\omega_1\omega_2}.
\label{eq:Gamma}
\end{equation}
This is the stochastic difference combination resonance~\cite{yakubovich1975}. The sign belongs to the modulation's local two-mode structure; it need not coincide with the signature test based on $A$ alone. Appendix~\ref{app:random} gives the compatibility condition and a counterexample.

The formula governs an ensemble intensity, not the logarithm in an individual realization. In the tested control and weak-band designs, $B_{12}B_{21}<0$ on the stable intervals, and the measured growth of the mean logarithmic intensity is close to $\Gamma/2$ [Fig.~\ref{fig:driftmain}(a)]. The approximation fails very near a band edge, where the modulation is no longer weak compared with the gap. The apparent divergence of Eq.~\eqref{eq:Gamma} is therefore a limit of the averaging, not a physical infinite growth rate.

\emph{Finite-amplitude outcomes.} The strong-band design remains bounded for most tested paths at the two longer correlation times, even though the linear prediction grows by hundreds of logarithmic units over 10~h. Its envelope need not follow the moving centre: drift pumps the pair, and nonlinearity limits the amplitude. At the shortest correlation time, most trajectories instead reach the diffraction cut-off of the $\pm2$ orders and then leave the force table [Fig.~\ref{fig:driftmain}(b,c)].

The weak-band design is more vulnerable despite its smaller growth rate. Its band is subcritical at both edges, and harmonic balance finds no saturating amplitude within it. Pumping between visits raises the tilt to the finite-amplitude threshold before the band's accumulated growth becomes large; 189 of 192 nonlinear trajectories leave the force table. A control trajectory can also be lost after sufficient between-passage pumping. The full counts, thresholds and rate comparisons are given in SM, Secs.~S11 and~S16.

For a mission with a small deterministic sweep, the relevant diagnostics are consequently the occupation integral and its statistics, the near-collision pumping rate, and each band's bounded amplitude or escape threshold. The bounded amplitude must also remain below the nearest diffraction cut-off. Beam-position noise adds direct forcing: a narrow spectral line can resonantly kick a mode as its frequency sweeps through it, while broadband jitter drives action diffusion. The corresponding forcing estimate and high-frequency qualification are given in SM, Sec.~S16.

\section{Discussion}\label{sec:discussion}

A design's position on the regime map identifies its local linear motion; its path through the map determines which passages it encounters. The companion search~\cite{ls1} selects a restricted part of this landscape. The beam geometry concentrates candidates near $X=-1$, where same-sign cross-stiffnesses can drive the soft mode into divergence, while all screened designs have opposite-sign cross-stiffnesses along their nominal bands. The rejected candidates broaden the dynamical examples: they reveal nonlinear capture and bounded responses that a linear screen does not distinguish. Selection by integrated growth and angular acceptance, with the oscillatory character recorded separately, is therefore a useful first step, to be followed by a prediction of the motion each passage leaves behind.

The linear growth integral $G$ measures whether a perturbation can reach the nonlinear scale during an event. The full linear gain also includes connection factors and transport of the mode shapes. Once nonlinear forces matter, the relevant outcome is an outgoing action or an amplitude threshold. For a hardening divergence, the action follows from the entry and exit passages; for a softening mode, the frozen barrier measures its susceptibility to a finite perturbation. In flutter, nonlinear detuning or coupling changes can bound the envelope, sustain a phase lock, or create a threshold. An amplitude retained after one event becomes the initial condition for the next.

These results suggest a practical extension of optical optimization. From a candidate's force table, one can evaluate the linear passage gain and proximity to a mode collision, then the soft-mode barrier, nonlinear flutter response and resonant couplings at the relevant amplitudes. Together these quantities connect the optical design to a dynamical margin. Surrogate models of the optical response~\cite{nikulin2022,schurov2024} could predict them directly from the geometry.

The beam also supplies controls. Its width changes the path through the regime plane, and a wavelength chirp changes the traversal rate. The useful choice depends on the nonlinear response: a faster sweep suppresses linear growth, but can initially increase the action left by a hardening passage. Internal resonance can redistribute action without locking, as at 1:3, or capture the motion, as in BB's 1:5 example.

For an experiment, the central test is the response to a prescribed parameter change. A first laboratory test is a slow power ramp on a calibrated torsion oscillator~\cite{chu2019}: after correcting for support damping, its amplitude should follow the adiabatic action law. Testing flutter or internal resonance requires a second sufficiently free coordinate and an optical coupling that acts before damping dominates. A wavelength chirp, power ramp or beam-width change can then reproduce a selected local passage when its dimensionless coefficients and sweep rate are matched. Optical and support forces must be calibrated separately. The scaling conditions and estimates for existing platforms are given in SM, Sec.~S13.

The conclusions concern a rigid sail on tabulated forces and the stated launch ensembles. A trajectory that leaves its force table is terminated; its subsequent course and departure from the beam are not computed. Membrane deformation, thermal changes of the optical response and additional rigid degrees of freedom add modes and slow parameters. When the full illuminated equilibrium, including polarization and mass distribution, has two mirror planes, the four transverse coordinates decouple into two pairs at linear order; fourfold symmetry of that complete system can make the pairs degenerate and permits nonlinear $1{:}1$ coupling, while spin adds gyroscopic terms. These extensions require further reductions and are reserved for a separate study~\cite{paper3}. Within the present scope, two directions follow: experimental tests of the supported passage laws, and a finite-amplitude theory of the observed captures into higher internal resonances.

\appendix
\section{The frozen auxiliary structure and the connection of passages}\label{app:krein}\label{app:connection}

The signature belongs to the structure $M$, not to $A$ alone. Where the eigenvalues of $A$ are real and distinct, $V^{-\mathsf T}DV^{-1}$, with $V$ the eigenvectors and $D$ any real nonsingular diagonal matrix, symmetrizes $A$ as well, and $D=I$ gives a definite one. A positive symmetrizer built from the eigenvectors becomes ill-conditioned as they coalesce, and no uniformly definite structure continues through a collision. The diagonal $M$ stays regular through a flutter collision with $a_{12}a_{21}<0$, and so it continues one structure through the band; a finite-frequency exceptional point with both cross-stiffnesses nonzero lies in its indefinite sector. The diagonal symmetrizer becomes singular when either cross-stiffness vanishes. Such a sign change does not by itself imply a collision; away from $X=0$ the eigenvalues remain distinct. And when $M$ changes along the sweep, $p=M\dot x$ obeys $\dot p=-MAx+\dot MM^{-1}p$; the frozen Hamiltonian leaves out this connection term, which gives the geometric factor of Eq.~\eqref{eq:Jgeom}. The term is of first order in $\varepsilon$, but it acts over the whole sweep, so its accumulated factor can be of order one.

\subsection{Geometric transport and eigenvector normalization}\label{app:geometry}

For unit right eigenvectors at angles $\theta_1,\theta_2$ in the plane $(y/\ell,\varphi)$, the dual-vector connection is $l_1\cdot dv_1=\cot(\theta_1-\theta_2)d\theta_1$. It vanishes for orthogonal shapes. The parallel-transported vector $V=v\exp(-\int l\cdot dv)$ instead satisfies $l\cdot dV=0$, absorbing the geometric factor into its length. Observable offset and tilt are unchanged by this normalization choice. In the unit-shape convention, the amplitude factor of Eq.~\eqref{eq:Jgeom} is the real-eigenvector form of non-Hermitian geometric amplification~\cite{garrison1988,singhal2023,ozawa2025}.

The metric provides another useful convention. On an interval where neither cross-stiffness vanishes, scale it to unit absolute determinant,
\[
M=\frac{\operatorname{diag}(a_{21},a_{12})}{\sqrt{|a_{12}a_{21}|}},
\]
and normalize a mode so that $v^{\mathsf T}Mv$ is constant. Then $l=Mv/(v^{\mathsf T}Mv)$ and differentiation gives
\[
l\cdot dv=-\frac{v^{\mathsf T}dM\,v}{2v^{\mathsf T}Mv}.
\]
In this convention the connection comes from the changing ratio of the cross-stiffnesses; a common scalar multiplying $M$ would add a normalization term. It must not be confused with a physical damping force. Returning to unit Euclidean eigenvectors, for a fixed metric the geometric factor can be expressed through the endpoints; in the Hermitian unitary-metric case, its squared-amplitude form is the square root of the ratio of the endpoint Petermann factors~\cite{ozawa2025}.

In the opposite-sign sector, write $g=\sqrt{X^2+Y}$ and $\rho=|a_{12}/a_{21}|$. The angle between the unit shapes is
\begin{equation}
\sin\theta=\frac{2\sqrt\rho\,g}{[(1+\rho)^2X^2-(\rho-1)^2g^2]^{1/2}},
\label{eq:sintheta}
\end{equation}
which is proportional to the frequency gap only close to coalescence. For constant $\rho$ and $X<0$,
\begin{equation}
R_\mp^2\propto\frac{(1+\rho)|X|\pm(\rho-1)g}{g\,\omega_\mp},
\label{eq:split}
\end{equation}
with the upper sign for the lower branch. If $\rho$ varies, the squared amplitudes acquire the further factors $\exp(-\int W_\mp d\ln\rho)$, where $W_-=(|X|+g)/(2g)$ and $W_+=-(|X|-g)/(2g)$. The small gap makes this division between the branches sensitive to the path, while Eq.~\eqref{eq:product} fixes their product; an endpoint gap alone therefore does not determine the physical amplification.

\subsection{The two-mode connection}\label{app:weber}

Eliminating $a_2$ from Eq.~\eqref{eq:lz} gives Weber's equation,
\[
\ddot a_1+(\alpha^2t^2+\kappa+i\alpha)a_1=0,
\qquad \kappa=\kappa_{12}\kappa_{21}.
\]
With $z=\sqrt{2\alpha}\,e^{i\pi/4}t$ and $\delta_L=\kappa/(2\alpha)$, its solutions are parabolic cylinder functions of index $-i\delta_L$. Their asymptotic connection, with a unit incoming first component, yields Eq.~\eqref{eq:connection}. For positive $\kappa$ this is the ordinary Landau--Zener problem~\cite{landau1932,zener1932,landau1977}; for negative $\kappa$ it gives the two-exceptional-point passage~\cite{longstaff2019}. The corresponding conserved quadratic form fixes the remaining magnitudes and gives Eq.~\eqref{eq:svd} after equalizing the coupling magnitudes. Earlier non-Hermitian extensions treat decaying levels and slow cycling near exceptional points~\cite{kvitsinsky1991,akulin1992,berry2011}.

\section{Nonlinear reductions}\label{app:reductions}

\subsection{The general reversible 1:1 resonance}\label{sec:flutterH}

The restricted model is one case of a more general reduction. Near the collision a normal-form transformation brings the reversible 1:1 resonance, to any finite order, to
\begin{equation}
\dot z=w+i\Omega(u,L)\,z,\qquad \dot w=Q(u,L)\,z+i\Omega(u,L)\,w,
\label{eq:zw}
\end{equation}
where $u=|z|^2$ and $L=\operatorname{Im}(\bar zw)$,
with real functions $\Omega$ and $Q$~\cite{iooss1993,vandermeer1994,bridges1998}. Here $z$ and $w$ are, at leading order, linear combinations of $a_1$ and $a_2$, $w$ carrying the nilpotent part of the collision, and the transformation adds near-identity nonlinear terms; $Q(0,0)=\sigma^2$ inside the band and $Q(0,0)<0$ outside it, and the terms that change the coupling with amplitude enter $Q$. $L$ is conserved, the nonlinear continuation of the indefinite form of Sec.~\ref{sec:linear}, and the common phase drops out: with $r=|z|>0$ and $p=\operatorname{Re}(\bar zw)/r$,
\begin{equation}
H_L=\frac{p^2}{2}+\frac{L^2}{2r^2}-\frac12\int_0^{r^2}Q(u,L)\,du ,
\label{eq:HL}
\end{equation}
with $\dot r=\partial H_L/\partial p=p$ and $\dot p=-\partial H_L/\partial r=rQ(r^2,L)+L^2/r^3$.
This is a canonical Hamiltonian system in the original time, although Eq.~\eqref{eq:zw} itself is only reversible; it describes the frozen, undamped normal form, not the complete tabulated force, and the frequency function $\Omega$, whatever its form, does not enter it. A small seed has $L$ of the order of its squared amplitude; $L$ stays fixed while $r^2$ grows, so the centrifugal term matters only near $r=0$, and the growing motion is that of the zero level. There the envelope radius obeys Eq.~\eqref{eq:rsoft} of Sec.~\ref{sec:flutter}; the centre is the bottom of its well, where $Q(u^*,0)=0$, and for $Q$ linear in $u$ the pulsation peaks at $\sqrt2$ times the centre's radius, as in Eq.~\eqref{eq:Istar}. The reduction is local and frozen: applying it to the sail needs the normal-form transformation of the cubic force, and along the sweep the parameter dependence of that transformation adds transport terms of order $\varepsilon$. In the restricted model~\eqref{eq:flutternf}, the carrier matrix evaluated at the fixed amplitude $I^*$ is defective, with zero growth rate, while the envelope centre is elliptic, with eigenvalues $\pm2i[\kappa_0(\kappa_0-\delta)]^{1/2}$: these are different linearizations.

\subsection{The 1:3 reduction}\label{app:resonances}

\emph{The reduction.} The full amplitude equations~\eqref{eq:res13} need not be Hamiltonian in a common weighted structure: for linear shifts, $\Omega_j=\omega_j+\alpha_{j1}I_1+\alpha_{j2}I_2$, that requires $3g_2\alpha_{12}=g_1\alpha_{21}$, a further condition that the reduction does not need. A Hamiltonian representation of reversible normal forms at 1:3 may in general require a change of time~\cite{lamb2020}; the reduction~\eqref{eq:H13} does not. Along a flight the couplings change with $s$, and then $\dot{\mathcal N}=-I_1\dot g_1/g_1^2-I_2\dot g_2/g_2^2$: the resonant transfer still cancels, but the invariant curves drift unless $g_1/g_2$ stays constant, at the order $\varepsilon$ of the growth of the resonance's area that decides capture.

\section{The Krein structure of a random modulation}\label{app:random}

If the modulation preserves the quadratic structure of Sec.~\ref{sec:linear}, $MB=B^{\mathsf T}M$, then $B_{12}B_{21}=(v_1^{\mathsf T}MBv_2)^2/(m_1m_2)$ with $m_j=v_j^{\mathsf T}Mv_j$, and the criterion is that of opposite signatures of the unperturbed modes. For $M=\mathrm{diag}(a_{21},a_{12})$ and $B=\partial A/\partial\lambda'$ this compatibility means $d(a_{12}/a_{21})/d\lambda'=0$, which the sail's force law does not satisfy in general (Sec.~\ref{sec:adiabatic}), so we evaluate the modal product directly. The two tests can differ. For $A_0=\bigl(\begin{smallmatrix}2&1\\1&2\end{smallmatrix}\bigr)$ and $B=\bigl(\begin{smallmatrix}0&1\\-1&0\end{smallmatrix}\bigr)$ the cross-stiffness product of $A_0+\xi B$ stays positive for $|\xi|<1$, yet $B_{12}B_{21}=-1$, and a modulation $\epsilon\cos[(\sqrt3-1)t]$ makes $\ddot q+[A_0+\epsilon\cos((\sqrt3-1)t)B]q=0$ grow: at $\epsilon=0.02$ its Floquet exponent is $3.79914\times10^{-3}$, against $\epsilon/(4\cdot3^{1/4})=3.79918\times10^{-3}$ from averaging. The whole affine family $A_0+\xi B$ has the fixed indefinite symmetrizer $\bigl(\begin{smallmatrix}0&1\\1&0\end{smallmatrix}\bigr)$, in which the two modes have opposite signature. In general, whenever $B_{12}B_{21}\neq0$, $M_{\rm noise}=V^{-\mathsf T}\mathrm{diag}(B_{21},B_{12})V^{-1}$, with $V$ the eigenvectors of $A(\bar\lambda)$, symmetrizes both $A(\bar\lambda)$ and $B$: the local model of the drift has a Krein structure of its own, in which the two modes have opposite signature exactly when $B_{12}B_{21}<0$. On the stable intervals of both the control and the weak-band design $B_{12}B_{21}<0$ throughout, so the drift pumps both modes.

\begin{acknowledgments}
The author thanks Profs.~M. Titov, M. Katsnelson and A. Bagrov for hospitality during his stay at Radboud University. This work used the Dutch national e-infrastructure with the support of the SURF Cooperative using grant no.~\mbox{EINF-19390}. Access to the supercomputer Snellius was provided under the NWO call ``Computation time national computer systems 2026''.
The author used large language model assistants (Claude Opus 5.5 and Claude Fable 5.2, Anthropic; Astra 6, OpenAI) for programming, running and analysing numerical calculations, reviewing drafts, and drafting and editing the text. The research questions, the approach and the interpretation of the results are the author's own; the author has checked the derivations, code and reported numbers.
\end{acknowledgments}

\emph{Data availability.} The data that support the findings of this article and the code are available from the author upon reasonable request.

\bibliography{refs_etal}
\end{document}


\title{Supplemental Material: Slow passage through instabilities and resonances in laser-driven lightsails}
\author{Alexander Itin}
\affiliation{Radboud University, Nijmegen, The Netherlands}
\affiliation{Independent researcher, Hamburg, Germany}
\date{\today}
\maketitle

Equations, figures, tables and sections without the prefix S refer to the main text.

\section{Envelopes of two flights}\label{sm:envelopes}

Table~\ref{tab:adiabatic} splits the envelopes of two flights to $0.2c$ into the adiabatic prediction, with the geometric factor, of Eq.~(10) and the damping integral (Sec.~II\,E).

\begin{table}
\caption{Final over initial envelope of a flight to $0.2c$ for designs BB and (v) of Fig.~1 at their nominal geometry: from the nonlinear integrator of Ref.~\cite{lin2026} (for BB at a step of 0.25~ms), and the adiabatic prediction~(10) without and with the damping factor $e^{D_k}$.}
\label{tab:adiabatic}
\begin{ruledtabular}
\begin{tabular}{llcccc}
flight & & $y$ & $v_y$ & $\varphi$ & $\dot\varphi$ \\
\hline
BB & flown & 0.92 & 0.47 & 0.051 & 0.053 \\
 & adiabatic & 1.67 & 1.86 & 0.43 & 0.65 \\
 & with damping & 0.92 & 0.48 & 0.055 & 0.058 \\
(v) & flown & 0.97 & 0.72 & 0.64 & 0.61 \\
 & adiabatic & 1.1 & 0.83 & 0.72 & 0.88 \\
 & with damping & 0.95 & 0.75 & 0.62 & 0.74 \\
\end{tabular}
\end{ruledtabular}
\end{table}

\section{Linear passages on force tables}\label{sm:linear}

Table~\ref{tab:events} lists the events whose linear passages Fig.~3 compares with the normal forms (Sec.~III\,D).

\begin{table}
\setlength{\tabcolsep}{3pt}
\caption{Events on the band grid of the interstellar mission: 2049 wavelengths over the band and 1001 around each event, with the ridges rendered at 2048 pixels per period. $W$: width in wavelength; time: the time spent in the event; fl.: flutter; div.: divergence; end: the band's end.}
\label{tab:events}
\footnotesize
\begin{ruledtabular}
\begin{tabular}{llccc}
set & kind & $W$ (nm) & time (s) & $G$ \\
\hline
ours, end, 21 & div. & 0.04--0.26 & 2.2--18 & 0.45--6.2 \\
ours, launch, 10 & 9 div., 1 fl. & 0.02--4.5 & 0.9--610 & 1.7--598 \\
ours, interior, 1 & div. & 5.7 & 132 & 123 \\
BB, 7 errors, 9 & 7 fl., 2 div. & 0.3--23 & 4--660 & 47--$1.6\times10^4$ \\
\end{tabular}
\end{ruledtabular}
\end{table}

\emph{The nonlinear integrator.} The nonlinear integrator of Ref.~\cite{lin2026}~\cite{linrepo}, run through the events of six of our designs at small amplitude, gives the growth of the linear system on the same force table to 0.1 in the exponent (3.41 against 3.49, and 2.61 against 2.53); a given state grows by less than the bound $G+\tfrac12\ln2$, by an amount set by its phase at the turning point.

\emph{Flutter events cut by the launch.} For these events $\ln\sigma_{\max}-G$ scatters more than for the divergences of Fig.~3: BB's values spread from 0.2 to 0.75, with two at 1.5 and 1.9, and our one launch flutter gives $-0.30$ when its initial state is measured in action-normalized modes. Inside a flutter band such modes do not exist, and the connection of an event cut by the launch differs from that of a divergence. In the normal form, with the Euclidean norm of the symmetrized amplitudes at both ends, $\ln\sigma_{\max}-G$ is $+0.34$ to $+0.37$ for a launch at mid-band, $\tfrac12\ln2$ again, and rises steeply as the launch approaches the band's exit, where the band's two eigenvectors become parallel: 0.5, 0.9 and 1.4 for a launch at 50, 90 and 99\% of the half-band from its centre ($G=1.69$). Our launch flutter starts at 97\%. Measured in the same way, with $M$ scaled to unit absolute determinant, it gives $+1.11$, against $+1.16$ from the normal form.

\emph{Flutter bands that graze the parabola of exceptional points.} Grating (i) of Fig.~1 enters two such bands, at $\bar w=1.2219$ and 1.2214 (Table~\ref{tab:atlas}). In amplitudes normalized to unit action with the symmetrizer $M$, over windows whose ends lie 3 to 24 band widths outside the band, $\ln\sigma_{\max}-G$ is 2.6 to 4.6 for the weak band ($G=1$) and 2.7 to 3.4 for the strong one ($G=20$; 3 and 6 widths), growing with the window, against 0.66 and 0.69 from Eq.~(16). With the asymmetry $\rho=|a_{12}/a_{21}|$ frozen at its value at the band's centre, which keeps $a_{11}$, $a_{22}$, $a_{12}a_{21}$ and so the eigenvalues and $G$, the excess falls to 0.73 and 0.69, close to Eq.~(16). The rest of the excess comes from the change of $\rho$ across the window, from 3.5--5.8 before the band to 2.9--1.4 after it. It is the geometric transport of Sec.~III\,E, which moves amplitude between the modes as $\rho$ changes, and not a failure of the two-mode connection, which holds at an exceptional point anywhere on the parabola $Y=-X^2$. The same transport divides the amplification between the branches: their measured amplification factors on this grating are 11.2 and 0.94, whereas with $\rho$ fixed they would be 1.79 and 3.43 (Appendix~A\,1).

\section{The regimes on real sails}\label{sm:atlas}

Table~\ref{tab:roadmap} summarizes the passages of a beam-riding sail: where they occur, what they do, and the quantity that predicts or measures their outcome. Table~\ref{tab:atlas} lists, for each regime, the real sail on which it was found and the evidence. The rows on grating (i) are set by its beam width and payload alone (Sec.~II\,B).

\begin{table*}
\caption{The passages of a beam-riding sail: where they occur, what they do, and the quantity that predicts or measures their outcome. $\Delta=(\operatorname{tr}A)^2-4\det A$; $X$, $Y$: the regime plane of Sec.~II\,B; $k$, $c$: stiffness and cubic coefficient of the soft mode; $G$: Eq.~(4).}
\label{tab:roadmap}
\footnotesize
\setlength{\tabcolsep}{4pt}
\renewcommand{\arraystretch}{1.15}
\begin{tabular}{|p{3.0cm}|p{2.8cm}|p{5.4cm}|p{4.0cm}|p{1.2cm}|}
\noalign{\hrule height 0.8pt}
\textbf{passage} & \textbf{where} & \textbf{outcome} & \textbf{to compute or measure} & \textbf{Sec.} \\
\noalign{\hrule height 0.8pt}
two oscillations & $\Delta>0$, both eigenvalues of $A$ positive & invariant actions conserved; weak damping & invariant actions, damping integral & II\,E, VI\,A \\
\hline
approach to an exceptional point & $Y<0$, gap $\to0$ & amplitude $\propto$ gap$^{-1/2}$ at fixed actions, no growth rate & distance to the point, eigenvector condition number & III\,E \\
\hline
flutter band, linear & $Y<-X^2$ & growth $e^{G}$; the other mode receives $(e^{2G}-1)^{1/2}$ & $G$ and connection factors & III\,B, III\,D \\
\hline
divergence, linear & $\det A<0$ & parabolic barrier; scattering at order one even as $G\to0$ & signed exponent $G_s$ & III\,C \\
\hline
soft mode, nonlinear & near $k=0$; barrier for $k>0$, $c<0$ & hardening ($c>0$): bounded, action set by the sweep rate and $c$; softening: escape from the central well & outgoing action; barrier $k^2/4|c|$ & IV\,A--IV\,C \\
\hline
flutter, nonlinear & edges classified by the amplitude dependence of the rate & pulsation; capture by a centre through a supercritical edge; escape threshold at a subcritical edge & centre's amplitude, edge type, threshold & IV\,D, IV\,E \\
\hline
internal resonance & $\omega_1{:}\omega_2=p{:}q$; 1:1 and 1:3 at leading order & jumps of the actions, or locking of the resonant phase & resonant phase and action steps & V\,A \\
\hline
avoided crossing & $Y>0$, $X$ through 0; absent from the stored wavelength sweeps; possible under separate beam control & transfer of action between the modes & transfer fraction against the rate of the crossing, in the laboratory & V\,B \\
\hline
random modulation & a drifting laser & actions follow the time spent in unstable bands; difference-frequency pumping & occupation integral, pumping rate & VI\,B \\
\noalign{\hrule height 0.8pt}
\end{tabular}
\end{table*}

\begin{table*}
\caption{The regimes of Table~\ref{tab:roadmap} on real sails: on the gratings of Fig.~1, set by the beam width $\bar w=w/L'$ and the payload, and on the further designs of the text, all from stored force tables, with the kind of evidence each provides. $G$: Eq.~(4); $\sigma_{\max}$: largest singular value of the linear transfer between action-normalized amplitudes three band widths outside the band, and in brackets the same with the asymmetry $\rho$ frozen (Sec.~II\,B); $a^*$: the centre's amplitude from harmonic balance, Sec.~IV\,D.}
\label{tab:atlas}
\footnotesize
\setlength{\tabcolsep}{4pt}
\renewcommand{\arraystretch}{1.15}
\begin{tabular}{|p{3.0cm}|p{2.6cm}|p{4.6cm}|p{6.5cm}|}
\noalign{\hrule height 0.8pt}
\textbf{regime} & \textbf{design, $\bar w$} & \textbf{evidence} & \textbf{result} \\
\noalign{\hrule height 0.8pt}
two oscillations & (i), 2 & linear flight: transport of the invariant actions & invariant actions within $-1.4$ to $+3.6\%$ and $\pm1.3\%$ while the raw actions change by 276 and $1/280$, up to 0.2~nm before the band's end \\
\hline
divergence at the band's end & (i), every row & frozen spectra & last 0.06~nm of the band, where $\chi$ passes 1, at every beam width and payload \\
\hline
approach to an exceptional point & (i), 1.2235 & linear flight: adiabatic transport and finite amplification & normalized gap 0.05; invariant actions within $6\times10^{-5}$; branch amplitudes $\times11.2$ and $\times0.94$ (Sec.~III\,E) \\
\hline
weak flutter band & (i), 1.2219 & linear transfer through the band & $G=1$; $\ln\sigma_{\max}-G=2.6$ (0.74) \\
\hline
strong flutter band & (i), 1.2214 & linear transfer; nonlinear flight & $G=20$; $\ln\sigma_{\max}-G=2.7$ (0.69); both edges subcritical; peak tilt $2.7^\circ$, 0.64 of $\sqrt2a^*$ \\
\hline
divergence inside the band & (iv), 2 & nonlinear flights & Figs.~6 and~7 \\
\hline
divergence at launch & (iii), 2 & nonlinear flights & Sec.~IV\,B \\
\hline
1:3 & (i), 2 & nonlinear flight: action steps & $+4.2\%$ and $+22.6\%$, against $+3.4\%$ and $+13.9\%$ from the averaged equations \\
\hline
1:2 & (i), 1.4 & nonlinear flight: action steps & $-0.2\%$ and $-0.6\%$, consistent with no cubic resonant coupling \\
\hline
1:5 & (i), 3 & frequency crossing only & steps $+0.05\%$ and $+0.09\%$, at the table's noise \\
\hline
capture into 1:5 & BB, a combined error & 32 nonlinear flights & every flight locked for 156 to 345~s (Sec.~V\,A) \\
\hline
approach to an exceptional point, two-dimensional sail & 2D design, $p$ and $s$ & nonlinear flight; force table extended past the band & amplitude rises at constant invariant actions, local exponents $-0.48$ to $-0.52$ (Sec.~III\,E) \\
\hline
pulsation at a supercritical exit edge & BB, single fabrication errors & nonlinear flights & peaks 0.98 to 1.03 times $\sqrt2$ times the centre's tilt, repeated 12 to 415 times (Sec.~IV\,D) \\
\hline
subcritical flutter edge, threshold & BB, two combined errors; a Solar-System design under drift & nonlinear flights & lost at the subcritical edge of the last band; 189 of 192 drift flights lost through the threshold (Secs.~IV\,D, VI\,B) \\
\hline
softening divergence & two subcritical events of our designs, at launch and at the band's end & nonlinear flights & barrier against the energy of the perturbation (Sec.~IV\,C, Ref.~\cite{ls1}) \\
\hline
diffraction cut-off & a Solar-System design under drift & nonlinear flights & 56 of 64 flights lost within 2~s of reaching the $\pm2$ cut-off (Sec.~VI\,B) \\
\hline
random sweep, difference combination resonance & a Solar-System design whose band the drift never reaches & linear model and nonlinear flights & growth between passages at 0.97 to 1.24 times $\Gamma/2$, Eq.~(37) (Sec.~VI\,B) \\
\hline
payload & (i), 2; half the mass at the centre or the edges & frozen spectra & first exceptional point at $\bar w=1.222$ without payload, 1.719 with it at the edges \\
\hline
capture at a supercritical flutter edge & rejected candidates of the searches, in fabrication variants & 32 nonlinear flights per band, eleven bands & every flight captured in eight bands; leaves an interior band with 0.85 to 1.0 of the centre's largest tilt; escape where the band ends at a divergence (Sec.~IV\,E) \\
\hline
avoided crossing & four candidates of both searches, payload at the edges, under a zoom of the beam width: three at $\bar w_c=0.14$--0.29, one at $\bar w_c=1.36$ & linear flights, 96 per grating; 640 nonlinear flights & Landau--Zener within 0.003 ($P\le0.3$) to 0.022 ($P\le0.99$) at $\chi=0.019$; Allen--Eberly within 0.01 in $P$ at $\chi\approx0.28$ ($\bar\omega\tau=5$ to 11); at $\bar w_c=1.36$, the action staying on the start branch is $1-P$ within 0.008 ($P\le0.7$); nonlinear: the same up to $0.01^\circ$, more adiabatic above $0.1^\circ$; no complete crossing along a stored spectrum (Sec.~\ref{app:zoom}) \\
\noalign{\hrule height 0.8pt}
\end{tabular}
\end{table*}

\emph{Changes of coupling sign.} Among the 63 stored spectra of the representative designs and BB, the cross-stiffness product changes sign along the band in 39. Away from $X=0$, such a change occurs when one cross-stiffness passes through zero: the diagonal symmetrizer becomes singular, without a collision of modes. In the force law of Ref.~\cite{lin2026}, the sign is $-\operatorname{sign}(\partial Q_2/\partial\delta)$. This diagnostic is distinct from the census over all candidates below.

\section{The candidates of the searches on the regime plane}\label{app:candidates}

This section places every design returned by the searches of Ref.~\cite{ls1} on the regime map, with the reason it was kept or rejected; it supports the selection paragraph of Sec.~II\,B and the capture flights of Sec.~IV\,E.

\begin{figure*}
\centering
\includegraphics[width=\textwidth]{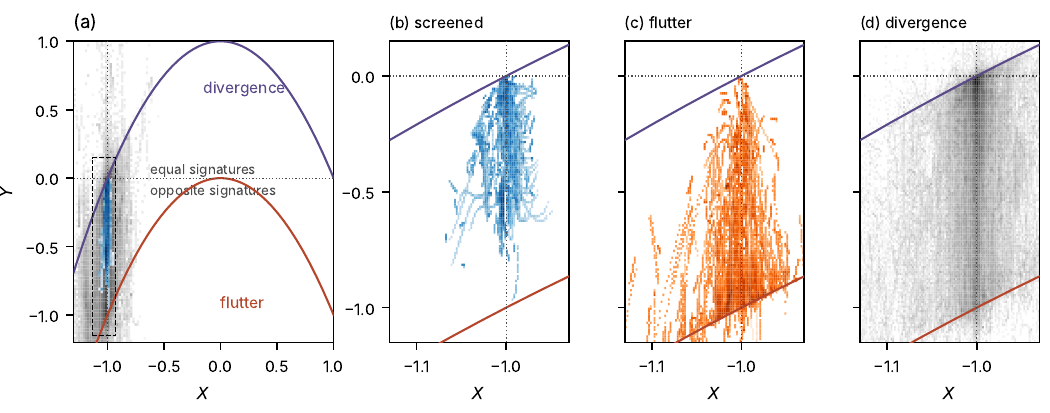}
\caption{Every candidate of the searches of Ref.~\cite{ls1} on the regime plane, at the nominal geometry and $\bar w=2$: the shares of their bands that fall in each cell, summed over the candidates, on a logarithmic colour scale. (a)~The whole plane: all 11\,685 candidates (grey) and the 641 screened designs (blue); the dashed box is the strip shown in (b)--(d). (b)--(d)~The strip near $X=-1$, for the screened designs, those rejected by flutter (928) and those rejected by divergence (10\,104). Red: the flutter boundary $Y=-X^2$; purple: the divergence boundary $Y=1-X^2$; dotted: $Y=0$, which separates equal from opposite signatures, and $X=-1$.}
\label{fig:census}
\end{figure*}

The searches of Ref.~\cite{ls1} produced 1074 candidates for the interstellar mission and 10\,611 for the Solar-System one. A candidate is oscillatory if every eigenvalue of its linearized dynamics has a nonzero imaginary part at every wavelength of its band and in every one of the 15 fabrication variants of Ref.~\cite{ls1} (the nominal geometry, three common-mode errors alone at either sign, and their eight extreme combinations); this operational flag, which a growing flutter pair $\pm\sigma\pm i\omega$ passes, is not a stability test. 250 and 1330 of the candidates are oscillatory, and 186 and 455 pass the finite-time screen, $G\le0.1$; 185 of the 186 screened interstellar designs are oscillatory, the other having a narrow divergence that passes the screen. Figure~\ref{fig:census} places all of them on the plane of Sec.~II\,B at the beam width $\bar w=2$ of the searches, and Table~\ref{tab:census} sorts them by their fate and by two signs at the nominal geometry.

\begin{table}
\caption{The candidates of the searches of Ref.~\cite{ls1} by mission, by the sign of $Y$ and of the offset stiffness $a_{11}$ along the nominal band, (of one sign along the whole band, or of the stated sign in part of it), and by fate: screened, or rejected by divergence (div.), by flutter, or by slow growth without an event.}
\label{tab:census}
\footnotesize
\setlength{\tabcolsep}{4pt}
\begin{tabular}{llrrrrr}
\hline\hline
$Y$ & $a_{11}$ & all & screened & div. & flutter & slow \\
\hline
\multicolumn{7}{l}{\emph{interstellar}}\\
$>0$ in part & $<0$ in part & 92 & 0 & 92 & 0 & 0 \\
$>0$ in part & $>0$ & 314 & 0 & 314 & 0 & 0 \\
$<0$ & $<0$ in part & 480 & 136 & 319 & 21 & 4 \\
$<0$ & $>0$ & 188 & 50 & 98 & 32 & 8 \\
\multicolumn{7}{l}{\emph{Solar-System}}\\
$>0$ in part & $<0$ in part & 460 & 0 & 460 & 0 & 0 \\
$>0$ in part & $>0$ & 759 & 0 & 759 & 0 & 0 \\
$<0$ & $<0$ in part & 5\,901 & 315 & 5\,049 & 537 & 0 \\
$<0$ & $>0$ & 3\,491 & 140 & 3\,013 & 338 & 0 \\
\hline\hline
\end{tabular}
\end{table}

\emph{The beam.} A design sits at $X=(1-r)/(1+r)$, and by Eq.~(5) $r=12\,(1-\partial_\delta Q_1/Q_2)$ for a uniform strip at $\bar w=2$. Where $r>0$ it is at least 31 for every sample of the screened designs and for 92 to 95\% of the others, so that $X$ lies within 0.07 of $-1$. Where $1-\partial_\delta Q_1/Q_2<0$, in 53 to 63\% of the samples of every fate, the offset stiffness $a_{11}$ is negative, $|r|$ is again large, and $X$ lies just below $-1$. Over the nominal bands 99.4\% of the samples of the screened designs lie in $-1.05\le X<-0.95$, against 90.5\% of those rejected by flutter and 82.6\% of those rejected by divergence, and only 600 candidates, none of them screened, reach $|X+1|>0.2$ anywhere along the nominal band where $a_{22}>0$. The concentration near $X=-1$ is set by the beam and the moment of inertia, for every candidate; the screen narrows it only slightly.

\emph{The sign of the coupling.} The soft eigenvalue of $A$ is $\lambda_-=\tfrac12\operatorname{tr}A\,[1-(X^2+Y)^{1/2}]$, so at fixed $X$ a positive coupling product, $Y>0$, lowers it, and a negative one raises it: the coupling of two modes of equal signature repels their eigenvalues and pushes the soft one towards zero, while that of two modes of opposite signature draws them together and stiffens the soft mode. For $r\gg1$, eliminating the stiff tilt gives $k\simeq a_{11}-a_{12}a_{21}/a_{22}$, which differs from $\lambda_-$ by a median 0.45\% of $\operatorname{tr}A$ over the nominal bands. Near $X=-1$ the stable region with $Y>0$ is the sliver $0<Y<1-X^2=4r/(1+r)^2$, of height at most 0.12 for $r\ge31$, while the stable region with $Y<0$ reaches down to $Y\approx-1$, and every stable design with $a_{11}<0$ has $Y<0$ (Sec.~II\,B). The census bears this out without exception (Table~\ref{tab:census}). Every candidate with $Y>0$ anywhere along its nominal band, 1625 of them, was rejected by divergence of the soft mode, 1177 already at the nominal geometry and 448 only in another fabrication variant, and the 641 screened designs all have $Y<0$ along the whole nominal band.

\emph{How the others fail.} A candidate fails the oscillatory test only by divergence. Each of the 10\,104 rejected candidates that fail it meets a real eigenvalue first, never flutter, because a flutter band keeps the eigenvalues complex and passes that test. 8243 of them are oscillatory at the nominal geometry and diverge only in another fabrication variant, so that divergence in some variant removes the most candidates. Flutter removes the oscillatory candidates that fail the screen: 53 of 65 in the interstellar search and all 875 in the Solar-System one have a coalescence as their worst event, and the other 12 grow slowly without an event. The candidates rejected by flutter lie close to the flutter boundary towards the corner $(-1,-1)$ [Fig.~\ref{fig:census}(c)]: the median of their smallest margin $X^2+Y$ at nominal is 0.042, against 0.61 for the screened designs. The acceptance angle of the searches removes no candidate.

\emph{Avoided crossings.} No rejection traces to an avoided crossing. The Landau--Zener exchange of action has no growth rate, so it raises neither $G$ nor the growth measure of the searches; and where the diagonal stiffnesses cross, $a_{11}=a_{22}>0$, at $Y>0$ and at the design's own beam width, which happens in 390 candidates in some variant, the crossing lies inside divergence every time, with $\chi\ge1.56$ (median 990). The candidates with equal signatures were not lost to Landau--Zener transitions: their soft mode diverges.

\emph{What the rejected candidates would do.} A rejected candidate is where the nonlinear passages of Secs.~IV\,A and~IV\,D, rather than $G$, decide the outcome. For 50 candidates of each mission rejected by divergence, chosen by decade of $G$, the cubic coefficient of the soft mode at the event that rejects it is positive, hardening, in 40 and 32, or 79\% and 54\% when weighted by the decades: the reduced soft-mode model therefore predicts local hardening and displaced wells while the divergence lasts (Sec.~IV\,A), and for 25 and 10 of them the soft mode is restoring again by $2^\circ$; bounded full-flight motion requires a nonlinear trajectory check. The others soften and have a threshold. For the worst flutter band of the 53 interstellar candidates rejected by flutter and of 50 Solar-System ones, harmonic balance finds the rate falling with amplitude over the whole part of the band that the sail meets in 6 and 17 (11\% and 44\% weighted), identifying candidates for a bounded nonlinear response; in the others an edge or an interior stretch is subcritical, with a threshold. Whether the amplitudes reached are acceptable in a mission is a separate question, which the linear screen does not ask.

\emph{Capture by the centre.} In the interstellar mission the rejected candidates also give bands entered through a supercritical edge, the case that our designs lack (Sec.~IV\,E). Of their 1439 flutter bands, 443 are entered from a stable stretch: each is the first event in its variant and begins inside the flight. Most are fast, $G>300$ in 406. Of the 37 with $G\le300$, harmonic balance finds 14 supercritical at both edges, and we flew 32 members through each of eleven of them, with the velocity-dependent forces and without them, on force tables computed over each band's window. Each member starts in a stable stretch before the band, with both modes at $0.5\times10^{-4}$ of the centre's largest tilt and the phases spread over a period. The centre's tilt is $a^*=a_{\rm hb}/\sqrt2$, with $a_{\rm hb}$ the harmonic-balance peak scale (Sec.~IV\,D); flights at nine frozen wavelengths per band confirm it, with peaks at 0.96 to 1.03 $a_{\rm hb}$ wherever the centre holds.

In eight of the eleven bands every member is captured, its envelope reaching $a^*/2$ at 3 to 11\% of the band, and then follows the centre, with a median envelope of 0.95 to 1.14 $a^*$ and no return towards zero, as a pulsation from the origin would make [Fig.~9(a)]. In one band, at the end of the flight, three members of 32 run at 0.66 to 0.78 $a^*$ instead. Capture in these eight bands occurs at every sampled phase, and the velocity-dependent forces change the envelope by 1 to 2\% inside the band. Six of the eight bands extend beyond the end of the flight, at 0.05$c$, which the sail reaches inside the band at 0.6 to $1.5^\circ$, still following the growing centre. The other two lie inside the flight, and at their supercritical exit the centre shrinks to zero. The sail does not follow it down: it leaves with 0.85 and 0.96 to 1.01 of the centre's largest tilt, $0.35^\circ$ and $0.8^\circ$, and keeps 0.64 to 0.88 of it to the end of the window, 2.9 and 4~nm later; after the exit it loses 6 to 9\% of its tilt without the velocity-dependent forces and 21 to 23\% with them. In these tested interior bands, the sail therefore retains a substantial oscillation through the supercritical exit, as in BB's flights (Sec.~\ref{app:flutter}). Supercriticality at both edges alone does not fix this outcome; the action retained is not computed theoretically here.

Of the other three bands, one has $G=5.2$ on the part that the flight covers, below the $\ln10^4=9.2$ that a seed needs to reach the centre, and the tilt stays below $0.01^\circ$. In the remaining two every member leaves the force table, which ends at a tilt of $4^\circ$, soon after reaching the centre [Fig.~9(b)]. Both bands end at a divergence of the same variant, at the exit and 0.09~nm after it, where the frequency of the pair falls towards zero and the growth rate reaches 0.15 and 0.54 of the frequency; flights at frozen wavelength escape from the centre there too. Harmonic balance on a single mode calls both bands supercritical throughout: a nearby divergence lies outside that reduction.

\section{The avoided crossing under a change of beam width}\label{app:zoom}

Along its wavelength sweep, at the beam width of the searches, no sail of this study passes an avoided crossing (Sec.~V\,B). This section treats crossings induced by changing the beam width at fixed optics: the transfer in closed form, tests on three gratings selected for nearly constant coupling, in beams several times narrower than the sail, and on a fourth in a beam about as wide as the sail, the growth of the spot as the sail recedes, and a search for a wavelength-driven crossing. It is a test of Eq.~(14) on computed force laws and a prediction for a laboratory test, in which a support can hold two modes close to a crossing (Sec.~VII).

\emph{The transfer.} The beam width separates $X$ from $\chi$. At fixed $\lambda'$, $r\propto\bar w^2$ by Eq.~(5), while $\chi$ changes only through the ratio of beam factors (Sec.~II\,B), so a spot that widens moves a design along its parabola $Y=\chi(1-X^2)$ through $X=0$, at the width $\bar w_c$ where $r=1$, with $\dot X=-d\ln\bar w/dt$ there. For $0<\chi<1$ this is an avoided crossing at nearly constant coupling, stable throughout. Equation~(14), with $\alpha=\bar\omega\dot X/2$ and $\kappa=Y\bar\omega^2/4$, gives the fraction of the action that stays in its diabatic mode,
\begin{equation}
P=\exp\Bigl[-\frac{\pi\chi\bar\omega}{2\,|d\ln\bar w/dt|}\Bigr].
\label{eq:Pbeam}
\end{equation}
For a zoom at a constant rate, $\bar w=\bar w_ce^{t/\tau}$ with $r$ exactly proportional to $\bar w^2$, the crossing is $X=-\tanh(t/\tau)$ and $Y=\chi\,\mathrm{sech}^2(t/\tau)$: the Allen--Eberly case of the Demkov--Kunike model~\cite{demkov1969,allen1975,suominen1992}, whose exact result,
\begin{equation}
P=\frac{\cosh^2\bigl(\tfrac12\pi\bar\omega\tau\sqrt{1-\chi}\bigr)}{\cosh^2\bigl(\tfrac12\pi\bar\omega\tau\bigr)},
\label{eq:Pae}
\end{equation}
reduces to Eq.~\eqref{eq:Pbeam} for $\chi\ll1$. Both rest on averaging over the oscillation, which requires $\bar\omega\tau\gtrsim5$; an exchange of order one, $P\approx\tfrac12$, therefore needs $\chi\lesssim0.09$ and a zoom by a factor $e$ within seconds. A change of beam width on a fixed grating thus converts the oscillation of one mode into that of the other, at a rate set by Eq.~\eqref{eq:Pae}; it moves action between the modes and does not by itself remove it.

\begin{figure}
\centering
\includegraphics[width=\columnwidth]{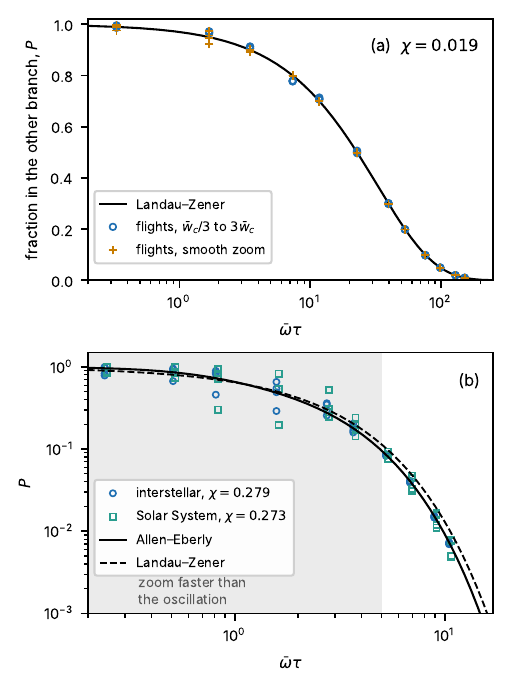}
\caption{The avoided crossing under a zoom of the beam width, at frozen optics: the fraction of the action in the other branch after the crossing against $\bar\omega\tau$, from linear flights with the velocity-dependent forces off. (a)~An interstellar candidate with $\chi=0.019$: the exponential zoom from $\bar w_c/3$ to $3\bar w_c$ (circles: both directions, both start branches) and the smooth zoom (crosses), against Eq.~\eqref{eq:Pbeam}. (b)~Two candidates with $\chi\approx0.28$ on the smooth zoom, against Eqs.~\eqref{eq:Pae} (solid) and~\eqref{eq:Pbeam} (dashed). Shaded: $\bar\omega\tau<5$, where the zoom changes the frequencies within an oscillation.}
\label{fig:lzbeam}
\end{figure}

\emph{The gratings.} Of the 5691 stored spectra with a wavelength at which $0<\chi_c\le0.3$, $r=1$ is reached at some $0.1\le\bar w\le4$, and the band is oscillatory over $\lambda_c\pm1$~nm, we take three, each with the payload at the edges ($\Gamma_I=1/6$). Two are silicon-nitride TE candidates of the interstellar search in a fabrication variant: one with $\chi_c=0.0193$ at $\lambda_c=1.1167~\mu$m, $\bar w_c=0.142$ and $\bar\omega=45.6$~s$^{-1}$, the flattest such spectrum in $\chi$, and one with $\chi_c=0.279$ at $1.0954~\mu$m, $\bar w_c=0.162$ and $\bar\omega=50.4$~s$^{-1}$, whose $\chi$ changes by 0.02\% over $\lambda_c\pm1$~nm. The third is a silicon TM candidate of the Solar-System search, with $\chi_c=0.273$ at $1.0656~\mu$m, $\bar w_c=0.289$ and $\bar\omega=1.18$~s$^{-1}$. Between $\bar w_c/3$ and $3\bar w_c$ the beam factors change $\chi$ by $-4$, $-5$ and $-11$\%, both diagonal stiffnesses stay positive, and $\bar\omega$ changes by up to 29\%, mostly through the intensity gradient of the beam, which multiplies both diagonal stiffnesses.

\emph{The flights.} The linear model at frozen $\lambda'=\lambda_c$, in $u=(y/\ell,\varphi,\dot y/\ell,\dot\varphi)$, starts in the eigenmode of one branch with the other empty. The zoom is $\bar w=\bar w_ce^{\pm t/\tau}$ from $\bar w_c/3$ to $3\bar w_c$, at twelve rates with $P$ of Eq.~\eqref{eq:Pbeam} from 0.01 to 0.99, in both directions, from either branch, and with the velocity-dependent forces off and on: 96 flights per grating. A smooth zoom, $\ln\bar w=\ln\bar w_c\pm\ln10\,\tanh[t/(\tau\ln10)]$, has the same rate at the crossing and 1\% of it at its ends. We measure the invariant actions of Eq.~(10) at the end, with the geometric factor referred to the crossing, where the branches exchange.

\emph{Small coupling.} At $\chi_c=0.019$ the fraction in the other branch follows Eq.~\eqref{eq:Pbeam} within 0.003 for $P\le0.3$, within 0.009 up to 0.7, and within 0.022 up to 0.99 [Fig.~\ref{fig:lzbeam}(a)]. The direction and the start branch change it by at most 0.01, the velocity-dependent forces by $3\times10^{-6}$, and the smooth zoom follows Eq.~\eqref{eq:Pbeam} within 0.002 up to $P=0.8$. The total action is conserved within 2\% for $\bar\omega\tau\ge12$ ($P\le0.7$). In the coordinates, the transfer follows Eq.~(14) with its factor $|\kappa_{21}/\kappa_{12}|=25.3$, within 2\% for $P\le0.2$.

\emph{Large coupling.} At $\chi\approx0.28$ the window $\bar w_c/3$ to $3\bar w_c$ is too short: $X$ reaches only $\pm0.8=\pm1.5\chi^{1/2}$, where the coupling is still 0.6 of its peak, and the fraction follows the averaged two-mode model on that window rather than either formula, 0.03 to 0.07 where Eq.~\eqref{eq:Pbeam} gives 0.10. On the smooth zoom, which completes the crossing, the flights follow Eq.~\eqref{eq:Pae} within 0.01 in $P$ from $\bar\omega\tau=5$ to 11, where $P$ falls from 0.08 to 0.007: within 7\% for the interstellar candidate and 10 to 30\% for the Solar-System one, the relative error growing as $P$ becomes small [Fig.~\ref{fig:lzbeam}(b)]; Eq.~\eqref{eq:Pbeam} is 20 to 45\% higher there, since $1-(1-\chi)^{1/2}>\chi/2$. For $\bar\omega\tau\lesssim4$ the zoom changes each frequency within an oscillation, a single mode is no longer adiabatic, the total action changes by factors of 0.2 to 5, and the fraction depends on the direction and the branch by up to 0.3: the two-mode picture no longer applies.

\emph{A crossing at a usual beam width.} A fourth grating, one of the rejected candidates near $X=-0.63$ at $\bar w=2$ in Fig.~2(a), crosses in a beam about as wide as the sail. It is a silicon-nitride grating of the Solar-System search in TE polarization at its nominal geometry ($m=10.9$~g, $L=1$~m): at $\lambda'=1.5516~\mu$m it has $\chi_c=0.0178$ and reaches $r=1$ at $\bar w_c=1.36$ with the payload at the edges ($\Gamma_I=1/6$), or at 0.96 for a uniform sail, with $\bar\omega=0.297$~s$^{-1}$ there. A smooth zoom confined to usual widths, $\ln\bar w=\ln\bar w_c\pm\ln1.55\,\tanh[t/(\tau\ln1.55)]$, takes the beam between 2.10 and 0.88 sail widths and $X$ to $\pm3.1\chi_c^{1/2}$, while $\chi$ changes by $-1.0$ to $+2.4\%$ and both diagonal stiffnesses stay positive. The peak intensity is 2.2 times that of $\bar w=2$ at the crossing and 5.2 times at the narrow end; heating is not checked. In linear flights at twelve rates, in both directions and from both branches, the invariant action that stays on the start branch is $1-P$ of Eq.~\eqref{eq:Pbeam} within 0.008 for $P\le0.7$, and an ideal pair of oscillators zoomed over the same window departs from Eq.~\eqref{eq:Pbeam} by as much (0.508 at $P=\tfrac12$). On this grating the ratio of the cross-stiffnesses is not constant: $\rho=|a_{21}/a_{12}|$ falls from 290 to 59 as the beam widens across the zoom, so the metric of Sec.~II\,E changes during the transfer, and the invariant actions of the two branches have no common normalization fixed at the crossing. With the geometric factors referred to $X=0$, the odds of the action that changes branch are multiplied by 1.28 from the lower branch and divided by 1.28 from the upper, the same factor within 0.003 at every rate with $P\le0.7$ and in both directions; with $\rho$ frozen at its value at the crossing the factor is 1, and the total invariant action is conserved within $10^{-3}$. The velocity-dependent forces and the Doppler sweep change the fractions by $10^{-4}$ or less.

\emph{The sweep.} At the mission's Doppler rate $\lambda'$ moves by 0.02~nm during the crossing at $P=\tfrac12$ for $\chi_c=0.019$, and much less for the others. The Doppler sweep moves $X$ at $10^{-6}$ to $5\times10^{-5}$ of the zoom's rate. Added to the zoom, the sweep leaves the fraction unchanged: 0.496 and 0.499 against 0.497 and 0.499 at frozen optics for the two directions, and identical values for the other two gratings.

\emph{The beam's own growth.} Suppose the transmitter holds $\bar w=2$ out to its focusing range and the spot then grows with the distance $z$, so that $d\ln\bar w/dt=v/z$. Along the flights of all stored spectra, at the thrust of $\bar w=2$, this rate is a median $4\times10^{-3}$~s$^{-1}$ at 1\% of the interstellar flight's distance and $3\times10^{-4}$~s$^{-1}$ at its end, and $10^{-4}$ to $10^{-5}$~s$^{-1}$ in the Solar-System mission; these are upper bounds, since a wider beam puts less power on the sail. A growth from $\bar w=2$ reaches $r=1$ only where $r<1$ already at $\bar w=2$, i.e. $1-\partial_\delta Q_1/Q_2<\Gamma_I$, where the tilt stiffness nearly vanishes. This happens in three spectra of each mission, all with the payload at the edges, and at every such point that a transmitter could reach $P\le4\times10^{-3}$, and $P\le e^{-29}$ in the Solar-System mission. The crossings of the three gratings above lie at $\bar w_c=0.14$ to 0.29, which a growth from $\bar w=2$ never reaches; at the mission's power such a beam has 50 to 200 times the peak intensity of $\bar w=2$. The flights test the dynamics at stored optics; heating at such intensities is not checked.

\emph{Nonlinear flights.} For the grating with $\chi_c=0.019$ we computed a force table on three rows, at $\lambda_c$ and $\lambda_c\pm0.01$~nm, with 161 tilts within $\pm4^\circ$. Its linear part gives $\chi_c$ within 3\%, and the Jacobian of the force law matches the linear model to $2\times10^{-5}$ at $\bar w_c/3$, $\bar w_c$ and $3\bar w_c$. With the force law of Ref.~\cite{lin2026}, the payload's inertia in the torque and $\bar w(t)$ at each step, 640 flights at $P=\tfrac12$ of Eq.~\eqref{eq:Pbeam} start in the tilt-like branch at tilt amplitudes from $10^{-4}$ to $1^\circ$, with 32 phases each, in both directions of the zoom; the velocity-dependent forces change the result in the fourth digit. Up to $0.01^\circ$, the initial tilt of Ref.~\cite{lin2026}, the fraction in the other branch is $0.500\pm0.007$, the linear result. Above $0.1^\circ$ the passage becomes more adiabatic as the amplitude grows: the fraction is 0.43 and 0.33 at $0.3^\circ$, and 0.13 and 0.02 at $1^\circ$, zooming out and in. The cause is the tilt-to-force coupling. Its linear part, $a_{12}\propto\partial Q_2/\partial\delta$, is small, which is what makes $\chi$ small, but its cubic part is $3.3\,(a/{\rm deg})^2$ of it and equals it near $0.55^\circ$, while the cubic stiffness of the tilt shifts the tilt stiffness by less than 3\% at $1^\circ$. In harmonic balance the coupling grows by the factor $1+\tfrac34g(a_c)$, with $g$ this ratio and $a_c$ the tilt amplitude at the crossing, which is 0.68 to 0.77 of the initial amplitude zooming out and 1.14 to 1.20 zooming in. This accounts for the trend and for the asymmetry, though it underestimates both: it gives 0.46 and 0.40 at $0.3^\circ$. Above $0.3^\circ$ the linear modes no longer carry the invariant, and their total action grows to 1.6 to 2.9 at $1^\circ$. The beam-driven crossing is thus linear below about $0.1^\circ$; at the amplitudes that our flights carry after passages it is a nonlinear Landau--Zener crossing, whose exponent depends on the amplitude.

\emph{No complete crossing along a wavelength sweep.} A search for a grating on which the wavelength sweep alone gives a complete avoided crossing, with $X$ reaching at least $3\chi_c^{1/2}$ on both sides of the crossing and $\chi$ varying by at most 30\% across it, ran over the fabrication ranges of Ref.~\cite{ls1}, with two and three ridges per period, in both missions and both polarizations. It used 54 searches by differential evolution: 32 over the whole ranges (3328 evaluations each) and 22 local ones around the best spectra of a first scan (1665 evaluations each). None found a complete crossing. The furthest reach was $2.55\chi_c^{1/2}$, in a local search; the global searches reached at most $1.15\chi_c^{1/2}$.

\section{Tests of the divergence results}\label{app:divtests}

\begin{figure*}
\includegraphics[width=\textwidth]{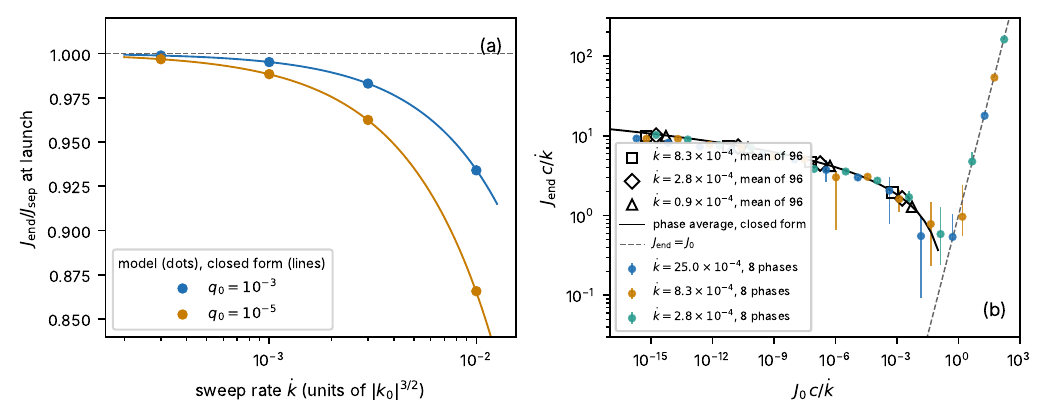}
\caption{Slow passage through a divergence with hardening, Eq.~(18) with $c=1$. (a)~Launched inside the event, $k=-1+\dot kt$: final action over the separatrix action at launch against the sweep rate, for two initial offsets, with Eq.~(26) (lines). (b)~A whole event, $k$ from 1 down to $-0.3$ and back, final against initial action in units of $\dot k/c$, with $\dot k$ the rate at $k=0$: medians over eight initial phases with bars from the smallest to the largest (dots), means over 96 phases (open symbols), the phase average of Eq.~(24) (line) and $J_{\rm end}=J_0$ (dashed). Large actions are conserved; small ones follow Eq.~(24), and the sweep rates collapse.}
\label{fig:toy}
\end{figure*}

This section tests the closed forms of Secs.~IV\,A and~IV\,B on the reduced equation~(18) (Fig.~\ref{fig:toy}) and on flights, and gives the details of the flights of Fig.~7 of the main text.

\emph{Capture when the stiffness curves.} For a slow $k(t)$ that is not linear in time up to the capture, the separatrix-crossing asymptotics~\cite{timofeev1978,cary1986,neishtadt1986} give, in place of Eq.~(22), the time $t_1$ of the first swing and the area of the orbit in the well:
\begin{gather}
\Phi(t_1)=\ln\frac{2\sqrt2\,\kappa_1^{3/2}}{\sqrt c\,a\,|\sin\chi|},\label{eq:t1}\\
2\pi I_{\rm w}=S_\ell(t_1)-\frac{\dot k_1}{c}\,\ln\frac{16\pi\kappa_1^3}{\dot k_1}.\label{eq:capture}
\end{gather}
Here $\kappa=\sqrt{-k}$, $\Phi=\int\kappa\,dt$ from the crossing, $J_0=a^2/2$ and $\chi$ are the incoming action and phase, $S_\ell=4\kappa^3/(3c)$ is the area of one lobe, and $\kappa_1$ and the entry slope $\dot k_1\equiv|dk/dt|_{t_1}>0$, a positive magnitude, are taken at $t_1$.

\emph{Launched inside the event.} In the model, $J_{\rm end}/J_{\rm sep}=0.997$ to 0.999 at $\dot k=3\times10^{-4}|k_0|^{3/2}$ for $q_0=10^{-3}$ and $10^{-5}$, and Eq.~(26) gives the eight values of Fig.~\ref{fig:toy}(a), from 0.866 to 0.999, within $6\times10^{-4}$. In four flights of our TM designs launched inside an event, with linear exponents of 29 to 609, the correction in Eq.~(26) is below 3\% ($\dot k/\kappa_0^3=0.001$ to 0.024), and from a small initial state the soft mode's invariant action~(10) after the event is the separatrix action at launch. It is 1.01 and 1.04 times $J_{\rm sep}(s_0)$ in the two designs whose reduced potential is quartic to 3\%, and 0.92 and 0.95 times the separatrix action of the full reduced potential in the two whose higher-order terms enlarge it by about 20\%. Without the geometric factor the action drifts by up to 30\% over the rest of the flight.

\emph{The flight ends inside the event.} In the model $I_{\rm w}$ is below 6\% of the well's action for $\dot k\le3\times10^{-3}$, for initial amplitudes from $10^{-2}$ to $10^{-6}$, and Eq.~(22) gives it orbit by orbit within 2\% for $q_0\le10^{-4}$. In flights through two of our band-end events, which are crossed within one oscillation, from amplitudes $q_0$ between 0.03 and 3 times the well's position $q_w$ and four phases, the end state is the linear one to within 11\% for $q_0\le0.1\,q_w$; from $q_0=0.3\,q_w$ it reaches the well's scale for some phases; from $q_0\ge q_w$ it ends above the barrier, at 0.13 to 3.1 $q_w$.

\emph{A whole event.} In the model the three parts hold separately (Fig.~\ref{fig:toy}b). Over 96 initial phases at each of four amplitudes and three sweep rates, the action in the well follows Eqs.~\eqref{eq:t1} and~\eqref{eq:capture} orbit by orbit within 0.2\% for $q_0\le10^{-7}$; the exit term has the largest value $\ln2$ within 1\% and a standard deviation of 0.87, against 0.91 for $\ln(2\sin\pi\xi)$; and the slope of $\langle J_{\rm end}\rangle$ against $\ln(1/q_0)$ is 0.551, 0.628 and 0.624 in units of $\dot k_{\rm in}/c$ for the three sweep rates, approaching $2/\pi=0.637$ as the sweep slows. In an event whose stiffness falls 1.5 times faster than it rises the slope is 0.605 in units of $\dot k_{\rm in}/c$ and 0.907 in units of $\dot k_{\rm out}/c$: the entry rate sets it.

\emph{The interior event in flights.} The 96 flights of Fig.~7 of the main text, through the interior event of design (iv) from $q_0=10^{-6}$, $10^{-4}$ and $10^{-2}$ with 32 initial phases each, all leave the event bounded (peak offset 0.67~m, tilt $0.77^\circ$). With the event's own $k(t)$, its entry rate, $c$ at the capture and the invariant initial action, and with no adjustable parameter, Eqs.~\eqref{eq:t1}, \eqref{eq:capture} and~(23) reproduce the flights from $q_0=10^{-6}$ and $10^{-4}$ one by one; the final action uses the exit pseudophase measured from each flight, while its phase average and its upper envelope are predictions that need no such input. Equation~\eqref{eq:t1} gives the time of the first swing, 15 to 27~s after $k$ crosses zero, within 0.02~s (median); Eq.~\eqref{eq:capture} gives the action in the well within 2\% (median); and Eq.~(23), with each flight's exit phase, gives the final action within $0.06\,\dot k_{\rm in}/c$ (median), correlated with the flights over the initial phase at $r=0.98$ to 0.99 [Fig.~7(b)]. The phase average of Eq.~(24) lies 11\% above the flights' means, because $k$ curves between the crossing and the capture; the mean of $2I_{\rm w}$ from Eq.~\eqref{eq:capture}, which allows for that, is within 3\%. From $q_0=10^{-2}$ the logarithm $\ln[\dot k_{\rm in}/(cJ_0)]$ is only 2.6, outside the asymptotic range. The spread over the initial phase is of order $\dot k/c$ at every amplitude and does not grow with the logarithm, as Eq.~(24) requires. It comes from the phase of the separatrix crossing: at the exit the stiff mode holds less than $10^{-5}$ of the soft mode's action, and the scalar reduction~(18), with the flight's own reduced force, reproduces the final action flight by flight (median ratio 0.97 to 1.04). The initial phase sets the time at which the orbit reaches the nonlinear scale; the orbit then spends about 120~s in a well, and as that time changes by a period of the well the exit phase $\xi$ turns once. The final action is a single-valued function of the entry time, with sharp minima, down to $J\approx0$, where the exit falls on the saddle.

\section{Flutter bands in the model and in flights}\label{app:flutter}

This section gives the restricted-model sweeps and the tests behind Secs.~IV\,D, IV\,E and~IV\,F.

\emph{The restricted model.} The separatrix loop of Eq.~(28) reaches $I_{\max}=2I^*$ and encloses
\begin{equation}
S=\frac{8\kappa_0}{\nu}\,\bigl(\sin\theta-\theta\cos\theta\bigr),\qquad \cos\theta=\delta/\kappa_0.
\label{eq:Sflutter}
\end{equation}
Its area grows from zero at $\delta=\kappa_0$ to $8\pi\kappa_0/\nu$ at $\delta=-\kappa_0$. The centre and its loop are born at zero amplitude at $\delta=\kappa_0$: this edge is supercritical. At $\delta=-\kappa_0$ the centre already has $I^*=4\kappa_0/\nu$. Beyond that edge, the origin is linearly stable but coexists with the centre and a saddle at $I_s=-2(\delta+\kappa_0)/\nu$, $\psi=0$. This is the subcritical edge; its threshold tends to zero as the edge is approached. In the full cubic normal form, coupling corrections can change either classification. Locally, the sign of the amplitude derivative of the squared growth rate, $\partial_uQ$ in Eq.~(31), distinguishes the hardening and softening cases.

\emph{Entry through the supercritical edge.} For decreasing $\delta$, the loop opens around a small orbit and grows. Capture carries the orbit along the centre, $|a|^2\simeq I^*(s)$, with a small envelope oscillation. In this model the centre persists beyond the far edge of the linear band and its amplitude continues to grow: a phase-locked autoresonant response~\cite{itin2000captures,fajans2001,itin2018chirp}. Higher-order forces, a diffraction cut-off or failure of slow following can end the lock. Neither $G$ nor the linear band width determines its final amplitude.

\emph{Entry through the subcritical edge.} For increasing $\delta$, the saddle approaches the origin before the band is entered. In the small-seed, slow-sweep limit the departing orbit follows the large loop, whose first peak is $I_{\max}=8\kappa_0/\nu$. The loop subsequently shrinks, so the orbit remains outside and carries away its entry area:
\begin{equation}
I_{\rm end}\simeq\frac{S(-\kappa_0)}{2\pi}=\frac{4\kappa_0}{\nu}.
\label{eq:Iend}
\end{equation}
The corrections depend on sweep rate and logarithmically on seed amplitude. This is a restricted-model asymptotic, rather than a universal law for every flutter band.

The restricted model~(27) shows both outcomes. Swept through its band from the supercritical side it follows $I^*(s)$ through the band and beyond it, to a half-width of the band past the linear edge, where the sweep ended: $\langle|a_1|^2\rangle=2.62$, 10.60, 18.55, 23.82 and 29.07 at five detunings from inside the band to beyond it, against 2.67, 10.67, 18.67, 24.00 and 29.33 from $I^*(s)$. Swept from the other side it jumps at the edge to a first peak of 0.94 to 0.98 of $\sqrt2\,a^*$ there, and leaves the band with 0.83 to 0.93 of the action of Eq.~\eqref{eq:Iend}, from initial amplitudes of $10^{-4}$ and $10^{-6}$.

\emph{Design BB.} \emph{The edges.} Harmonic balance on the tabulated forces, $\xi(a)=2a^{-1}\langle l\cdot f(z(\theta))e^{-i\theta}\rangle$ along an orbit of amplitude $a$, gives the type of each edge from the sign of $d\operatorname{Re}\xi/d(a^2)$ just inside it. The exit edge of each of BB's four launch bands is supercritical, the one interior band is supercritical at both edges, and the two bands at the end of the sweep are entered through a subcritical edge.

\emph{Pulsation.} At a frozen wavelength inside a launch band, a small perturbation grows at the linear rate, peaks, falls back by two to six decades in action and repeats: 12 to 68 times in 30~s, and 415 times in 300~s, with the same peak each time. The peaks are 0.98 to 1.03 times $\sqrt2$ times the tilt of the centre, computed directly as the periodic orbit of harmonic balance with a free shape and equal actions in the two modes. From $10^{-3}$ of the saturation amplitude, with the velocity-dependent forces switched off, the first return is to 1.04 times the initial action, after 1.21~s against $(2/\sigma)\ln(a^*/a_0)=1.19$~s. Harmonic balance along the linear mode's fixed shape, the $a_{\rm hb}$ of Fig.~8, overestimates the centre's action near an edge by $(\kappa_0+|\delta|)/|\delta|\approx2$, so that $a_{\rm hb}\approx\sqrt2\,a^*$, with $a^*$ the centre's tilt; a pulsation therefore peaks at $a_{\rm hb}$.

\emph{The flights.} The three single-parameter errors are launched inside their bands, and their peak tilts, $1.66^\circ$, $4.17^\circ$ and $3.39^\circ$ against $a_{\rm hb}=1.66^\circ$, $4.45^\circ$ and $3.54^\circ$, are the first peaks of such a pulsation, at 1.01 to 1.02 times $\sqrt2$ times the centre's tilt where the centre was computed. No flight is captured by a centre. Those launched inside a band peak, and then keep a slowly falling amplitude above the shrinking loop through the supercritical exit, where the centre ends, as an orbit launched inside a divergence keeps the separatrix action. The two errors that are lost, an edge bias of $\pm5$~nm combined with $-10$~nm in ridge and membrane, are lost to the subcritical edge of their last band. In one the amplitude kept from earlier bands, 1.4 to $1.6^\circ$, runs along the threshold of that edge, rises above it 7~nm before the band and grows until the sail leaves the force table. In the other the tilt stays at $0.02^\circ$ until the subcritical entry, jumps to $2.6^\circ$ within 6.4~s and keeps growing; harmonic balance finds no saturating amplitude there.

\section{Damping: tests and details}\label{app:damping}

This section gives the restricted-model laws and the tests behind Sec.~VI\,A.

\emph{Equal damping of a fluttering pair.} This and the next paragraph give the diagonal-damping laws summarized in Sec.~VI\,A. Consider diagonal damping terms $\gamma_1a_1$ and $\gamma_2a_2$ in the basis of Eq.~(27). When $\gamma_1=\gamma_2$, the zero level of $|a_1|^2-|a_2|^2$ remains invariant. In the reduced $(\psi,I)$ plane the added field is $\dot I=(\gamma_1+\gamma_2)I$, so material areas contract according to
\begin{equation}
\dot S=(\gamma_1+\gamma_2)S.
\label{eq:Scontract}
\end{equation}
For negative total rate, a frozen pulsation spirals toward a focus near the undamped centre. Its area decays on the timescale $1/|\gamma_1+\gamma_2|$, and a small envelope perturbation on twice that timescale. The focus is displaced in phase at first order. Within this reduction, $\gamma_1+\gamma_2=\tfrac12\operatorname{tr}C$; equal damping therefore ties contraction to the trace of the velocity-dependent force.

\emph{Unequal damping.} Near a collision of opposite-signature modes, dissipation can change the outcome through its distribution as well as its total~\cite{krechetnikov2007,kirillov2010}. With $Q=|a_1|^2-|a_2|^2$ and $N=|a_1|^2+|a_2|^2$, the same diagonal model gives
\begin{equation}
\dot Q=(\gamma_1+\gamma_2)Q+(\gamma_1-\gamma_2)N.
\label{eq:Qdrift}
\end{equation}
The motion leaves $Q=0$, so a single contracting loop in that plane no longer describes it. On the undamped zero-level loop, $\oint N\,dt=8\theta/|\nu|$, with $\cos\theta=\delta/\kappa_0$ for $\nu>0$ and $-\delta/\kappa_0$ for $\nu<0$. To leading order a pulsation therefore changes $Q$ by $8\theta(\gamma_1-\gamma_2)/|\nu|$. Since $N\ge|Q|$, this drift raises the floor of the pulsation. With rates of opposite sign there is no nonzero stationary intensity pair in this diagonal model: $Q$ changes monotonically, so the undamped zero-level pulsation cannot persist.

The rates here are the diagonal damping in the chosen amplitude basis. Modal rates outside the flutter band approximate them only when the damping is nearly diagonal in that basis.

\emph{Unequal damping in the normal form.} In the normal form with $|\gamma_1+\gamma_2|\le0.14|\gamma_1-\gamma_2|$, over three choices of the nonlinear detuning, two detunings and three pairs of rates, $\Delta Q$ follows this law within 1\%, and the minima of $I$ rise linearly in time, by 1.2 to 3.0 times $|\gamma_1-\gamma_2|I^*$ per unit time. The area of the loop in the plane $(\psi,I)$ falls linearly too, at about $\tfrac12|\gamma_1-\gamma_2|$ of its initial value per unit time, in 10 of these 18 runs; in the other 8 it grows. The rise of the minima is the robust measure.

\emph{BB's launch band.} The rates $\gamma_1$ and $\gamma_2$ here are the diagonal damping in the basis of Eq.~(27); the rates of the two modes outside the band approximate them only if the velocity-dependent forces are nearly diagonal in that basis. BB's launch band, with edges 3~nm too wide, shows both the rise and the limit of this model. There $\tfrac12\operatorname{tr}C$ is slightly positive, $+8\times10^{-5}$~s$^{-1}$; the two modes outside the band have rates of $\pm5\times10^{-4}$~s$^{-1}$, and the velocity-dependent forces projected on the basis of Eq.~(27) give $\gamma_1=-3.1\times10^{-4}$ and $\gamma_2=+3.9\times10^{-4}$~s$^{-1}$, with off-diagonal parts of $+1.4\times10^{-4}$ and $-3.5\times10^{-4}$~s$^{-1}$, as large as the rates themselves, which Eq.~\eqref{eq:Qdrift} leaves out. In 300~s at $\lambda'=1.00002~\mu$m the pair pulsates 610 times ($\kappa_0=48.7$~s$^{-1}$, $\delta=-47.2$~s$^{-1}$, $\nu<0$), and the minima of $N$ rise linearly, by 0.13 of the centre's $I_1+I_2$, against 0.003 with the velocity-dependent forces switched off; the loop's area falls at $5.2\times10^{-4}$~s$^{-1}$. The two-rate law gives $\Delta Q=0.93$ per pulsation in the same units, 568 in all, close to the rise of the minima, 562; but $Q$ itself changes by only $-156$, so the rise is carried by $N$, not by the drift of $Q$, and its attribution needs the off-diagonal damping.

\emph{Nonlinear damping.} The velocity dependence of $N$ adds real cubic terms to the averaged equations. Harmonic balance after BB's bands gives coefficients of 0.004 to 0.036~s$^{-1}$~rad$^{-2}$, which vanish to $10^{-14}$ when the velocity-dependent forces are switched off, as reversibility requires, against frequency shifts of 3100 to 5900~s$^{-1}$~rad$^{-2}$. They damp at most $1\times10^{-5}$~s$^{-1}$ at a tilt of $1^\circ$ and $3\times10^{-4}$~s$^{-1}$ at $5^\circ$, below the linear rate of BB's upper mode, $1.1\times10^{-3}$~s$^{-1}$ in amplitude. The tilt envelope after the bands accordingly follows the linear damping: flights at a step of 0.25~ms follow the Jacobian's rates to 3 to 6\%, for example a fall of the upper mode's action by $e^{-2.26}$ in 1000~s against $e^{-2.20}$ from the Jacobian.

\emph{Numerical damping.} At the integrator's default step of 1~ms the upper mode's action falls by $e^{-3.5}$ in the same 1000~s, because the fourth-order Runge--Kutta step damps a mode by $(\omega h)^6/144$ per step, which at BB's upper frequency after the bands, 170 to 230~rad/s, is comparable to the physical rate. Numerical damping can thus imitate the weak physical damping of these sails, and the step must be chosen so that it stays below it.

\section{Resonance passages in flights}\label{sm:resonances}

This section compares the steps of the actions at internal resonances in flights with the averaged force law (Sec.~V\,A). The invariant~(33) is tested by the ratio of the two modes' steps, which cubic terms make independent of the initial state. At the three first TM crossings it is $-0.047$ and $-0.040$, $-0.092$ and $-0.084$, and $-0.036$ and $-0.035$ from the initial state of Ref.~\cite{lin2026} and from one 100 times smaller, and the averaged coefficients give it within 12 to 28\%; for the two-dimensional design they give it within 5\%.

\emph{Our TM flights.} In four flights of our TM designs launched inside an event, the linear frequencies cross 1:3 four times, in three designs, at $\lambda'=1.0846$ to $1.1089~\mu$m, each crossing lasting $\sqrt{2\pi/|\dot\nu|}=62$ to 66~s, with $\nu=3\omega_{\rm lo}-\omega_{\rm hi}$. There the resonant phase follows the detuning: a passage, not a capture. At the first crossing of each design the soft mode's invariant action falls by 35 to 64\% from the initial state of Ref.~\cite{lin2026} and by 0.2 to 13\% from the state 100 times smaller, and the stiff mode's grows by factors of 3 to 14 and 4 to 530. The flight's own force law, averaged over the two modes' phases, predicts these steps once its coefficients follow the amplitudes through the passage: $-32$ to $-82\%$ and $-0.2$ to $-15\%$ for the soft mode, $\times3.3$ to $\times12$ and $\times4.8$ to $\times660$ for the stiff mode, with correlations of 0.90 to 1.00 between model and flight through the passage. With the coefficients frozen at the amplitudes before the passage, the model gets the signs but misses by up to a factor of 3: the stiff mode's resonant forcing over one passage is 2 to 31 times its own amplitude, so these passages are not perturbative for it. At the second crossing, where both actions are small, the steps are a few percent and depend on the phase. In these TM flight examples, the higher-order 1:5 and 1:7 resonances give predicted soft-mode steps below $10^{-3}$, with none resolved above the background. These passages are distinct from the finite-amplitude BB captures of Sec.~V\,A. The TM frequency ratio stays above 2.6, so 1:2 is never reached.

\emph{BB under fabrication errors.} The linear frequencies cross 1:3 at $\lambda'=1.042$ to 1.048~$\mu$m for the three single errors, and at 1.028, 1.091 and 1.219~$\mu$m for combined ones; the amplitude-dependent frequencies move these crossings by at most 3~nm. Across them the upper modes' actions change by 2 to 9\%, and the lower modes', which are smaller, by $-7\%$, $\times1.7$ and $\times4$. At the combined errors, with tilts of 4.5 to $7^\circ$, the higher orders are not small.

\emph{A two-dimensional sail.} The design of Sec.~III\,E crosses 1:3 ($f_2=3f_1$) at $\beta=0.01318$ in one polarization ($p$) and $0.03206$ in the other ($s$), sweeping the detuning $3\omega_1-\omega_2$ at $3.5\times10^{-4}$ and $1.7\times10^{-3}$~rad/s$^2$, so that each passage lasts $\sqrt{2\pi/|\dot\nu|}=135$ and 61~s. Its invariant actions step there (Fig.~5, row 3). The flight's own force law, averaged over the two modes' phases at the flight's amplitudes and integrated from the flight's state through the passage, predicts the steps: $+6.0\%$ and $+5.0\%$ in the two modes in $p$, against $+6.4\%$ and $+5.2\%$ measured, and $-0.6\%$ and $+2.8\%$ in $s$, against $-0.6\%$ and $+2.7\%$. Smaller steps, at most 0.3\%, occur at 1:4 and 1:5, and none is resolved at 1:2, which the symmetry suppresses to fifth order. Across the 92 and 84 rows of the force table away from resonances the actions step by at most 0.06\% and 0.08\%.

\emph{Capture probabilities.} The extended phase ensembles and limitations of the local probability estimates are discussed in Sec.~\ref{sm:resonance_details}.

\section{The approach to an exceptional point}\label{sm:ep}

\begin{figure*}
\centering
\includegraphics[width=0.88\textwidth]{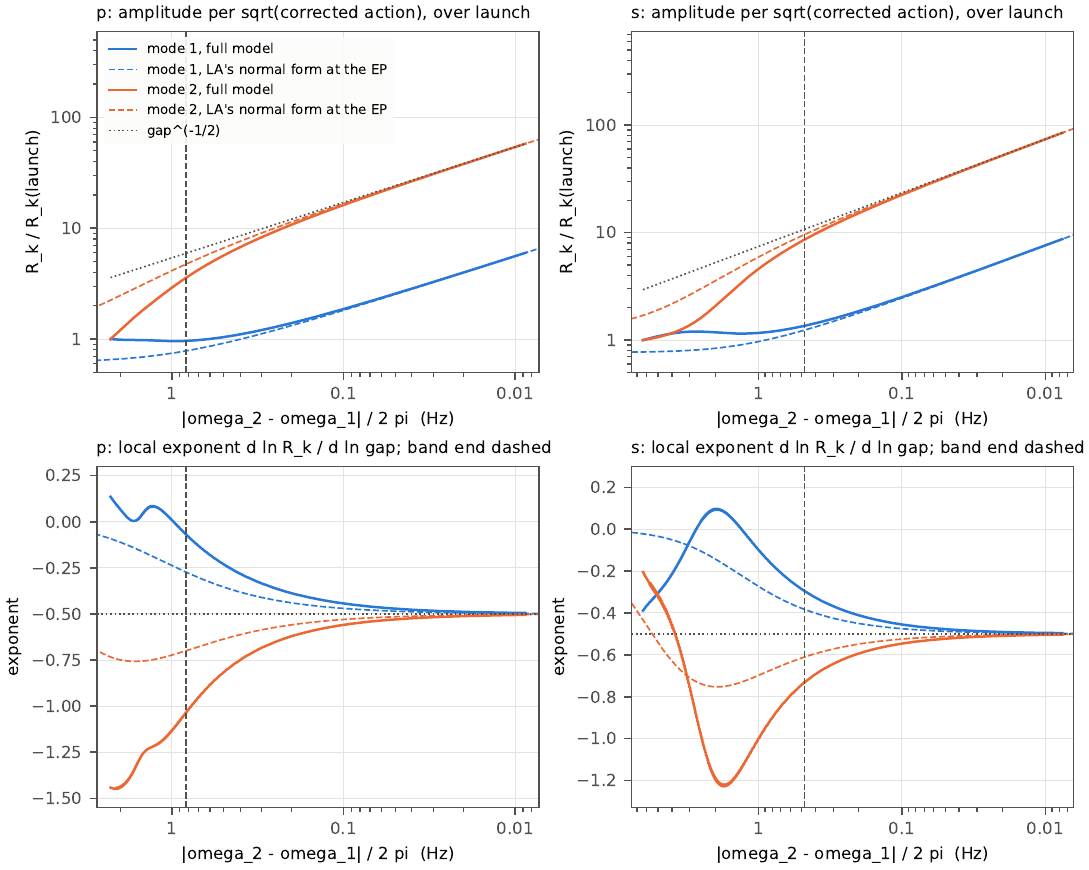}
\caption{Amplitude per square root of invariant action, $R_k$, against the frequency gap, approaching the exceptional point (top), and its local exponent (bottom), for the full model and the normal form~(12) frozen at the exceptional point; the line marks $-1/2$.}
\label{fig:scaling}
\end{figure*}

Figure~\ref{fig:scaling} shows the amplification of Sec.~III\,E against the frequency gap, with its local exponent.

\section{Random sweeps}\label{sm:random}

\begin{figure*}
\includegraphics[width=\textwidth]{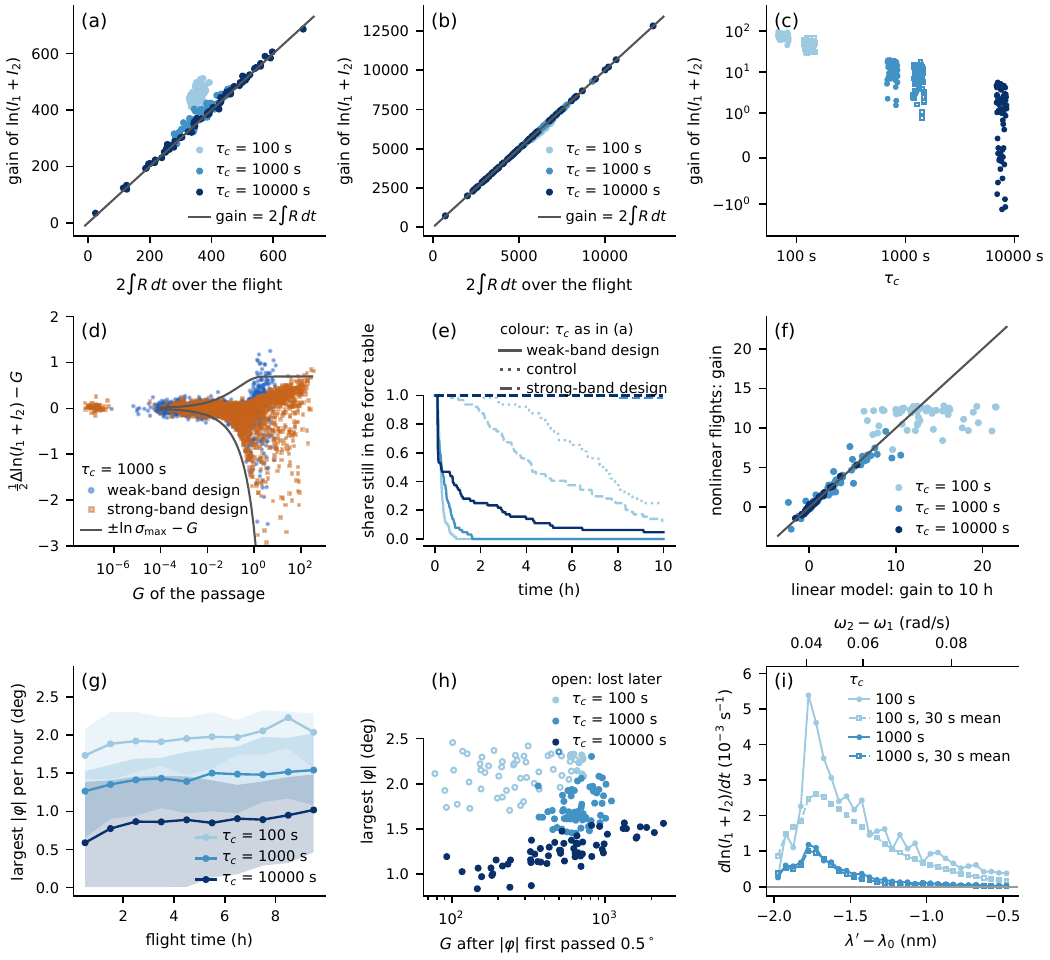}
\caption{Random sweeps: the laser wavelength drifting as an Ornstein--Uhlenbeck process ($\sigma=1$~nm, clipped at $\pm2$~nm, correlation time $\tau_c$), for three designs of the Solar-System mission and 64 drift paths per $\tau_c$. (a), (b) Gain of $\ln(I_1+I_2)$ over a whole flight in the linear model against the band's occupation integral $2\int R\,dt$ along the path, for the weak-band (a) and strong-band (b) designs. (c) Gain of the control, whose band the drift never reaches; open symbols: the same paths smoothed by a 30~s running mean. (d) The jump of each passage, $\tfrac12\Delta\ln(I_1+I_2)-G$, against its $G$ at $\tau_c=10^3$~s, with the bounds $\pm\ln\sigma_{\max}-G$ of Eq.~(16). (e) Share of nonlinear flights still inside the force table over 10~h, by design (line style) and $\tau_c$ (colour). (f) The control: nonlinear flights against the linear model. (g) The strong-band design: largest tilt per hour, median and 5--95\% range. (h) Its largest tilt against the band's $G$ accumulated after the tilt first passed $0.5^\circ$; open symbols: flights lost later. (i) The control: growth rate per 0.05~nm bin of $\lambda'$, with the frequency gap $\omega_2-\omega_1$ on the upper axis, for the raw and the smoothed paths.}
\label{fig:drift}
\end{figure*}

This section gives the model and the passage statistics behind Sec.~VI\,B (Fig.~\ref{fig:drift}).

\emph{Model.} The laser's wavelength is $\lambda_0+\mathrm{clip}[\xi(t),\pm2~\mathrm{nm}]$, with $\xi$ an Ornstein--Uhlenbeck process of standard deviation $\sigma=1$~nm before the clipping and correlation times $\tau_c=10^2$, $10^3$ and $10^4$~s, sampled exactly at 1~s nodes, linear between them, and started from its stationary law; the sail sees it Doppler-shifted. The clipping, a pointwise saturation, makes the process non-Gaussian. Among the oscillatory designs of the Solar-System mission of Ref.~\cite{ls1}, 687 fabrication variants of these designs have an event inside the drift window but outside the operating band; of their events 677 are flutter and none a divergence, and the others are growth of an oscillating pair through the velocity-dependent forces alone. We take three. A \emph{weak-band} design has a flutter band from $-1.67$ to $-0.47$~nm with a peak rate $R_{\max}=5.2\times10^{-3}$~s$^{-1}$; a \emph{strong-band} design, in a fabrication variant, has one from $+0.15$~nm to beyond the window, with $R_{\max}=0.079$~s$^{-1}$; and a \emph{control} has its band at $-2.10$ to $-2.04$~nm, just beyond the drift's reach. Their frequencies are 0.57 to 0.89~rad/s. The linear model follows whole flights, 1.75 to 2.0 days, for 64 drift paths per $\tau_c$, with propagators over 0.25~s. The nonlinear integrator of Ref.~\cite{lin2026} follows the first 10~h of the same paths, from the Solar-System initial state of Ref.~\cite{ls1} scaled by 0.01; a flight ends, and we call it lost, when its tilt leaves the force table at $15^\circ$, the end of the modeled range. These survival counts are therefore 10~h diagnostics from a reduced initial state, not survival probabilities of whole missions.

\emph{Passages.} The occupation integral below needs no definition of a passage, but counting passages does: an ideal Ornstein--Uhlenbeck path recrosses a boundary arbitrarily often. We define a passage as an excursion of $\lambda'$ out of the stable interval shrunk by 0.05~nm at each end, resolved at 1~s, from the last second inside to the first after; $G$ is the growth integral over it, and we count passages with $G\ge0.01$. The normal-form bound of Eq.~(16): $\tfrac12\Delta\ln(I_1+I_2)\le\ln\sigma_{\max}$ is obeyed by 97 to 100\% of the strong-band design's passages with $G\ge0.01$ [Fig.~\ref{fig:drift}(d)]. The weak band ends inside the window, so an excursion can cross it and come back; counted as two passages, 96\% of those stay within $\ln\sigma_{\max}+\ln2$. The mean jump is $G$ itself: for $G\ge10$, $\langle\tfrac12\Delta\ln(I_1+I_2)\rangle-G=-0.02$ to 0.00. This is what a random phase at entry gives, for a state of fixed norm in the symmetrized basis whose angle relative to the singular vectors is uniform in the real normalized scattering plane. A map with singular values $\sigma_{\max}$ and $1/\sigma_{\max}$ raises $\ln|a|$ by $\ln[(\sigma_{\max}+\sigma_{\max}^{-1})/2]$ on average over that angle, and Eq.~(16) makes $\sigma_{\max}+\sigma_{\max}^{-1}=2e^{G}$ exactly. For the two complex modal amplitudes this is the equal-intensity case. At fixed incoming intensities with imbalance $\eta=(|a_1|^2-|a_2|^2)/(|a_1|^2+|a_2|^2)$ and a uniform relative phase, the action-normalized transfer with $r=e^G$ gives
\begin{equation}
\langle\Delta\ln\|a\|\rangle=\tfrac12\ln\Bigl[\tfrac12\Bigl(2r^2-1+\sqrt{1+4r^2(r^2-1)\eta^2}\Bigr)\Bigr],
\label{eq:etaavg}
\end{equation}
which is $G$ at $\eta=0$ and $\tfrac12\ln(2e^{2G}-1)$ with one incoming mode empty (1.31 instead of 1 at $G=1$). Amplification at a conserved intensity difference makes that difference small compared with the growing total, so the equal-intensity value applies approximately after strong passages; the agreement above is an empirical comparison in the tested cases. Under a random sweep, $G$ is the mean jump and $\ln\sigma_{\max}$ the largest.

\emph{The difference-frequency channel.} Second-order stochastic averaging of the linearized drift, Sec.~VI\,B, gives for $n=(\langle|a_1|^2\rangle,\langle|a_2|^2\rangle)^{\mathsf T}$ and $p=B_{12}B_{21}/(\omega_1\omega_2)$,
\begin{equation}
\dot n=\frac{S(\omega_2-\omega_1)}{4}
\begin{pmatrix}
-p&B_{12}^2/\omega_1^2\\
B_{21}^2/\omega_2^2&-p
\end{pmatrix}n.
\label{eq:combination}
\end{equation}
Its negative-product case gives the rate $\Gamma$ of Eq.~(37); Appendix~C gives the compatibility of its sign with the Krein structure. In a two-mode model with $\omega_{1,2}=1$ and 1.1, $|B_{12}|=|B_{21}|=0.02$ and an Ornstein--Uhlenbeck $\xi$ ($\sigma=1$, $\tau=10$), Eq.~(37) gives $1.8\times10^{-3}$ against $1.65\times10^{-3}$ measured for $\ln\langle I\rangle$, and $2\times10^{-5}$ with the other sign; the typical realization, $\langle\ln I\rangle$, grows at about half the rate. For the unclipped Ornstein--Uhlenbeck process, $S(\omega)=2\sigma^2\tau_c/(1+\omega^2\tau_c^2)$, which we use as an approximation for the clipped one; it falls 9.4 times at 0.04~rad/s from $\tau_c=10^2$ to $10^3$~s, and the control's growth falls 6.4 times. The growth depends on the spectral content of the drift near the difference frequency, not only on $\sigma$ and $\tau_c$: the same paths smoothed by a 30~s running mean, which keeps most of the power below 0.05~rad/s, lower the control's gain from 72 to 46 at $\tau_c=10^2$~s and from 11 to 8 at $10^3$~s. The channels at $2\omega_k$ and $\omega_1+\omega_2$, which Eq.~\eqref{eq:combination} omits, see a spectral density about $10^{-3}$ of $S(\omega_2-\omega_1)$ at each $\tau_c$ here. Across the 0.05~nm bins of Fig.~\ref{fig:drift}(i), the measured rate of $\langle\ln(I_1+I_2)\rangle$ is 0.97 to 1.24 times $\Gamma/2$ (medians over the bins at the three $\tau_c$, quartiles 0.4 to 1.9), for the control and the weak-band design alike; the formula fails within about 0.1~nm of a band's edge, where $\Gamma$ diverges and the measured rate does not: close to an exceptional point the modulation is not weak against the gap. Equation~(37) assumes a small modulation, and this drift spans $\pm2$~nm. Under a weak drift ($\sigma=0.05$~nm) at a frozen $\bar\lambda$, the rate is 0.93 to 1.21 times $\Gamma/2$ for $\tau_c=10$ to 300~s.

\section{A chirp in a coherent array}\label{sm:chirp}

In a coherent array a common chirp $\dot\nu$ turns a delay mismatch $\Delta\tau$ between channels into a frequency offset $\dot\nu\Delta\tau$, which the phasing must follow; chirped seeds are used in kilowatt fiber amplifiers whose outputs are combined coherently~\cite{white2017}.

\section{Laboratory matching and timescale estimates}\label{sm:lab}

The laboratory tests proposed in Sec.~VII match individual passages. They require the local coefficients of the optical and mechanical forces, the launch amplitude and phase, and the sweep rate in units of the relevant mode frequencies. Matching a frozen optical force family is a more limited requirement than reproducing every term of a relativistic flight equation.

\emph{Frozen optical forces.} In the sail frame, the longitudinal Doppler factor changes the wavelength to $\lambda_0/D$ and the incident power to $PD^2$. For the leading velocity-independent rigid-sail model, a wavelength chirp and a proportional power ramp can therefore trace this optical force family on a scaled copy. The grating response, beam-to-sail width ratio and dimensionless inertia $I/(mL^2)$ must be matched, as must the chosen coordinate normalization. A common power multiplier changes the optical forces relative to both translational mass and rotational inertia only when their geometric relation is preserved. A support adds its own stiffness, coupling and damping, which must be measured and included.

\emph{Time compression.} Write the dimensionless-coordinate flight equation locally as $\ddot q=f(q,t)+C(t)\dot q$. A compressed trajectory $q_{\rm lab}(\tau)=q_{\rm flight}(K\tau)$ requires
\begin{equation}
\frac{d^2q_{\rm lab}}{d\tau^2}
=K^2 f(q_{\rm lab},K\tau)
+K C(K\tau)\frac{dq_{\rm lab}}{d\tau}.
\label{eq:labtime}
\end{equation}
Position-force coefficients and velocity-force coefficients thus scale differently. A common optical-power multiplier does not in general reproduce both. For a local passage in which damping is perturbative, matching the reduced coefficients and dimensionless traversal rate is sufficient to test the leading passage law; damping corrections can then be measured separately. Nonlinear velocity terms require their own matching if they are retained.

\emph{Optical and mechanical scales.} For a geometrically similar sail of side $L$, areal density $\sigma$ and incident power $P$, with optical stiffness dominant and comparable dimensionless force derivatives,
\begin{equation}
\bar\omega^2\propto\frac{P}{\sigma cL^3}.
\label{eq:labscale}
\end{equation}
The interstellar examples have $\bar\omega\approx20$~rad/s. A 9000-s flight contains about $3\times10^4$ oscillations; compressing it to ten seconds would require $K=900$, or a device near 2.9~kHz whose relevant stiffness is mostly optical. The platforms below do not provide that combination. A 1-mm copy with areal density of order $1$~g/m$^2$, at an intensity of $1$~MW/m$^2$, has an optical timescale of the same order as the flight under these assumptions. Increasing to the flight's intensity, several thousand times larger, would increase its frequencies by a factor of a few tens. These are scaling estimates, not a thermal or mechanical feasibility demonstration for such a copy.

The bigrating experiment of Ref.~\cite{chu2019} has a period of about 142~s, roughly 450 times longer than the representative flight period. Radiation pressure adds 11.6\% to the torsion-fibre stiffness, and the support's amplitude decay time is about a day. Its measured amplitude reduction for light switched on at equilibrium was 5.2\%. A ramp over many periods instead conserves the oscillator action to leading order, predicting the ratio $[k_f/(k_f+k_{\rm RP})]^{1/4}$, or a reduction of about 2.7\%, after the support damping has been divided out. This is a direct calibration of the adiabatic transport used in the passage models.

At the other timescale extreme, a tethered silicon-nitride membrane with a 40-$\mu$m pad resonates at 9.4~kHz; light of $1$~MW/m$^2$ exerts about 80~fN against a spring stiffness of $2\times10^{-3}$~N/m~\cite{michaeli2025}. Its high mechanical frequency does not imply a comparably large optical stiffness. A supported device can instead be tuned so that two modes lie near a crossing or resonance, allowing the optical contribution to move them through it. The associated optical coupling must remain faster than the support's damping.

An event lasting $N$ oscillations in the matched reduced model takes $N$ periods of the laboratory device. The flight events span a few to a few thousand oscillations, so a selected event can be more accessible than an entire flight. On a torsion oscillator the corresponding durations range from minutes to days. The relevant observable is the amplitude, phase or action left by the selected passage, with the support contributions accounted for.
\section{Additional nonlinear coefficient and resolution checks}\label{sm:nonlinear_details}

\emph{Cubic coefficients.} For the 31 divergences of the designs of Ref.~\cite{ls1}, the cubic coefficient is obtained from finite offsets and tilts along the soft mode. In the unit-length convention $(y/\ell,\varphi)=qv$, $\ell=L'/\sqrt{12}$, $|v|=1$, 29 coefficients are positive, between 0.5 and 790~s$^{-2}$, and vary by no more than 25\% across their events. In 25 events the quintic term is below 15\% of the cubic at a tilt of $3^\circ$. Two divergences are subcritical. For the interior event of Fig.~6, the parallel-transport coefficient is 54.38--57.92~s$^{-2}$ and its ratio to the unit-length coefficient is 0.99909--0.99982. The normalization change therefore has little numerical effect in this particular test, although the parallel-transport convention is needed in the derivation.

\emph{Resolution of the interior divergence.} The force table used for the flights in Figs.~6 and~7 uses 30 diffraction harmonics and gives $G=164$. The event scan in Table~\ref{tab:events}, with 40 harmonics as in Ref.~\cite{ls1}, gives $G=123$. With 30 harmonics, $\partial Q_2/\partial\delta$ is 2.2--2.4\% lower, reducing the soft stiffness by about 0.46~s$^{-2}$. For this shallow event, $k$ is of order $\pm2$~s$^{-2}$ and the parabolic estimate $G=\pi|k_{\min}|/(2\ddot k)^{1/2}$ changes by about 88 per s$^{-2}$ of its depth. The final-action comparison uses the stiffness and cubic force from the same table as each flight; it does not assume that these two optical resolutions give the same event exponent.

\emph{A frozen flutter pulsation.} A two-mode model with position-only circulatory force and a hardening cubic term provides a check of the first peak and recurrence described in Sec.~IV\,D. Starting at amplitude $10^{-4}$, its envelope reaches 4.596, compared with the prediction $\sqrt2\,a^*=4.619$, returns to $9.7\times10^{-5}$, and repeats at the same peak amplitude. The model is $x''=-Ax-(x_1^3,0)$, with $A=\omega^2I+\bigl(\begin{smallmatrix}d&b\\-b&-d\end{smallmatrix}\bigr)$, $\omega=10$, $b=4$ and $d=0$. These frozen pulsations are distinct from capture by a centre that emerges during a sweep.

\emph{Related phase portraits.} In Eq.~(30), the coupling is a quadratic anisotropy, as for a parametric drive in a rotating frame. A direct drive instead produces a linear term: the origin is no longer an equilibrium, and above threshold the resonance separatrix has an inner loop within an outer one~\cite{itin2018chirp}. This is the driven-oscillator limit of an almost empty mode (Sec.~\ref{sm:resonance_details}). Related 1:1 normal-form phase portraits describe nonlinear dynamical instabilities of an atom--molecule condensate dark state~\cite{itin2008darkstate}.

\section{Additional resonance and control diagnostics}\label{sm:resonance_details}

\subsection{Selection rule and normalization}

For a resonance $\omega_1{:}\omega_2=p{:}q$, a monomial $a_1^{m_1}\bar a_1^{n_1}a_2^{m_2}\bar a_2^{n_2}$ in the equation for $a_1$ is resonant when $m_2-n_2=jp$ and $m_1-n_1-1=-jq$ for a nonzero integer $j$. Its degree has the parity of $1+j(q-p)$. The odd force symmetry therefore allows degree $p+q-1$ for even $p+q$, and first allows degree $2(p+q)-1$ for odd $p+q$. This gives the orders quoted in Sec.~V\,A; the rule determines the lowest allowed degree, not the magnitude of its coefficient.

The invariant of the retained 1:3 system can also be put in Manley--Rowe form. With $b_1=(3/|g_1|)^{1/2}a_1$, $b_2=|g_2|^{-1/2}a_2$ and $\sigma_{\rm res}=\operatorname{sgn}(g_1g_2)$, Eq.~(33) becomes $|b_1|^2+3\sigma_{\rm res}|b_2|^2=3\operatorname{sgn}(g_1)\mathcal N$. The sign of this resonant invariant is set by the nonlinear force and is independent of the chosen frozen linear Krein structure. The computed cubic resonant coefficients are imaginary to $10^{-9}$ in relative terms, consistent with the retained reversible averaged equations.

\subsection{An island away from the action boundaries}\label{sm:island}

Suppose the resonance $\Delta(I_r,t)=0$ lies in $I,J>0$ and the resonant island is narrow on both action scales. Then the coupling can be frozen at $I_r$, the detuning $\Delta$ of Eq.~(34) linearized with slope $\Delta_I$ along the invariant curve, and $P=I-I_r(t)$ gives the local pendulum with torque
\begin{equation}
F=\tfrac12\Delta_IP^2-b\cos\psi+\dot I_r\,\psi,
\quad b=2g_1I_r^{3/2}J(I_r)^{1/2},
\label{eq:Ftorque}
\end{equation}
where $\dot I_r=-\dot\Delta/\Delta_I$ and $\dot\Delta$ denotes the change at fixed action. The term linear in $\psi$ is due to the moving resonance~\cite{itin2000captures,neishtadt2006}. A loop exists for
\[
R=\frac{|\dot\Delta|}{|\Delta_Ib|}<1,
\]
whereas $R>1$ gives passage without locking in this local model. Capture into a loop requires its area to grow. The pendulum width scale, $2\sqrt{|b|/|\Delta_I|}$ in $I$, must be small compared with $I_r$ and must induce a change in $J$ small compared with $J(I_r)$. The criterion cannot be extended to a resonance that reaches a zero-action boundary [Fig.~2(f)]. This and the almost-empty-mode limit below are the two schematic limits of Fig.~2(f). In the flights examined here neither decides the outcome: the 1:3 islands are not narrow, and the slower mode is substantially depleted while its phase feedback is not negligible.

\subsection{The almost-empty-mode approximation}

At four of our 1:3 crossings and at BB's 1:5 crossing, the faster mode enters with a small fraction of the slower mode's action. If the slower mode's depletion and phase feedback stayed negligible, it would act as a prescribed drive and the faster mode would follow the local autoresonance problem~\cite{fajans2001,itin2018chirp}.

For the leading 1:$m$ resonant pair, with frequency shifts included, define $c=a_2e^{-im\theta_1}$ and $I=|a_1|^2$, $J=|c|^2$. Direct differentiation gives
\begin{align}
\dot c={}&i(\Omega_2-m\Omega_1)c+ig_2I^{m/2}\nonumber\\
&-im g_1 I^{(m-2)/2}(\operatorname{Re}c)c.
\label{eq:boundary_feedback}
\end{align}
The final term is the resonant feedback on the slower mode's phase. Relative to the driving term its magnitude is bounded by $m|g_1/g_2|J/I$. Moreover, on a fixed invariant curve, the pump action is $I=I_b-(g_1/g_2)J$, where $I_b$ is its value at $J=0$. Treating the slower mode as a prescribed drive consequently requires both small depletion and small phase feedback over the passage. Expanding the detuning along this curve gives $\Delta_b+\Delta_JJ+\cdots$, with $\Delta_J=\Delta_I\,dI/dJ$. Dropping the feedback and the change of the drive amplitude then gives the driven-oscillator approximation, $\dot c\simeq i(\Delta_b+\Delta_J|c|^2)c+ig_2I^{m/2}$. A small ratio $J/I$ alone is therefore insufficient when the coupling ratio $|g_1/g_2|$ is large. Its autoresonance threshold also assumes a locally linear chirp and slowly varying forcing and nonlinear detuning~\cite{fajans2001}.

At the four 1:3 crossings of our designs and at BB's 1:5 crossing, the action ratio $J/I$ at the start of the phase ensembles is $10^{-5}$ to $2\times10^{-2}$. At the two 1:3 passages whose sweep has the capture-compatible sign, the entry-state prescribed-drive estimates are 0.87 and 0.93 of the local autoresonance threshold. During the passage, however, the pump is depleted by up to 83--88\% and the feedback bound $m|g_1/g_2|J/I$ reaches 17--24, so these estimates do not decide capture. The absence of sustained locking is established by the two-mode integrations of Eq.~(34) and by the flights. Here $I_k=|a_k|^2$; the flights' action changes use the corrected modal actions, which equal $2\omega_k|a_k|^2$ at the ensembles' start and include the geometric and damping factors later.

\subsection{Phase ensembles and observed locking}

For linearly swept detuning $\Delta_0=p\omega_2-q\omega_1$, the untrapped resonant phase satisfies $\psi-\psi_r=\dot\Delta_0(t-t_r)^2/2$. A passage therefore stays in a phase window of $2\pi$ for about $2\sqrt2$ passage times $T_p=(2\pi/|\dot\Delta_0|)^{1/2}$. Sustained locking is distinguished from this finite residence time.

At five sampled 1:3 crossings, four of our designs' passages and one of BB's, none of 160 flights, with the resonant phase spread evenly over the circle, is captured; the phase is held for 2.0 to 3.4 passage times. The averaged equations likewise capture none of 640 trajectories. At the crossing of design (iii), $\lambda'=1.0846~\mu$m and $T_p=62$~s. Its lower-mode action falls by a median 35\% (range 21--76\%), while the upper-mode action rises by a median factor 3.1 (2.1--5.4). Further force-law comparisons are in Sec.~\ref{sm:resonances}.

The BB 1:5 lock occurs for all 32 sampled phases and starts at $\lambda'=1.201$--$1.204~\mu$m. The recorded locked intervals span 156--345~s; twelve are truncated by the end of the simulated flight. In the displayed flight the phase lock lasts 336~s ($\lambda'=1.2016$--$1.2244~\mu$m). Its spectra show capture rather than a forced fifth harmonic. With $\varpi$ the measured angular frequencies, the free upper peak lies 12 to 5~rad/s below $5\varpi_{\rm lo}$ before the lock in 16 and 32~s windows, and the component at $5\varpi_{\rm lo}$ is two to four times weaker. From $\lambda'=1.2014~\mu$m the free peak merges into $5\varpi_{\rm lo}$, whose tilt amplitude grows from about $4\times10^{-4}$ to $6.5\times10^{-3}$~rad while the lower mode loses action. Through the plateau only a symmetric pair of side peaks at $5\varpi_{\rm lo}\pm\delta$, $\delta=1.8$--6.2~rad/s, remains: the spectrum of a libration with $\psi$ ranging over 0.5--1.8~rad. The band-passed phase slips only before the lock. Coefficients frozen at the linear crossing place this resonance about $0.02~\mu$m after the observed onset; coefficients that follow the wavelength place it close to the observed onset, but at entry their nonlinear shifts and background sweep disagree with the measured approach. At 1:7 long locks also occur (2 of 32 flights, about 210~s, at the stored step of 0.25~ms), but which members capture changes under timestep refinement; we leave this passage to future work.

The slow-mode nonlinear frequency shifts at the higher-order captures are 6--10\% of its frequency. Keeping the leading resonant pair at $m=5$ or 7 gives the same invariant reduction as at 1:3, with phase $\psi=\theta_2-m\theta_1$ and coupling term $-2g_1I^{m/2}J^{1/2}\cos\psi$. A quantitative swept capture law, which would also need the drift of the invariant curves (Appendix~B\,2), is left open.

\subsection{Which resonances are placed by the beam}\label{sm:control_details}

For $|r|\gg1$, eliminating the stiff tilt gives $\omega_-^2\simeq a_{11}(1-\chi)$ and $\omega_+^2\simeq a_{22}+a_{12}a_{21}/a_{22}$. Opposite-sign cross-couplings stiffen the soft mode and soften the stiff one; the frequency ratio is approximately $[r/(1-\chi)]^{1/2}$. Where $a_{11}<0$, the coupling supplies the soft mode's entire restoring stiffness.

At $\bar w=2$, the 186 screened interstellar designs have a median launch frequency ratio of 6.4 (range 2.0--25); 68 nominal bands cross 1:3 and eight cross 1:2. The 455 Solar-System designs have a ratio near 2.7 over their shorter band; 20 cross 1:3 and 15 cross 1:2. Since $r\propto\bar w^2$ and $\chi$ changes weakly with width, changing the width selects the resonances reached.

For grating (i), flights from the initial state of Ref.~\cite{lin2026} cross 1:3 twice at $\bar w=2$, at $\beta=0.0243$ and 0.0344. The upper-mode action steps by $+4.2\%$ and $+22.6\%$, compared with $+3.4\%$ and $+13.9\%$ from the averaged equations. At $\bar w=1.4$ the two 1:2 steps are $-0.2\%$ and $-0.6\%$; at $\bar w=3$ the 1:5 steps, $+0.05\%$ and $+0.09\%$, are at the table's noise. These are lower-amplitude passages, distinct from the finite-amplitude BB capture examples.

\emph{Avoided-crossing candidates.} Equal signatures occur somewhere in 38\% of the 175\,603 stored spectra, but no complete crossing is found along the wavelength sweep. The width at which the diagonal stiffnesses become equal is
\[
\bar w_c=\left[\frac{4\Gamma_I}{1-(\partial Q_1/\partial\delta)/Q_2}\right]^{1/2},
\]
with $4\Gamma_I\le1$. The three gratings used for the detailed tests of Sec.~\ref{app:zoom} were chosen for nearly constant $\chi$; they cross at $\bar w_c=0.14$--0.29. Some rejected candidates near $X=-0.65$ instead have $0<\chi<0.3$ over part of their bands and cross at $\bar w_c\simeq0.95$, or 1.3--1.65 with payload at the edges; on one of them a narrowing from 2.1 to 0.88 sail widths traverses the crossing (Sec.~\ref{app:zoom}). The distinction between an instantaneous eigenbranch and its displacement/tilt character is important: adiabatic following keeps the eigenbranch while exchanging its physical character. The quantity $P$ in Sec.~\ref{app:zoom} is the fraction remaining in the diabatic mode.

\emph{Chirp-rate comparison.} For the scalar hardening model of the interior event in Fig.~6, with parabolic $k(t)$ and seed $q_0=10^{-3}$, the prescribed-rate calculations give:
\begin{center}
\begin{tabular}{rr}
\hline\hline
rate / Doppler rate & mean outgoing action\\
\hline
1 & $1.6\times10^{-3}$\\
20 & $2.2\times10^{-2}$\\
40 & $4.6\times10^{-3}$\\
100 & $2\times10^{-5}$\\
\hline\hline
\end{tabular}
\end{center}
At the twentyfold rate $G=8$, and at the hundredfold rate $G=1.6$. The slow nonlinear passage initially leaves more action; the rapid passage eventually avoids reaching the nonlinear scale. These are calculations along a prescribed stiffness path, not complete missions with chirped thrust.

\section{Additional damping and random-sweep diagnostics}\label{sm:damping_details}

\emph{Damping at a divergence.} In the representative interior event, $\dot k_{\rm in}=0.047$~s$^{-3}$, $\kappa^2\le1.87$~s$^{-2}$ and $\gamma=-2.3\times10^{-5}$~s$^{-1}$. Equation~(36) gives $2\times10^{-4}$--$6\times10^{-4}$ over the evaluated crossings, reaching $1.2\times10^{-3}$ at the stated upper $\kappa^2$. The 120~s residence in the well changes the action by 0.6\%; flights with damping follow the undamped passage law within 2\%. At the four TM launch events, $\gamma=-3.0\times10^{-6}$ to $-3.7\times10^{-6}$~s$^{-1}$ and the corresponding ratio is $2\times10^{-4}$ to $3.3\times10^{-3}$. The separate nonlinear and numerical damping checks are in Sec.~\ref{app:damping}.

\emph{Occupation statistics.} Over the full linear trajectories, the mean growth rates from the occupation integral are $2.2$--$2.6\times10^{-3}$~s$^{-1}$ for the weak band and 0.034--0.042~s$^{-1}$ for the strong one. The variance of that integral matches the measured variance within 4\% at $\tau_c\ge10^3$~s and within 0.5\% at every tested $\tau_c$ for the strong band. An independent compound sum, $\langle N\rangle\operatorname{Var}J+\operatorname{Var}N\langle J\rangle^2$ for $N$ passages with jump $J$, overestimates the variance by factors 1.2--2.3. Passage count and size are anticorrelated through the drift path.

The control, whose band is never reached, gains 72, 11 and 1.7 in $\ln(I_1+I_2)$ at $\tau_c=10^2$, $10^3$ and $10^4$~s. Between 57\% and 78\% of that gain occurs within 1~nm of the band's end, during 13--15\% of the flight, at gaps of 0.02--0.08~rad/s. In wavelength bins the measured growth of the mean logarithmic intensity is 0.97--1.24 times $\Gamma/2$ (medians across bins), outside the immediate band-edge region where the weak-modulation approximation fails. Appendix~C discusses the spectral-density approximation and its checks.

\emph{Nonlinear trajectories over 10 h.} At $\tau_c=10^2$~s, 48 of 64 control trajectories leave the force table after their actions have grown by about $e^{12.5}$. The strong-band design's linear prediction gains 780--1350 in $\ln(I_1+I_2)$, while its nonlinear tilt is limited to 0.8--$2.4^\circ$ before any diffraction cut-off. At the three correlation times, the tilt within the band is a median 2.2, 1.5 and 1.05 times the centre's amplitude; outside the band it remains almost as large. The bounded response therefore need not follow the instantaneous centre.

Of the strong-band trajectories, 63 and 64 of 64 remain in the force table at $\tau_c=10^3$ and $10^4$~s. At $10^2$~s, 56 of 64 leave it, all within 2~s of first reaching the $\pm2$ diffraction-order cut-off at $2.4$--$2.6^\circ$. The weak-band design instead loses 189 of 192 trajectories, typically about 110~s after the tilt first passes $0.1^\circ$, at a median accumulated band growth of only 0.8--0.9. Without drift it stays near $0.024^\circ$ over 10~h. Frozen-wavelength trajectories above its band have an escape threshold rising from $0.024^\circ$ to $0.14^\circ$ between 0.17 and 2~nm from the edge, 0.70--0.72 of the restricted flutter-model prediction and well below the soft-mode barrier. Difference-frequency pumping can reach this threshold before the occupation integral becomes large. These are diagnostics for the specified reduced initial states and observation window.

\emph{Direct forcing by beam jitter.} A lateral jitter line at frequency $\Omega$ drives a mode when its frequency sweeps through that line. For forcing per unit mass $F$, the linear resonant-passage estimate is $|\Delta a|=(F/2\Omega)\sqrt{2\pi/|\dot\omega_k|}$~\cite{arnold2006,neishtadt2013su}; broadband jitter gives action diffusion set by the forcing power at $\omega_k$. A zero mean alone does not ensure cancellation: in an appropriate high-frequency reduction, periodic forcing can also generate a directed drift through the effective Hamiltonian~\cite{itin2012transport}. These forcing mechanisms are distinct from the multiplicative wavelength modulation analyzed in Sec.~VI\,B.

\bibliography{refs_etal}